# BEST-P2D: A conservative, admissibility-preserving Crank–Nicolson solver with staggered thermal coupling for electrothermal lithium-ion battery models

Jung-Il Choi[a,b,c]

[a] *School of Mathematics and Computing (Computational Science and Engineering), Yonsei University, Seoul 03722, Republic of Korea*

[b] *Department of Battery Engineering, Yonsei University, Seoul 03722, Republic of Korea*

[c] *Innovative & Intelligent Computational Science Institute (IN2CSI), Yonsei University, Seoul 03722, Republic of Korea*

## Abstract

We present BEST-P2D (Battery Evaluation and Simulation Tool for P2D models), a linearly implicit solver for thermally coupled pseudo-two-dimensional (P2D) battery models. Conservative finite volumes resolve through-thickness transport and radial particle diffusion, and staggered Crank–Nicolson integration couples the electrochemical and thermal updates. A single source linearization forms a four-field increment system. Exact block-LU reduction yields a two-potential Schur system without nonlinear iteration or an additional splitting approximation. Physical-increment reconstruction and acceptance tests keep accepted concentrations within their open domains without clipping. Under the stated regularity and nonsingularity assumptions, we prove single-linearization consistency and second-order temporal convergence on regular constant-step intervals at fixed spatial resolution. With exact linear solves and no optional mass modification, the assembled mass balances preserve the discrete total-lithium inventory at every accepted step. Temporal and proportional spatial refinement show second-order accuracy for all five monitored variables. In full 1C discharge comparisons, the root-mean-square voltage difference from a converged frozen-coefficient Newton reference decreases at approximately second order over the fine-step sequence, while BEST-P2D uses 50–77% fewer structured solves across the tested step sizes. Matched-grid cross-code and experimental comparisons distinguish implementation agreement from model–measurement discrepancy. Across 36 rate–temperature conditions, BEST-P2D gives 35 admissible cutoffs and one bounded stop, compared with 33 cutoffs and 3 bounded stops for the direct-concentration variant. These results support second-order accuracy, lower structured-solve work, and improved clipping-free accepted-state robustness with bounded termination near electrolyte depletion.

*Email address:* `jic@yonsei.ac.kr` (Jung-Il Choi)

# 1. Introduction

Accurate prediction of transport limitation, surface saturation, electrolyte depletion, and heat generation, which are central to fast charging and low-temperature operation, requires resolving the internal electrochemical and thermal states that equivalent-circuit models do not provide. The Doyle–Fuller–Newman (DFN) model, commonly called the pseudo-two-dimensional (P2D) model because radial particle diffusion augments the one-dimensional through-thickness transport, resolves electrolyte transport, particle diffusion, charge conduction, and nonlinear interfacial kinetics [1–4]. Independently measured parameterizations for commercial cells now support coupled electrochemical–thermal calculations [5, 6]. After spatial discretization, however, the P2D mass balances give a stiff differential system, whereas the solid- and electrolyte-phase charge equations remain algebraic constraints. The resulting nonlinear, multiscale system is an index-1 differential–algebraic equation (DAE) with state- and temperature-dependent coefficients coupled through Butler–Volmer kinetics. Low temperature, high current, and discontinuous loads strengthen this coupling and can drive the solution toward the physical limits $0 < c_s < c_{s,\mathrm{max}}$ and $c_e > 0$, while the conditioning of the system deteriorates as the transport coefficients decrease and the reaction sensitivities grow. Under these conditions, a numerical scheme can lose accuracy, violate a concentration bound, or generate nonphysical relaxation. Local electrolyte depletion is also a physical transport limit, since Zuo et al. [7] identified vanishing electrolyte concentration at the cathode–collector boundary as the origin of the diffusion-limited C-rate and the loss of accessible capacity. A numerical method must therefore distinguish physical depletion from a loss of numerical admissibility or of solver convergence.

Computational P2D methods reduce cost through coordinate transformations, orthogonal collocation, conservative finite volumes, sparse Jacobians, and specialized linear algebra [8, 9]. Nodewise block factorizations have also been developed for finite-difference pseudo-two-dimensional boundary-value problems [10]. PETLION [11], DandeLiion [12], LIONSIMBA [13], and PyBaMM [14] provide complementary DAE, finite-volume, and symbolic implementations. Monolithic and sequential formulations use different field coupling and linear-algebra strategies [15, 16]. Explicit or linearly implicit DAE treatments have also removed Newton–Raphson iteration from selected P2D calculations [17], and Chen et al. [18] combined implicit Euler integration with non-iterative reaction-source treatment. Further studies address particle diffusion, algebraic reformulation, and initialization [19–22]. Terminal-voltage agreement alone is insufficient because similar voltage responses can accompany different internal fields [23]. Conservation, admissibility, convergence order, and algebraic consistency must therefore be examined directly.

Thermally coupled P2D calculations have already examined demanding operating regimes. Ji et al. [24] studied electrothermal behavior from subzero to elevated temperatures, and Tippmann et al. [25] compared full-discharge voltage and temperature at $0\,^\circ\mathrm{C}$ and rates from 1C to 6C. Related full-P2D and thermal-stack formulations considered high-rate and dynamic loads [26, 27]. Carelli and Bessler [28] further computed a temperature–rate map of reversible lithium plating with a thermo-electrochemical model. These studies provide important physical modeling, validation, and operating-condition precedents. However, a physical degradation map, a cold-boundary stack calculation, or agreement at selected operating points does not by itself determine how a fully discrete P2D solver behaves as the electrolyte concentration approaches zero. A complete numerical assessment must distinguish physical depletion from loss of accepted-state admissibility, failure to reach cutoff, and uncontrolled termination. Computations under such demanding conditions therefore require methods that remain robust near degeneracy, provide reliable acceptance and termination diagnostics, and retain practical computational efficiency.

Analytical studies have proved well-posedness for simplified and thermally coupled P2D formulations [29, 30]. Error estimates are available for implicit-Euler finite-element discretizations [31, 32] and for the spatially semi-discrete finite-element problem beyond one dimension [33]. The available fully discrete P2D convergence analyses are first order in time. Second-order time integration and higher-order spatial treatments have nevertheless been applied to P2D and related battery models [34–38]. DandeLiion reports second-order spatial convergence for an isothermal full-DFN calculation [12]. Esfahanian et al. [36] report refinement for selected solid-diffusion quantities and a separate cell-voltage calculation, rather than one convergence measure covering all electrochemical and thermal variables. Despite these advances, a fully discrete convergence analysis for a second-order thermally coupled P2D update under comparable assumptions is still needed. Such an analysis must control the differential variables, endpoint algebraic constraints, and coupled temperature at fixed spatial resolution, while the spatial order requires a separate refinement assessment.

In related ion-transport problems, logarithmic or exponential variables are used to obtain positivity, conservation, or energy stability [39–43]. A modified Crank–Nicolson scheme on logarithmic ionic concentrations and temperature has also been analyzed for a thermally coupled supercapacitor [44]. Practical P2D implementations use event termination, constitutive regularization, or optional logarithmic electrolyte variables near concentration limits [14, 45]. DEARLIBS [46] reports an iteration-free initialization reformulation and rate- and grid-dependent simulation success, while COBRAPRO [47] maps initialization success over multiple currents and grids. Previous studies [14, 45–47] treat constitutive regularization, transformed variables, initialization, or simulation success separately from the reconstruction of a linear increment near a bound, the step-acceptance decision, and discrete lithium accounting. Direct clipping can further obscure this relationship through a nonsmooth projection. A unified procedure is therefore needed to connect reconstruction, acceptance or rejection, and lithium conservation throughout the integration without clipping.

Crank–Nicolson integration, extrapolation, and staggered-time coupling provide established ingredients for such a procedure. Extrapolated Crank–Nicolson methods for quasilinear parabolic equations and coupled systems use accepted states to fix nonlinear coefficients [48–51]. Related two-level extrapolation appears in Crank–Nicolson/Adams–Bashforth schemes and linearized thermistor analysis [52–54]. Our previous thermal–flow studies used staggered Crank–Nicolson integration to separate the thermal and momentum updates [55–57]. Recently, Kim et al. [38] extended this approach to electrochemical–thermal battery simulation in VOLTA_PXD using Taylor linearization and a biquadratic particle approximation. The classical parabolic theory does not directly cover the endpoint algebraic constraints coupled by Butler–Volmer kinetics or coefficient temperatures evaluated at separate half-integer time levels. Existing formulations also leave open how to combine resolved radial diffusion, a non-iterative second-order electrothermal update, exact fieldwise reduction of the assembled system, accepted-state admissibility, and discrete lithium conservation within one solver.

The objective of the present study is to address these analytical and computational requirements through an open-source thermally coupled P2D solver, BEST-P2D (Battery Evaluation and Simulation Tool for P2D models). The solver combines second-order accuracy in time and space with discrete lithium conservation, clipping-free accepted-state admissibility, and a structured single-solve electrochemical update. A conservative finite-volume discretization resolves through-thickness transport and radial particle diffusion. A staggered Crank–Nicolson step advances the temperature before the electrochemical mass balances and endpoint charge constraints. Predictors use the current and preceding accepted states. One source linearization forms a four-field increment system, and exact block-LU reduction yields a two-potential Schur system without nonlinear iteration or an additional splitting approximation. Physical-increment reconstruction with logit and exponential coordinates accepts only concentrations in their open domains without clipping. Under the stated regularity and nonsingularity assumptions, we prove single-linearization consistency and second-order convergence on regular constant-step intervals at fixed spatial resolution. For exact linear solves without optional mass modification, the assembled mass balances conserve total lithium at every accepted step, including the transference contribution. Temporal and spatial refinement demonstrate second-order accuracy in the resolved regular regime, while adaptive work–precision tests assess the step-size controller. Full-discharge comparisons show approximately second-order reduction of the voltage RMS difference from a converged frozen-coefficient reference and 50–77% fewer structured solves over the tested step sizes. Matched-grid cross-code comparison, evaluation against the measurements of O'Regan et al. [6], and the rate–temperature protocol-completion study separately assess implementation agreement, model–measurement discrepancy, and numerical behavior near electrolyte depletion.

The remainder of the paper is organized as follows: Section 2 defines the P2D model, finite-volume discretization, linearly implicit formulation with two-state extrapolation, staggered thermal update, single linearization, block solution, and adaptive algorithm. Section 3 presents the single-linearization consistency, constant-step convergence, lithium-conservation identity, and block equivalence. Section 4 then presents the reference electrothermal discharge, numerical verification, adaptive performance, cross-code comparison, comparison with the experimental measurements, and the rate–temperature protocol-completion study, and Section 5 summarizes the principal findings and limitations.

## 2. Method

This section formulates BEST-P2D on staggered electrochemical and thermal time grids. One prediction and source linearization yield a four-field increment system, which exact block LU reduces to a two-potential Schur system without nonlinear iteration.

### 2.1. Governing equations

We consider the P2D model of Doyle, Fuller, and Newman [1, 2] on the through-thickness domain $\Omega = (0, L)$, in which the negative electrode, separator, and positive electrode occupy $\Omega_n = (0, L_n)$, $\Omega_s = (L_n, L_n + L_s)$, and $\Omega_p = (L_n + L_s, L)$, respectively, and $\Omega_a = \Omega_n \cup \Omega_p$. Each $x \in \Omega_k$, $k \in \{n, p\}$, is associated with a spherical particle of radius $R_{p,k}$, and the thermal state is represented by the lumped temperature $T(t)$. Figure 1 shows the domains, the representative particles, and the latent fields $w(x, t)$ and $\theta_k(x, r, t)$ that are used to reconstruct the electrolyte and solid concentrations.

The solid concentration $c_{s,k}(x, r, t)$ satisfies the radial diffusion equation

$$\frac{\partial c_{s,k}}{\partial t} = \frac{1}{r^2} \frac{\partial}{\partial r} \left[ r^2 D_{s,k}(c_{s,k}, T) \frac{\partial c_{s,k}}{\partial r} \right], \qquad x \in \Omega_k, \quad 0 < r < R_{p,k}, \tag{1}$$

where $r$ is the particle coordinate and $D_{s,k}$ is the solid diffusivity, subject to the radial boundary conditions

$$\left. \frac{\partial c_{s,k}}{\partial r} \right|_{r=0} = 0, \qquad \left. - D_{s,k} \frac{\partial c_{s,k}}{\partial r} \right|_{r=R_{p,k}} = j_k, \tag{2}$$

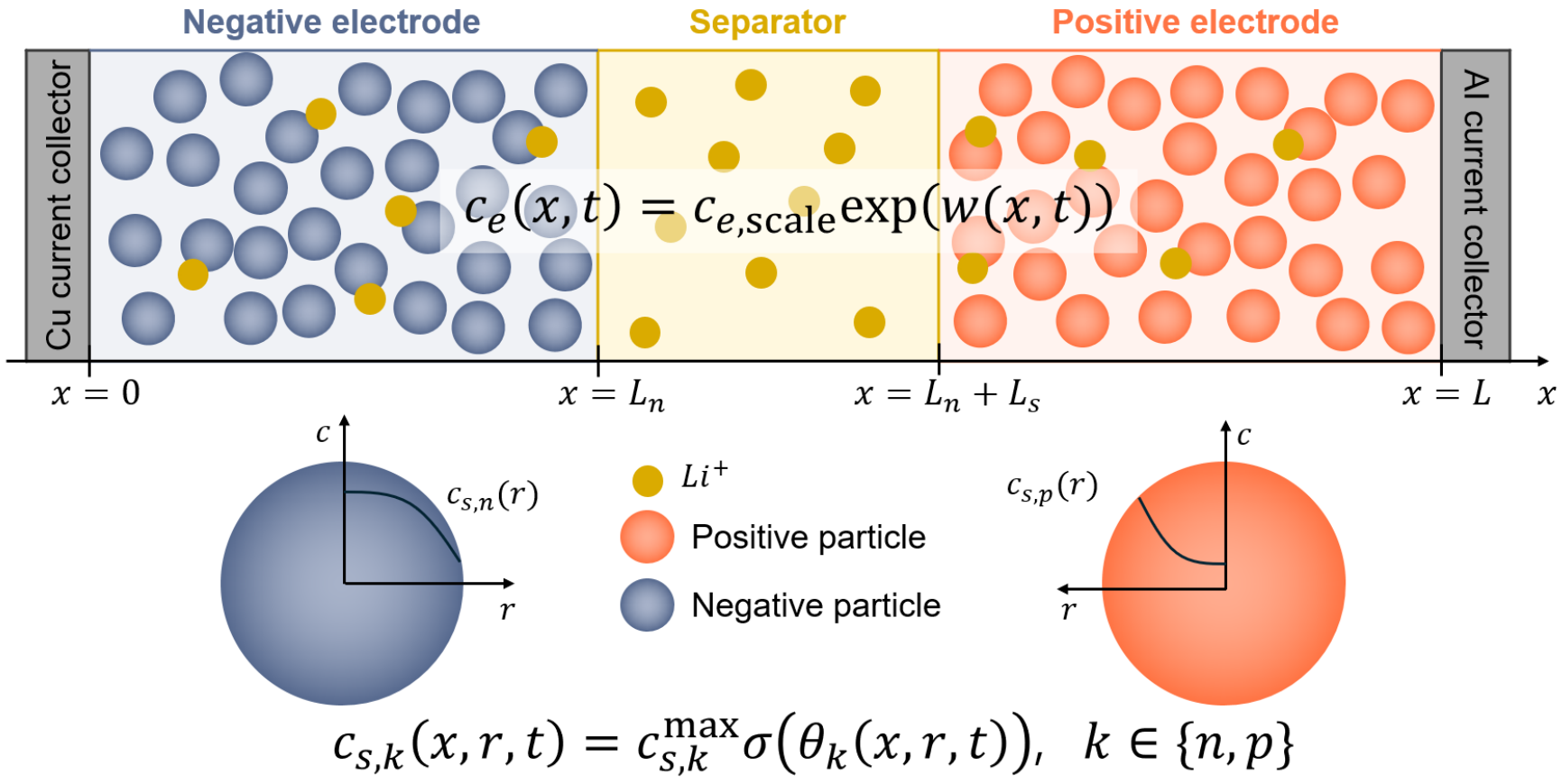

Figure 1: Through-cell P2D domain, representative electrode particles, and latent mappings of the electrolyte and solid concentrations. Blue and orange spheres denote negative and positive active-material particles, respectively, and gold circles denote lithium ions.

where the molar flux $j_k$ is taken positive out of the solid. The electrolyte concentration $c_e(x,t)$, in turn, obeys the conservative balance

$$\varepsilon_e \frac{\partial c_e}{\partial t} = \frac{\partial}{\partial x}\left(D_e^{\text{eff}}(c_e,T)\frac{\partial c_e}{\partial x}\right) + a_s j - \frac{1}{F}\frac{\partial}{\partial x}\left(t^+(c_e,T) i_e\right), \qquad x \in \Omega, \tag{3}$$

where $\varepsilon_e$, $D_e^{\text{eff}}$, $t^+$, and $F$ denote the electrolyte volume fraction, effective diffusivity, cation transference number, and Faraday constant, respectively, and the electrolyte current density is given by

$$i_e = -\kappa^{\text{eff}}\frac{\partial \phi_e}{\partial x} + \kappa_D^{\text{eff}}\frac{\partial \ln c_e}{\partial x}, \tag{4}$$

where $\phi_e$, $\kappa^{\text{eff}}$, and $\kappa_D^{\text{eff}}$ are the electrolyte potential, ionic conductivity, and diffusional conductivity, respectively. The interfacial area is $a_s = 3\varepsilon_s/R_p$ in the electrodes, where $\varepsilon_s$ is the active-material volume fraction, and zero in the separator, and the electrode subscripts are omitted where no ambiguity arises. The corresponding no-flux and interface conditions are

$$\left. D_e^{\text{eff}}\frac{\partial c_e}{\partial x}\right|_{x=0,L} = 0, \qquad [\![c_e]\!] = \left[\!\!\left[D_e^{\text{eff}}\frac{\partial c_e}{\partial x}\right]\!\!\right] = 0 \quad \text{at } x = L_n,\; L_n + L_s. \tag{5}$$

With the solid potential $\phi_s$ and the conductivity $\sigma_s$, charge conservation gives

$$\frac{\partial}{\partial x}\left(\sigma_s \frac{\partial \phi_s}{\partial x}\right) = a_s F j, \quad x \in \Omega_a, \qquad \frac{\partial i_e}{\partial x} = a_s F j, \quad x \in \Omega. \tag{6}$$

Note that the parameterized solid conductivity is used without another active-material volume-fraction factor. The electrolyte coefficients are defined as

$$D_e^{\text{eff}} = \varepsilon_e^b D_e, \qquad \kappa^{\text{eff}} = \varepsilon_e^b \kappa, \qquad \kappa_D^{\text{eff}} = \frac{2RT\kappa^{\text{eff}}}{F}(1 - t^+)\left(1 + \frac{\partial \ln f_\pm}{\partial \ln c_e}\right), \tag{7}$$

where $D_e$, $\kappa$, $b$, $R$, and $f_\pm$ are the intrinsic diffusivity, conductivity, Bruggeman exponent, gas constant, and mean activity coefficient, respectively. The gauge condition $\phi_s(0,t) = 0$ fixes the potential level, and the terminal voltage and applied current density are defined as

$$V(t) = \phi_s(L,t) - \phi_s(0,t), \qquad i_{\mathrm{app}}(t) = \frac{I_{\mathrm{app}}(t)}{A_{\mathrm{cell}}}, \tag{8}$$

where $I_{\mathrm{app}}$ is the applied current and $A_{\mathrm{cell}}$ is the active area. Positive, negative, and zero values of $i_{\mathrm{app}}$ denote discharge, charge, and rest, respectively. The current-collector and interface conditions are

$$\begin{aligned} -\sigma_s \frac{\partial \phi_s}{\partial x}\bigg|_{x=0} &= -\sigma_s \frac{\partial \phi_s}{\partial x}\bigg|_{x=L} = i_{\mathrm{app}}(t), \qquad \sigma_s \frac{\partial \phi_s}{\partial x} = 0, \qquad x \in \partial\Omega_a \setminus \partial\Omega, \\ i_e|_{x=0,L} &= 0, \qquad [\![\phi_e]\!] = [\![i_e]\!] = 0, \qquad x \in \partial\Omega_s. \end{aligned} \tag{9}$$

The interfacial molar flux satisfies the symmetric Butler–Volmer relation

$$j_k = \frac{2 i_{0,k}}{F} \sinh\left(\frac{F\eta_k}{2RT}\right), \qquad \eta_k = \phi_s - \phi_e - U_k(x_{s,k}, T), \qquad x_{s,k} = \frac{c_{s,k}^{\mathrm{surf}}}{c_{s,k}^{\mathrm{max}}}, \tag{10}$$

where $i_{0,k}$, $\eta_k$, $U_k$, and $x_{s,k}$ are the exchange-current density, overpotential, equilibrium potential, and surface stoichiometry, respectively, and $c_{s,k}^{\mathrm{max}}$ is the maximum solid concentration. Temperature dependence is introduced through

$$U_k(x_{s,k}, T) = U_k^{\mathrm{ref}}(x_{s,k}) + (T - T_{\mathrm{ref}}) \left.\frac{\partial U_k}{\partial T}\right|_{x_{s,k}, T_{\mathrm{ref}}}, \tag{11}$$

where $T_{\mathrm{ref}}$ is the reference temperature, and the stoichiometry-dependent entropic coefficient is also used in the reversible heat source. The exchange-current density is given by

$$i_{0,k} = i_{0,k}^{\mathrm{ref}}(T) \left(\frac{c_e}{c_{e,\mathrm{ref}}}\right)^{1-\alpha_k} x_{s,k}^{\alpha_k} (1 - x_{s,k})^{1-\alpha_k}, \qquad 0 < \alpha_k < 1, \tag{12}$$

where the parameterization specifies $i_{0,k}^{\mathrm{ref}}$, $c_{e,\mathrm{ref}}$, the electrode-dependent exponent $\alpha_k$, and the remaining constitutive functions. The symmetric hyperbolic form of Eq. (10) is retained for all $\alpha_k$, and $\alpha_k$ enters only the concentration exponents of $i_{0,k}$.

The lumped thermal balance per unit electrode area can be written as

$$C_A(T)\dot{T} = \dot{Q}(c_s, c_e, \phi_s, \phi_e, T) - h_A(T - T_\infty), \tag{13}$$

where $C_A(T) = (V_{\mathrm{cell}}/A_{\mathrm{cell}})\overline{(\rho c_p)}_{\mathrm{stack}}(T)$ is the areal heat capacity constructed from the cell volume and the stack-averaged volumetric heat capacity of the five-layer O'Regan model [6], $h_A$ is the areal heat-transfer coefficient, and $T_\infty$ is the ambient temperature. The heat source is given by

$$\dot{Q} = \int_{\Omega_a} a_s F j \left(\eta + T\frac{\partial U}{\partial T}\right) \mathrm{d}x + \int_{\Omega_a} \sigma_s \left(\frac{\partial \phi_s}{\partial x}\right)^2 \mathrm{d}x + \int_{\Omega} \left[\frac{i_e^2}{\kappa^{\mathrm{eff}}} - i_e \frac{\kappa_D^{\mathrm{eff}}}{\kappa^{\mathrm{eff}}} \frac{\partial \ln c_e}{\partial x}\right] \mathrm{d}x. \tag{14}$$

The terms in Eq. (14) are the reaction and reversible, solid ohmic, and electrolyte ohmic and diffusional heat contributions.

With $x_s = c_s/c_{\max}$, the latent variables $\theta$ and $w$ are defined by

$$\frac{c_s}{c_{\max}} = \sigma(\theta) = \frac{1}{1+\exp(-\theta)}, \qquad c_e = c_{e,\mathrm{scale}} \exp(w), \qquad c_{e,\mathrm{scale}} = 1\ \mathrm{mol\,m^{-3}}, \tag{15}$$

where the fixed scale makes $w = \ln(c_e/c_{e,\mathrm{scale}})$ dimensionless, and the corresponding differential maps are

$$\frac{\partial c_s}{\partial \theta} = c_{\max}\sigma'(\theta), \qquad \sigma'(\theta) = \sigma(\theta)[1-\sigma(\theta)], \qquad \frac{\partial c_e}{\partial w} = c_e. \tag{16}$$

Equation (16) supplies the column scaling used in the increment system. Any finite latent state reconstructed by Eq. (15) satisfies $0 < c_s < c_{\max}$ and $c_e > 0$. The mass balances remain in physical units, while Eq. (15) represents accepted states.

## *2.2. Temporal semi-discretization*

The electrochemical state $\mathbf{u} = (c_s, c_e, \phi_s, \phi_e)$ occupies the integer levels, while the temperature occupies the half-integer levels, so that one accepted step advances

$$(\mathbf{u}^n, T^{n-1/2}) \longmapsto (\mathbf{u}^{n+1}, T^{n+1/2}), \qquad \Delta t_n = t^{n+1} - t^n,$$

where $T^{n+1/2}$ is used for the midpoint transport and $T_*^{n+1}$ for the endpoint reaction and charge terms. The staggered placement keeps the temperature outside the four-field electrochemical increment system. A monolithic inclusion would add one dense row and one dense column because the temperature enters the transport, kinetic, and electrolyte charge coefficients, and the heat source depends on the electrolyte, potential, and surface solid unknowns of every electrode cell. The single linearization would then require the temperature derivatives of all coefficients, whereas the present staggered update supplies the two temperatures as fixed coefficient arguments of each regular trial. Figure 2 summarizes the staggered state placement, physical predictors, and coefficient evaluations.

### *2.2.1. Electrochemical and thermal time-difference formulation*

Applying the trapezoidal rule to the solid diffusion equation (1), while retaining the spatial derivatives and freezing the diffusivity at the midpoint coefficient state of Section 2.5, gives

$$\frac{c_s^{n+1} - c_s^n}{\Delta t_n} = \frac{1}{2r^2}\frac{\partial}{\partial r}\left(r^2 D_s^{n+1/2}\frac{\partial c_s^{n+1}}{\partial r}\right) + \frac{1}{2r^2}\frac{\partial}{\partial r}\left(r^2 D_s^{n+1/2}\frac{\partial c_s^n}{\partial r}\right). \tag{17}$$

Applying the same rule, with the same coefficient freezing, to the electrolyte balance (3) gives

$$\begin{aligned}
\varepsilon_e \frac{c_e^{n+1} - c_e^n}{\Delta t_n} &= \frac{1}{2}\frac{\partial}{\partial x}\left(D_e^{\mathrm{eff},n+1/2}\frac{\partial c_e^{n+1}}{\partial x}\right) + \frac{1}{2}\frac{\partial}{\partial x}\left(D_e^{\mathrm{eff},n+1/2}\frac{\partial c_e^n}{\partial x}\right) \\
&\quad + \frac{a_s}{2}\left(j^{n+1} + j^n\right) - \frac{1}{2F}\frac{\partial}{\partial x}\left(t^{+,n+1} i_e^{n+1} + t^{+,n} i_e^n\right).
\end{aligned} \tag{18}$$

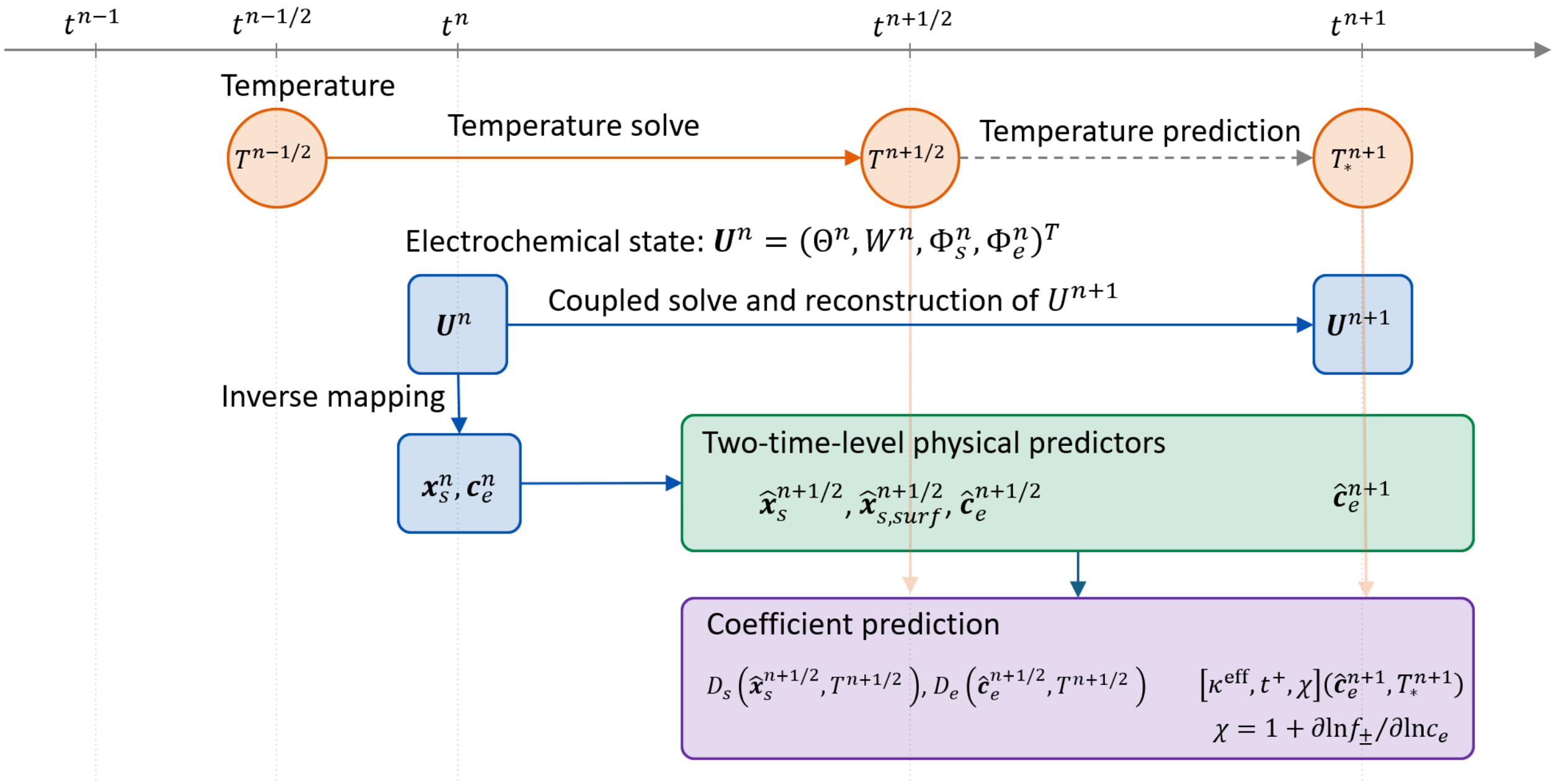

Figure 2: Temporal placement of the staggered temperature update, electrochemical solve, physical predictors, and coefficient evaluations. Orange, blue, green, and purple denote the thermal update, electrochemical state, physical predictors, and coefficient prediction, respectively. The symbol $\chi$ denotes the thermodynamic factor $1 + \partial \ln f_{\pm}/\partial \ln c_e$ of Eq. (7), written $\Gamma$ in Section S4 of the Supplementary Material.

The charge balances in Eq. (6) contain no time derivatives and are therefore enforced at $t^{n+1}$. The solid-phase balance gives

$$\frac{\partial}{\partial x}\left(\sigma_s^{n+1}\frac{\partial \phi_s^{n+1}}{\partial x}\right) - a_s F j^{n+1} = 0. \tag{19}$$

Substituting the electrolyte-current definition (4) into the electrolyte-phase balance gives

$$\frac{\partial}{\partial x}\left(-\kappa^{\mathrm{eff},n+1}\frac{\partial \phi_e^{n+1}}{\partial x} + \kappa_D^{\mathrm{eff},n+1}\frac{\partial \ln c_e^{n+1}}{\partial x}\right) - a_s F j^{n+1} = 0. \tag{20}$$

The endpoint enforcement suppresses the alternating mode of a time-averaged constraint, while the old reaction and cation-flux sources remain at their accepted endpoint state and temperature rather than at the next midpoint temperature. Throughout, $j^n$ denotes the reaction flux reevaluated at the accepted state and the stored endpoint temperature $T_*^n$ when the step is accepted, not the linearized flux of the preceding solve.

Applying a Crank–Nicolson-type rule with frozen heat capacity and an explicit centered source to Eq. (13) gives

$$C_A^n \frac{T^{n+1/2} - T^{n-1/2}}{\Delta\tau_n} = \dot{Q}^n - h_A\left(\frac{T^{n+1/2} + T^{n-1/2}}{2} - T_\infty\right), \tag{21}$$

where the temperature-dependent coefficient $C_A^n = C_A(T_*^n)$ is fixed during the thermal update, and the interval $[t^n - \Delta t_{n-1}/2, t^n + \Delta t_n/2]$ has length $\Delta\tau_n = (\Delta t_{n-1} + \Delta t_n)/2$ and a center displaced from $t^n$ by $(\Delta t_n - \Delta t_{n-1})/4$. We evaluate $\dot{Q}(t^n) = \dot{Q}(\mathbf{u}^n, T_*^n)$ from the heat-source terms in Eq. (14). For $n \geq 2$, the endpoint temperature $T_*^n$ is obtained by linearly extrapolating $T^{n-1/2}$ and $T^{n-3/2}$ to $t^n$. At startup, $T^{-1/2}$ is collocated at $t^0 = 0$, $T_*^0 = T(0)$, and $T_*^1 = 2T^{1/2} - T(0)$. The unequal-step centered source is defined as

$$\dot{Q}^n = \dot{Q}(t^n) + \frac{\Delta t_n - \Delta t_{n-1}}{4} \frac{\dot{Q}(t^n) - \dot{Q}(t^{n-1})}{t^n - t^{n-1}}. \tag{22}$$

The correction vanishes on a uniform grid, and the thermal startup interval $[0, \Delta t_0/2]$ uses $\Delta\tau_0 = \Delta t_0/2$ and the collocated initial source.

Solving Eq. (21) gives

$$T^{n+1/2} = \frac{\left(C_A^n - \frac{1}{2} h_A \Delta\tau_n\right) T^{n-1/2} + \Delta\tau_n \left(h_A T_\infty + \dot{Q}^n\right)}{C_A^n + \frac{1}{2} h_A \Delta\tau_n}. \tag{23}$$

The endpoint reaction and charge temperature is then obtained from a linear evaluation of the latest half-level temperatures as

$$T_*^{n+1} = T^{n+1/2} + \frac{\Delta t_n}{\Delta t_{n-1} + \Delta t_n} \left(T^{n+1/2} - T^{n-1/2}\right). \tag{24}$$

These equations define the temporal semi-discretization with continuous spatial derivatives.

## *2.3. Spatial discretization and discrete operators*

The three regions contain $N_n$, $N_s$, and $N_p$ cell-centered volumes, with $N = N_n + N_s + N_p$ and $P = N_n + N_p$, and each particle contains $N_r$ radial control cells. Each region is uniform, while the complete grid may be nonuniform, and the balances are taken per unit area.

### *2.3.1. Through-thickness operators*

For a cell-centered field $\mathbf{v} = (v_1, \ldots, v_N)^\top$, the interior gradient is defined as

$$(\mathsf{G}_x \mathbf{v})_{i+1/2} = \frac{v_{i+1} - v_i}{\Delta x_{i+1/2}}, \qquad \Delta x_{i+1/2} = d_i^+ + d_{i+1}^-, \tag{25}$$

where $d_i^+$ and $d_{i+1}^-$ are the adjacent center-to-face distances. The boundary fluxes follow the physical conditions, while the interior diffusivity and conductivity faces use the harmonic average

$$\Lambda_{i+1/2}^{\mathrm{H}} = \frac{d_i^+ + d_{i+1}^-}{d_i^+/\Lambda_i + d_{i+1}^-/\Lambda_{i+1}}, \tag{26}$$

and the corresponding finite-volume operator can be written as

$$(\mathsf{L}_\Lambda \mathbf{v})_i = \Lambda_{i+1/2} \frac{v_{i+1} - v_i}{\Delta x_{i+1/2}} - \Lambda_{i-1/2} \frac{v_i - v_{i-1}}{\Delta x_{i-1/2}}. \tag{27}$$

The through-thickness diffusion and charge operators are

$$\mathsf{L}_x = \mathsf{L}_{D_e^{\mathrm{eff}}}, \qquad \mathsf{L}_\sigma = \mathsf{L}_{\sigma_s}, \qquad \mathsf{L}_\kappa = \mathsf{L}_{\kappa^{\mathrm{eff}}}, \qquad \mathsf{L}_{\kappa_D} = \mathsf{L}_{\kappa_D^{\mathrm{eff}}},$$

where $\mathsf{L}_x$ and $\mathsf{L}_\kappa$ use Eq. (26), and $\mathsf{L}_\sigma$, which acts separately in the two electrodes, has no separator face.

The diffusional-conduction face is constructed separately, and since the lumped temperature enters every face uniformly, the harmonic conductivity together with arithmetic averages of $t^+$ and the thermodynamic factor gives

$$\kappa_{D,i+1/2}^{\mathrm{eff}} = \frac{2RT\kappa_{i+1/2}^{\mathrm{eff}}}{F} \left(1 - t_{i+1/2}^+\right) \left(1 + \frac{\partial \ln f_\pm}{\partial \ln c_e}\right)_{i+1/2}.$$

The corresponding interior electrolyte current can then be written as

$$i_{e,i+1/2} = -\kappa_{i+1/2}^{\mathrm{eff}} \frac{\phi_{e,i+1} - \phi_{e,i}}{\Delta x_{i+1/2}} + \kappa_{D,i+1/2}^{\mathrm{eff}} \frac{\ln c_{e,i+1} - \ln c_{e,i}}{\Delta x_{i+1/2}}, \tag{28}$$

and the finite-volume charge balance is

$$i_{e,i+1/2} - i_{e,i-1/2} = F a_{s,i} \Delta x_i j_i, \qquad i = 1, \ldots, N, \qquad i_{e,1/2} = i_{e,N+1/2} = 0. \tag{29}$$

For a reaction vector satisfying the charge constraint, Eq. (29) gives the face currents by accumulation from the left boundary. For an arbitrary reaction vector, we define the currents used in the cation-flux operator by

$$i_{e,i+1/2} = F \sum_{k=1}^{i} a_{s,k} \Delta x_k j_k, \quad i = 1, \ldots, N-1, \qquad i_{e,1/2} = i_{e,N+1/2} = 0, \tag{30}$$

where $a_{s,k} j_k = 0$ in the separator. The interior accumulation avoids cancellation between the two terms in Eq. (28) at low conductivity. Equation (30) agrees with all cell balances in Eq. (29) when $\sum_k a_{s,k} \Delta x_k j_k = 0$. Otherwise, the last-cell charge balance need not hold, but the boundary fluxes remain zero. The cell-integrated cation-flux divergence is

$$\frac{1}{F} \int_{x_{i-1/2}}^{x_{i+1/2}} \frac{\partial (t^+ i_e)}{\partial x} \, \mathrm{d}x = \frac{1}{F} \left(t_{i+1/2}^+ i_{e,i+1/2} - t_{i-1/2}^+ i_{e,i-1/2}\right), \tag{31}$$

and the corresponding discrete operator is therefore defined as

$$\left(\mathsf{T}_{t^+} \mathbf{j}\right)_i := \frac{1}{F} \left(t_{i+1/2}^+ i_{e,i+1/2} - t_{i-1/2}^+ i_{e,i-1/2}\right),$$

with the face currents defined by Eq. (30).

### *2.3.2. Radial particle operators*

Each particle is divided into radial control cells (spherical shells) $m = 1, \ldots, N_r$, bounded by the faces $r_{m-1/2}$ and $r_{m+1/2}$. The two-point flux uses the arithmetic radial location $r_m^c = (r_{m-1/2} + r_{m+1/2})/2$. The quantities $\bar{r}_m$ and $\mathcal{V}_m$ denote the spherical volume centroid at which the cell-average concentration is represented and the corresponding cell volume, respectively, and are given by

$$\bar{r}_m = \frac{3}{4} \frac{r_{m+1/2}^4 - r_{m-1/2}^4}{r_{m+1/2}^3 - r_{m-1/2}^3}, \qquad \mathcal{V}_m = \frac{4\pi}{3} \left( r_{m+1/2}^3 - r_{m-1/2}^3 \right).$$

With $\Delta r_{m+1/2} = r_{m+1}^c - r_m^c$, which differs from the radial-cell thickness, a nonuniform grid uses the distance-weighted harmonic diffusivity

$$D_{s,m+1/2} = \frac{\Delta r_{m+1/2}}{(r_{m+1/2} - r_m^c)/D_{s,m} + (r_{m+1}^c - r_{m+1/2})/D_{s,m+1}}. \tag{32}$$

On a uniform grid, this expression reduces to

$$D_{s,m+1/2} = \frac{2 D_{s,m} D_{s,m+1}}{D_{s,m} + D_{s,m+1}}.$$

In the present implementation, Eq. (26) is used for the through-thickness transport faces and Eq. (32) for the particle transport faces.

With $\Lambda_{m+1/2}^r = 4\pi r_{m+1/2}^2 D_{s,m+1/2}$, the interior radial operator can be written as

$$(\mathsf{L}_{\Lambda^r} \mathbf{v})_m := \Lambda_{m+1/2}^r \frac{v_{m+1} - v_m}{\Delta r_{m+1/2}} - \Lambda_{m-1/2}^r \frac{v_m - v_{m-1}}{\Delta r_{m-1/2}}. \tag{33}$$

The radial boundary conditions of Eq. (2) give the boundary rows

$$(\mathsf{L}_{\Lambda^r} \mathbf{c}_s)_1 = \Lambda_{3/2}^r \frac{c_{s,2} - c_{s,1}}{\Delta r_{3/2}}, \qquad (\mathsf{L}_{\Lambda^r} \mathbf{c}_s)_{N_r} = -\Lambda_{N_r-1/2}^r \frac{c_{s,N_r} - c_{s,N_r-1}}{\Delta r_{N_r-1/2}}, \tag{34}$$

and the outer surface flux $-4\pi R_p^2 j$ enters the outer cell balance as an additional term, which the factor $-(4\pi)^{-1}$ in the radial operator $\mathsf{L}_r$ of Eq. (36) below turns into the entry $R_p^2 j$ carried by $\mathsf{Q}_r$. The face gradients use the arithmetic cell centers while the cell averages are attached to the volume centroids. The surface concentration is obtained from the two outer volume centroids as

$$\theta^{\mathrm{surf}} = (1 + \gamma_r)\theta_{N_r} - \gamma_r \theta_{N_r-1}, \qquad \gamma_r = \frac{R_p - \bar{r}_{N_r}}{\bar{r}_{N_r} - \bar{r}_{N_r-1}}, \qquad c_s^{\mathrm{surf}} = c_{\max} \sigma(\theta^{\mathrm{surf}}). \tag{35}$$

The volume-centroid locations make $\gamma_r$ mesh dependent even on a uniform face grid, while the latent extrapolation preserves the open concentration bound and distributes the kinetic sensitivity over the two outer radial cells.

### *2.3.3. Matrix operators and boundary treatment*

Division of the particle balance by $4\pi$ gives the radial matrices

$$\mathsf{V} = \bigoplus_{i=1}^{P} \operatorname{diag}\left\{\frac{\mathcal{V}_{i,m}}{4\pi}\right\}_{m=1}^{N_r}, \qquad \mathsf{L}_r = \bigoplus_{i=1}^{P}\left(-\frac{1}{4\pi}\mathsf{L}_{\Lambda^r,i}\right) \in \mathbb{R}^{PN_r \times PN_r}, \tag{36}$$

where $\bigoplus_{i=1}^{P} \mathsf{X}_i$ denotes block-diagonal assembly, and $\operatorname{diag}\{a_i\}_{i=1}^{M}$ and $\operatorname{diag}(\mathbf{a})$ denote diagonal assembly. The cell-ordered blocks act on the $N_r$ radial cells, each $\mathsf{L}_{\Lambda^r,i}$ is negative semidefinite, and $\mathsf{L}_r$ is positive semidefinite. The remaining volume matrices are

$$\mathsf{M}_e = \operatorname{diag}\left\{\varepsilon_{e,i}\Delta x_i\right\}_{i=1}^{N} \in \mathbb{R}^{N \times N}, \qquad \mathsf{A} = \operatorname{diag}\left\{a_{s,i}\Delta x_i\right\}_{i=1}^{P} \in \mathbb{R}^{P \times P}. \tag{37}$$

The matrix $\mathsf{E}^\top \in \mathbb{R}^{N \times P}$ prolongs electrode values through zero separator entries, and $\mathsf{Q}_r \in \mathbb{R}^{PN_r \times P}$ inserts $R_{p,i}^2 j_i$ into each outer radial-cell row. With the first coordinate $\mathbf{e}_1$, the projector $\mathsf{P}_g = \mathsf{I}_P - \mathbf{e}_1\mathbf{e}_1^\top$ removes the gauge row and $\mathbf{e}_1\mathbf{e}_1^\top$ inserts its unit coefficient.

The prescribed additive vectors produced by the boundary-face discretization are

$$\mathbf{bc}_{c_s} = \mathbf{0}, \qquad \mathbf{bc}_{c_e} = \mathbf{0}, \qquad \mathbf{bc}_{\phi_s} = \mathbf{b}_I, \qquad \mathbf{bc}_{\phi_e} = \mathbf{0}, \tag{38}$$

where $\mathbf{b}_I$ contains $i_{\mathrm{app}}$ only in the last positive-electrode charge row, and $\mathsf{Q}_r\mathbf{j}$ represents the particle-surface coupling outside $\mathbf{bc}_{c_s}$. The remaining zero-flux boundaries are natural, and the gauge replaces the first solid-charge row by $\Phi_{s,1} = 0$, so that global charge compatibility gives the negative-collector condition without a second current vector. With $d_1^- = \Delta x_1/2$ and $d_N^+ = \Delta x_N/2$, the collector-face reconstruction gives the terminal voltage

$$V_{\mathrm{FV}}^n = \Phi_{s,P}^n - \Phi_{s,1}^n - i_{\mathrm{app}}(t^n)\left(\frac{d_N^+}{\sigma_{s,p}} + \frac{d_1^-}{\sigma_{s,n}}\right), \tag{39}$$

which is the discrete counterpart of Eq. (8). Using the same states and face coefficients, the discrete heat source can be written as

$$\begin{aligned}
\dot{Q}_h = {} & \sum_{i \in \mathcal{I}_a} a_{s,i} F j_i \left(\eta_i + T \left.\frac{\partial U}{\partial T}\right|_i\right) \Delta x_i + \sum_{f \in \mathcal{F}_s^{\mathrm{int}}} \sigma_{s,f} \left[(\mathsf{G}_x \Phi_s)_f\right]^2 \Delta x_f \\
& + \sum_{f \in \mathcal{F}_e^{\mathrm{int}}} \left[\frac{i_{e,f}^2}{\kappa_f^{\mathrm{eff}}} - i_{e,f}\frac{\kappa_{D,f}^{\mathrm{eff}}}{\kappa_f^{\mathrm{eff}}}(\mathsf{G}_x \mathbf{W})_f\right] \Delta x_f,
\end{aligned} \tag{40}$$

where $\mathcal{F}_s^{\mathrm{int}}$ and $\mathcal{F}_e^{\mathrm{int}}$ denote the interior solid and electrolyte faces, $\mathcal{I}_a$ denotes the electrode cells, $\mathbf{W}$ collects the cell values of $w$, $\mathsf{G}_x$ is the face-gradient operator in Eq. (25), and $\Delta x_f$ is the associated face width $\Delta x_{i+1/2}$. The solid-ohmic sum excludes the collector half cells, whose face drop instead enters the terminal-voltage reconstruction of Eq. (39), and the face currents $i_{e,f}$ are the accumulated currents of Eq. (30) evaluated at the accepted reaction vector $\mathbf{j}^n$.

## 2.4. Fully discrete matrix–vector formulation

### 2.4.1. Fully discrete equations

Let $\mathbf{c}_s^n$, $\mathbf{c}_e^n$, $\Phi_s^n$, and $\Phi_e^n$ denote the four fields at $t^n$, let $\mathbf{j}$ contain the electrode fluxes, and let vector logarithms act componentwise. Applying the temporal and spatial discretizations to the model equations gives

$$\left(\frac{\mathsf{V}}{\Delta t_n} + \frac{1}{2}\mathsf{L}_r^{n+1/2}\right)\mathbf{c}_s^{n+1} + \frac{1}{2}\mathsf{Q}_r\mathbf{j}^{n+1} = \left(\frac{\mathsf{V}}{\Delta t_n} - \frac{1}{2}\mathsf{L}_r^{n+1/2}\right)\mathbf{c}_s^n - \frac{1}{2}\mathsf{Q}_r\mathbf{j}^n + \mathbf{bc}_{c_s}, \tag{41}$$

$$\begin{aligned}\left(\frac{\mathsf{M}_e}{\Delta t_n} - \frac{1}{2}\mathsf{L}_x^{n+1/2}\right)\mathbf{c}_e^{n+1} - \frac{1}{2}\mathsf{E}^\top\mathsf{A}\mathbf{j}^{n+1} + \frac{1}{2}\mathsf{T}_{t^{+,n+1}}\mathbf{j}^{n+1} &= \left(\frac{\mathsf{M}_e}{\Delta t_n} + \frac{1}{2}\mathsf{L}_x^{n+1/2}\right)\mathbf{c}_e^n \\ &+ \frac{1}{2}\mathsf{E}^\top\mathsf{A}\mathbf{j}^n - \frac{1}{2}\mathsf{T}_{t^{+,n}}\mathbf{j}^n + \mathbf{bc}_{c_e}\end{aligned}, \tag{42}$$

$$\mathsf{L}_\sigma^{n+1}\Phi_s^{n+1} - F\mathsf{A}\mathbf{j}^{n+1} = \mathbf{bc}_{\phi_s}, \tag{43}$$

$$-\mathsf{L}_\kappa^{n+1}\Phi_e^{n+1} + \mathsf{L}_{\kappa_D}^{n+1}\ln\mathbf{c}_e^{n+1} - F\mathsf{E}^\top\mathsf{A}\mathbf{j}^{n+1} = \mathbf{bc}_{\phi_e}. \tag{44}$$

Equations (41)–(44) are the primitive fully discrete equations of the present formulation, with their boundary terms given by Eq. (38), and the same reaction vector couples the particle, electrolyte, and charge rows.

### 2.4.2. Single linearization

The stacked discrete state is defined as

$$\mathbf{U}^n = (\mathbf{\Theta}^n, \mathbf{W}^n, \Phi_s^n, \Phi_e^n)^\top, \tag{45}$$

where $\mathbf{\Theta}^n \in \mathbb{R}^{PN_r}$ stacks the radial-cell values of $\theta$, $\mathbf{W}^n \in \mathbb{R}^N$, $\Phi_s^n \in \mathbb{R}^P$, and $\Phi_e^n \in \mathbb{R}^N$, and the corresponding increment is written as $\delta\mathbf{U} = (\delta\mathbf{\Theta}, \delta\mathbf{W}, \delta\Phi_s, \delta\Phi_e)^\top$. The physical concentration increments are given by

$$\delta\mathbf{c}_s = \mathsf{D}_\theta^n\delta\mathbf{\Theta}, \quad \mathsf{D}_\theta^n = \operatorname{diag}(c_{\max}\sigma'(\mathbf{\Theta}^n)), \qquad \delta\mathbf{c}_e = \mathsf{D}_w^n\delta\mathbf{W}, \quad \mathsf{D}_w^n = \operatorname{diag}(\mathbf{c}_e^n). \tag{46}$$

Given these increments, the assembled endpoint fields can be written as

$$\mathbf{c}_s^{n+1} = \mathbf{c}_s^n + \mathsf{D}_\theta^n\delta\mathbf{\Theta}, \quad \mathbf{c}_e^{n+1} = \mathbf{c}_e^n + \mathsf{D}_w^n\delta\mathbf{W}, \quad \Phi_s^{n+1} = \Phi_s^n + \delta\Phi_s, \quad \Phi_e^{n+1} = \Phi_e^n + \delta\Phi_e. \tag{47}$$

The electrolyte charge row uses the assembly coordinate

$$\widetilde{\mathbf{W}}^{n+1} = \mathbf{W}^n + \delta\mathbf{W}. \tag{48}$$

The coordinate $\widetilde{\mathbf{W}}^{n+1}$ is not the accepted logarithmic state, which follows later from the exact inverse map. The endpoint-temperature base flux is defined as

$$\mathbf{j}_b^{n+1} = \mathbf{j}(\mathbf{\Theta}^n, \mathbf{W}^n, \Phi_s^n, \Phi_e^n, T_*^{n+1}). \tag{49}$$

A single linearization gives

$$\widehat{\mathbf{j}}^{\,n+1} = \mathbf{j}_b^{n+1} + \mathsf{B}_\theta^n \delta\boldsymbol{\Theta} + \mathsf{B}_w^n \delta\mathbf{W} + \mathsf{B}_s^n \delta\Phi_s + \mathsf{B}_e^n \delta\Phi_e. \tag{50}$$

The corresponding cation-flux source is

$$\widehat{(\mathsf{T}\mathbf{j})}^{\,n+1} = \mathsf{T}_{\widehat{t}^{+,n+1}} \mathbf{j}_b^{n+1} + \mathsf{T}_j^n \left( \widehat{\mathbf{j}}^{\,n+1} - \mathbf{j}_b^{n+1} \right), \tag{51}$$

where $\mathsf{T}_j^n$ differentiates the accumulated cation-flux source with respect to $\mathbf{j}$ at the frozen endpoint transference. Because the accumulated current is linear in $\mathbf{j}$ at frozen transference, $\mathsf{T}_j^n$ coincides with $\mathsf{T}_{\widehat{t}^{+,n+1}}$, and the two terms of Eq. (51) record the base source and the increment response separately.

Substituting Eqs. (47)–(51) into Eqs. (41)–(44), without a nonlinear endpoint correction, gives the increment system $\mathsf{K}^n \delta\mathbf{U} = \mathbf{b}^n$, whose expanded block form is

$$\underbrace{\begin{bmatrix} \mathsf{K}_\theta^n & \mathsf{C}_{\theta W}^n & \mathsf{C}_{\theta s}^n & \mathsf{C}_{\theta e}^n \\ \mathsf{C}_{W\theta}^n & \mathsf{K}_W^n & \mathsf{C}_{Ws}^n & \mathsf{C}_{We}^n \\ \mathsf{C}_{s\theta}^n & \mathsf{C}_{sW}^n & \mathsf{K}_s^n & \mathsf{C}_{se}^n \\ \mathsf{C}_{e\theta}^n & \mathsf{C}_{eW}^n & \mathsf{C}_{es}^n & \mathsf{K}_e^n \end{bmatrix}}_{\mathsf{K}^n} \begin{bmatrix} \delta\boldsymbol{\Theta} \\ \delta\mathbf{W} \\ \delta\Phi_s \\ \delta\Phi_e \end{bmatrix} = \begin{bmatrix} \mathbf{R}_p^n + \mathbf{bc}_{c_s} \\ \mathbf{R}_W^n + \mathbf{bc}_{c_e} \\ \mathbf{R}_s^n + \mathbf{bc}_{\phi_s} \\ \mathbf{R}_e^n + \mathbf{bc}_{\phi_e} \end{bmatrix} := \begin{bmatrix} \mathbf{b}_\theta^n \\ \mathbf{b}_W^n \\ \mathbf{b}_s^n \\ \mathbf{b}_e^n \end{bmatrix}. \tag{52}$$

The uncoupled differential blocks are defined as

$$\mathsf{K}_{\theta,0}^n = \left( \frac{\mathsf{V}}{\Delta t_n} + \frac{1}{2} \mathsf{L}_r^{n+1/2} \right) \mathsf{D}_\theta^n, \qquad \mathsf{K}_{W,0}^n = \left( \frac{\mathsf{M}_e}{\Delta t_n} - \frac{1}{2} \mathsf{L}_x^{n+1/2} \right) \mathsf{D}_w^n.$$

In terms of these blocks, the coefficient matrix in Eq. (52) can be written as

$$\mathsf{K}^n = \begin{bmatrix} \mathsf{K}_{\theta,0}^n & \mathsf{0} & \mathsf{0} & \mathsf{0} \\ \mathsf{0} & \mathsf{K}_{W,0}^n & \mathsf{0} & \mathsf{0} \\ \mathsf{0} & \mathsf{0} & \mathsf{P}_g \mathsf{L}_\sigma^{n+1} + \mathbf{e}_1 \mathbf{e}_1^\top & \mathsf{0} \\ \mathsf{0} & \mathsf{L}_{\kappa_D}^{n+1} & \mathsf{0} & -\mathsf{L}_\kappa^{n+1} \end{bmatrix} + \begin{bmatrix} \frac{1}{2} \mathsf{Q}_r \\ \frac{1}{2} \left( -\mathsf{E}^\top \mathsf{A} + \mathsf{T}_j^n \right) \\ -F \mathsf{P}_g \mathsf{A} \\ -F \mathsf{E}^\top \mathsf{A} \end{bmatrix} \begin{bmatrix} (\mathsf{B}_\theta^n)^\top \\ (\mathsf{B}_w^n)^\top \\ (\mathsf{B}_s^n)^\top \\ (\mathsf{B}_e^n)^\top \end{bmatrix}^\top. \tag{53}$$

Equations (52) and (53) define all blocks, and the known terms are given by

$$\begin{aligned} \mathbf{R}_p^n &= -\mathsf{L}_r^{n+1/2} \mathbf{c}_s^n - \frac{1}{2} \mathsf{Q}_r \left( \mathbf{j}_b^{n+1} + \mathbf{j}^n \right), \\ \mathbf{R}_W^n &= \mathsf{L}_x^{n+1/2} \mathbf{c}_e^n + \frac{1}{2} \mathsf{E}^\top \mathsf{A} \left( \mathbf{j}_b^{n+1} + \mathbf{j}^n \right) - \frac{1}{2} \left[ \mathsf{T}_{\widehat{t}^{+,n+1}} \mathbf{j}_b^{n+1} + \mathsf{T}_{t^{+,n}} \mathbf{j}^n \right], \\ \mathbf{R}_s^n &= -\mathsf{P}_g \mathsf{L}_\sigma^{n+1} \Phi_s^n + F \mathsf{P}_g \mathsf{A} \mathbf{j}_b^{n+1} - \mathbf{e}_1 \mathbf{e}_1^\top \Phi_s^n, \\ \mathbf{R}_e^n &= \mathsf{L}_\kappa^{n+1} \Phi_e^n - \mathsf{L}_{\kappa_D}^{n+1} \mathbf{W}^n + F \mathsf{E}^\top \mathsf{A} \mathbf{j}_b^{n+1}, \end{aligned} \tag{54}$$

where the boundary vectors remain separate on the right, and the matrices $\mathsf{P}_g$ and $\mathbf{e}_1 \mathbf{e}_1^\top$ remove the gauge-row concentration couplings, insert a unit potential coefficient, and give $-\Phi_{s,1}^n = 0$. The particle blocks are independent and tridiagonal, while variable transference makes the electrolyte coupling generally nonlocal. The first term of Eq. (53) is block triangular with $P$ independent tridiagonal particle blocks, and the second term is a sum of $P$ rank-one surface-flux corrections. Each particle is therefore coupled to the remaining unknowns only through its surface flux, whereas the electrolyte components of the corrections are nonlocal through $\mathsf{T}_j^n$. The factorization described below solves the four-field system once.

### *2.4.3. Block LU decomposition and Schur complement*

For the factorization, the potential increments and right-hand sides are grouped as $\delta\boldsymbol{\Phi} = (\delta\Phi_s, \delta\Phi_e)^\top$ and $\mathbf{b}_\Phi^n = (\mathbf{b}_s^n, \mathbf{b}_e^n)^\top$, and the corresponding grouped blocks of Eq. (52) are defined as

$$
\begin{aligned}
\mathsf{C}_{\theta\Phi}^n &= \begin{bmatrix} \mathsf{C}_{\theta s}^n & \mathsf{C}_{\theta e}^n \end{bmatrix}, & \mathsf{C}_{W\Phi}^n &= \begin{bmatrix} \mathsf{C}_{Ws}^n & \mathsf{C}_{We}^n \end{bmatrix}, \\
\mathsf{C}_{\Phi\theta}^n &= \left( (\mathsf{C}_{s\theta}^n)^\top, (\mathsf{C}_{e\theta}^n)^\top \right)^\top, & \mathsf{C}_{\Phi W}^n &= \left( (\mathsf{C}_{sW}^n)^\top, (\mathsf{C}_{eW}^n)^\top \right)^\top
\end{aligned}
\qquad
\mathsf{K}_{\Phi\Phi}^n = \begin{bmatrix} \mathsf{K}_s^n & \mathsf{C}_{se}^n \\ \mathsf{C}_{es}^n & \mathsf{K}_e^n \end{bmatrix}.
$$

The potential grouping introduces no new state, and the block LU decomposition can be written as

$$
\mathsf{K}^n = \underbrace{\begin{bmatrix} \mathsf{K}_\theta^n & \mathsf{0} & \mathsf{0} \\ \mathsf{C}_{W\theta}^n & \widehat{\mathsf{K}}_W^n & \mathsf{0} \\ \mathsf{C}_{\Phi\theta}^n & \widehat{\mathsf{C}}_{\Phi W}^n & \mathsf{S}_\Phi^n \end{bmatrix}}_{\mathsf{L}^n} \underbrace{\begin{bmatrix} \mathsf{I} & (\mathsf{K}_\theta^n)^{-1}\mathsf{C}_{\theta W}^n & (\mathsf{K}_\theta^n)^{-1}\mathsf{C}_{\theta\Phi}^n \\ \mathsf{0} & \mathsf{I} & (\widehat{\mathsf{K}}_W^n)^{-1}\widehat{\mathsf{C}}_{W\Phi}^n \\ \mathsf{0} & \mathsf{0} & \mathsf{I} \end{bmatrix}}_{\mathsf{U}^n}. \tag{55}
$$

We define the intermediate increment as $\delta\mathbf{U}^* = \mathsf{U}^n \delta\mathbf{U} = (\delta\boldsymbol{\Theta}^*, \delta\mathbf{W}^*, \delta\boldsymbol{\Phi}^*)^\top$, and the condensed operators are given by

$$
\begin{aligned}
\widehat{\mathsf{K}}_W^n &= \mathsf{K}_W^n - \mathsf{C}_{W\theta}^n (\mathsf{K}_\theta^n)^{-1} \mathsf{C}_{\theta W}^n, \\
\widehat{\mathsf{C}}_{W\Phi}^n &= \mathsf{C}_{W\Phi}^n - \mathsf{C}_{W\theta}^n (\mathsf{K}_\theta^n)^{-1} \mathsf{C}_{\theta\Phi}^n, \\
\widehat{\mathsf{C}}_{\Phi W}^n &= \mathsf{C}_{\Phi W}^n - \mathsf{C}_{\Phi\theta}^n (\mathsf{K}_\theta^n)^{-1} \mathsf{C}_{\theta W}^n, \\
\mathsf{S}_\Phi^n &= \mathsf{K}_{\Phi\Phi}^n - \mathsf{C}_{\Phi\theta}^n (\mathsf{K}_\theta^n)^{-1} \mathsf{C}_{\theta\Phi}^n - \widehat{\mathsf{C}}_{\Phi W}^n (\widehat{\mathsf{K}}_W^n)^{-1} \widehat{\mathsf{C}}_{W\Phi}^n.
\end{aligned} \tag{56}
$$

The lower solve and the identity-block recovery are then given by

$$
\begin{aligned}
\mathsf{K}_\theta^n \delta\boldsymbol{\Theta}^* &= \mathbf{b}_\theta^n, \\
\widehat{\mathsf{K}}_W^n \delta\mathbf{W}^* &= \mathbf{b}_W^n - \mathsf{C}_{W\theta}^n \delta\boldsymbol{\Theta}^*, \\
\mathsf{S}_\Phi^n \delta\boldsymbol{\Phi}^* &= \mathbf{b}_\Phi^n - \mathsf{C}_{\Phi\theta}^n \delta\boldsymbol{\Theta}^* - \widehat{\mathsf{C}}_{\Phi W}^n \delta\mathbf{W}^*, \\
\delta\boldsymbol{\Phi} &= \delta\boldsymbol{\Phi}^*.
\end{aligned} \tag{57}
$$

The upper solve then gives

$$
\widehat{\mathsf{K}}_W^n \delta\mathbf{W} = \widehat{\mathsf{K}}_W^n \delta\mathbf{W}^* - \widehat{\mathsf{C}}_{W\Phi}^n \delta\boldsymbol{\Phi},
$$

$$\mathsf{K}_{\theta}^{n}\delta\boldsymbol{\Theta} = \mathsf{K}_{\theta}^{n}\delta\boldsymbol{\Theta}^{*} - \mathsf{C}_{\theta W}^{n}\delta\mathbf{W} - \mathsf{C}_{\theta\Phi}^{n}\delta\boldsymbol{\Phi}. \tag{58}$$

The two triangular solves in Eqs. (57) and (58) are algebraically equivalent to Eq. (52) (Proposition 3.4), the increment $\delta\mathbf{W}$ returned by the condensed electrolyte solve is the same assembly-coordinate increment as in Eq. (52), and the potential grouping introduces no new unknowns. The particle elimination acts on $P$ independent tridiagonal blocks of size $N_r$ and costs $O(PN_r)$ per trial, whereas the condensed electrolyte and two-potential systems have dimensions $N$ and $P+N$, respectively. The condensed electrolyte system loses its banded structure because variable transference makes $\mathsf{T}_j^n$ nonlocal under the accumulated-current construction, and the two-potential Schur system is dense through the factor $(\widehat{\mathsf{K}}_W^n)^{-1}$. The present implementation therefore performs independent tridiagonal particle solves followed by dense LU solutions of the condensed electrolyte and two-potential systems of dimensions $N$ and $P+N$, respectively.

### *2.5. Coefficient prediction*

Before assembling the linear system for a regular step, we fix all coefficient arguments. The predicted midpoint solid and electrolyte states determine the transport and kinetic concentration arguments, whereas the predicted endpoint electrolyte state determines the charge-coefficient concentration arguments. The diffusion coefficients use $T^{n+1/2}$, while the reaction and charge coefficients use $T_*^{n+1}$. The kinetic derivatives are evaluated at the accepted potentials $\Phi_s^n$ and $\Phi_e^n$. These coefficient locations are summarized in Fig. 2. With $r_n = \Delta t_n/\Delta t_{n-1}$, the regular-step midpoint predictors are formed in physical concentration space as

$$\widehat{\mathbf{x}}_s^{\,n+1/2} = \mathbf{x}_s^n + \frac{r_n}{2}\left(\mathbf{x}_s^n - \mathbf{x}_s^{n-1}\right), \qquad \widehat{\mathbf{c}}_e^{\,n+1/2} = \mathbf{c}_e^n + \frac{r_n}{2}\left(\mathbf{c}_e^n - \mathbf{c}_e^{n-1}\right). \tag{59}$$

The endpoint electrolyte predictor is given by

$$\widehat{\mathbf{c}}_e^{\,n+1} = \mathbf{c}_e^n + r_n\left(\mathbf{c}_e^n - \mathbf{c}_e^{n-1}\right). \tag{60}$$

The endpoint charge assembly needs no solid predictor, and the required predictors must be finite and satisfy $0 < \widehat{\mathbf{x}}_s^{\,n+1/2} < 1$ and $\widehat{\mathbf{c}}_e^{\,n+1/2}, \widehat{\mathbf{c}}_e^{\,n+1} > 0$ componentwise, and a violation of these conditions rejects the unassembled trial without clipping. The admissible physical predictors are then mapped to the latent coordinates used by the coefficient assembly as

$$\widehat{\boldsymbol{\Theta}}^{\,n+1/2} = \log\!\left(\frac{\widehat{\mathbf{x}}_s^{\,n+1/2}}{1-\widehat{\mathbf{x}}_s^{\,n+1/2}}\right), \quad \widehat{\mathbf{W}}^{\,n+1/2} = \log\!\left(\widehat{\mathbf{c}}_e^{\,n+1/2}/c_{e,\mathrm{scale}}\right), \quad \widehat{\mathbf{W}}^{\,n+1} = \log\!\left(\widehat{\mathbf{c}}_e^{\,n+1}/c_{e,\mathrm{scale}}\right).$$

Note that the mapped predictors are coefficient arguments, not accepted states.

At startup or restart, the discarded-half-step coefficient initialization uses one provisional half step to compute the fields $\boldsymbol{\Theta}_h$ and $\mathbf{W}_h$ and the predictors

$$\widehat{\mathbf{x}}_s^{\,n+1/2} = \sigma(\boldsymbol{\Theta}_h), \quad \widehat{\mathbf{c}}_e^{\,n+1/2} = c_{e,\mathrm{scale}} \exp(\mathbf{W}_h), \quad \widehat{\mathbf{c}}_e^{\,n+1} = 2c_{e,\mathrm{scale}} \exp(\mathbf{W}_h) - c_{e,\mathrm{scale}} \exp(\mathbf{W}^n). \tag{61}$$

The endpoint predictor is mapped only after its positivity test, and the provisional transport and reaction coefficients use the linear evaluations of the two latest half-level temperatures at $t^n + \Delta t_n/4$ and $t^n + \Delta t_n/2$, respectively, taken after the thermal update of the trial. The provisional state and histories are discarded, so that only startup or restart incurs the additional solve. At the minimum recoverable step $\Delta t_{\min}$, the controller resets the temperature, clears the histories, and repeats the trial once with this initialization, after which a repeated failure is a coefficient-domain stop.

The solid and electrolyte diffusion coefficients use $(\widehat{\mathbf{x}}_s^{\,n+1/2}, T^{n+1/2})$ and $(\widehat{\mathbf{c}}_e^{\,n+1/2}, T^{n+1/2})$, respectively, whereas the ionic conductivity, transference, and thermodynamic factor use $(\widehat{\mathbf{c}}_e^{\,n+1}, T_*^{n+1})$. The predicted surface stoichiometry is given by Eq. (35), and the raw kinetic matrices $\overline{\mathsf{B}}_\theta^n$, $\overline{\mathsf{B}}_w^n$, $\overline{\mathsf{B}}_s^n$, and $\overline{\mathsf{B}}_e^n$ use these midpoint states, the accepted potentials, and $T_*^{n+1}$, with the analytical sensitivity coefficients of Appendix A. We define

$$\mathsf{S}_\theta^n = \operatorname{diag} \left\{ \frac{\sigma'(\theta_{i,m}^n)}{\sigma'(\widehat{\theta}_{i,m}^{\,n+1/2})} \right\}_{\substack{i=1,\ldots,P \\ m=1,\ldots,N_r}} \in \mathbb{R}^{PN_r \times PN_r}, \qquad \mathsf{S}_w^n = \operatorname{diag} \left\{ \frac{c_{e,i}^n}{\widehat{c}_{e,i}^{\,n+1/2}} \right\}_{i=1}^{P} \in \mathbb{R}^{P \times P}.$$

The kinetic matrices acting on the accepted-state increment columns are then given by

$$\mathsf{B}_\theta^n = \overline{\mathsf{B}}_\theta^n \mathsf{S}_\theta^n, \qquad \mathsf{B}_w^n = \mathsf{S}_w^n \overline{\mathsf{B}}_w^n, \qquad \mathsf{B}_s^n = \overline{\mathsf{B}}_s^n, \qquad \mathsf{B}_e^n = \overline{\mathsf{B}}_e^n.$$

The surface chain rule leaves two nonzero radial-cell columns per particle, which the cellwise right transformation $\mathsf{S}_\theta^n$ converts separately, while $\mathsf{S}_w^n$ rescales the single nonzero electrolyte entry of each electrode row, with the particle index mapped to its through-thickness electrode cell. The resulting matrices act on the accepted-state increment columns $\mathsf{D}_\theta^n$ and $\mathsf{D}_w^n$ used in the mass balances. The operator $\mathsf{T}_{\widehat{t}^{+,n+1}}$ uses the endpoint transference prediction, and the differentiation with respect to $\mathbf{j}$ in $\mathsf{T}_j^n$ holds this prediction fixed.

### 2.6. Physical reconstruction and trial acceptance

Let $\mathbf{x}_s^n = \mathbf{c}_s^n / \mathbf{c}_{\max}$ denote the stacked radial-cell stoichiometry. The physical increments give

$$\mathbf{x}_s^{n+1} = \mathbf{x}_s^n + \operatorname{diag}(\sigma'(\boldsymbol{\Theta}^n)) \delta \boldsymbol{\Theta}, \qquad \mathbf{c}_e^{n+1} = \mathbf{c}_e^n + \mathsf{D}_w^n \delta \mathbf{W}. \tag{62}$$

The exact inverse maps then give

$$\boldsymbol{\Theta}^{n+1} = \log \left( \frac{\mathbf{x}_s^{n+1}}{1 - \mathbf{x}_s^{n+1}} \right), \qquad \mathbf{W}^{n+1} = \log(\mathbf{c}_e^{n+1} / c_{e,\mathrm{scale}}). \tag{63}$$

The potentials are updated additively, whereas $\delta\mathbf{\Theta}$ and $\delta\mathbf{W}$ are not, and the reconstructed state is not clipped. The bounds used to evaluate the open-interval kinetic fit and the hyperbolic function do not modify that state. The same distinction applies to the smooth restrictions of the electrolyte constitutive arguments in Section S4.3 of the Supplementary Material, which act on the concentration arguments of the property correlations rather than on the accepted state, and the lithium identity of Theorem 3.3 holds with these restrictions active. A trial is rejected before assembly for an inadmissible predictor, or after the solve if a quantity is nonfinite, a solid component leaves $(0, 1)$, or an electrolyte component is nonpositive, apart from the declared near-zero-electrolyte modification described below. The acceptance test guarantees the open-domain property of accepted states, and the latent maps then give every accepted state a finite latent representation, although they do not provide uniform conditioning near a bound, where $\sigma'(\theta)$ can be small.

Let $w_{\mathrm{dep}}$ denote the prescribed dimensionless depletion threshold. The released solver uses $w_{\mathrm{dep}} = -12$, so $W_i^n \leq w_{\mathrm{dep}}$ is equivalent to $c_{e,i}^n \leq c_{e,\mathrm{scale}} \times e^{-12} \approx 6.14 \times 10^{-6}\ \mathrm{mol\,m^{-3}}$. For $\Delta t_n > \Delta t_{\mathrm{min}}$, the suppressed-increment set is empty, whereas at $\Delta t_n = \Delta t_{\mathrm{min}}$ the suppressed-increment and active electrolyte-node sets are defined as

$$\mathcal{F}_{\mathrm{dep}} = \{i \in \{1, \ldots, N\} \mid W_i^n \leq w_{\mathrm{dep}},\ \delta W_i \leq -1\}, \qquad \mathcal{F}_u = \{1, \ldots, N\} \setminus \mathcal{F}_{\mathrm{dep}}.$$

The unsuppressed endpoint would be $c_{e,i}^n(1+\delta W_i)$, so $\delta W_i \leq -1$ identifies a nonpositive reconstructed concentration. For $i \in \mathcal{F}_{\mathrm{dep}}$, only the inadmissible negative concentration increment is set to zero, while recovery and admissible decreases remain active. A trial is rejected when the accumulated suppressed inventory exceeds its prescribed fraction of the initial inventory ($10^{-14}$ by default), and the reported balance identifies this modification separately. The positivity controller uses

$$\delta W_{\mathrm{min}} = \min_{i \in \mathcal{F}_u} \delta W_i,$$

with $\delta W_{\mathrm{min}} = 0$ for an empty $\mathcal{F}_u$. If $\delta W_{\mathrm{min}} \leq -1$, the controller uses

$$f_{\mathrm{pos}} = \min\left(\frac{1}{2}, \frac{\beta_{\mathrm{pos}}}{-\delta W_{\mathrm{min}}}\right), \qquad 0 < \beta_{\mathrm{pos}} < 1, \tag{64}$$

with $\beta_{\mathrm{pos}} = 0.8$ in the released solver. After a rejection, the next trial step is $\max(\Delta t_{\mathrm{min}}, f_{\mathrm{pos}} \Delta t_n)$, and after an acceptance the growth factor is limited to $\min(f_{\mathrm{max}}, \beta_{\mathrm{pos}}/(-\delta W_{\mathrm{min}}))$ whenever $\delta W_{\mathrm{min}} < 0$.

### *2.7. Monitoring and simulation controls*

The procedures below monitor the lithium balance, control the time step, initialize the algebraic variables, and handle prescribed events without changing the increment system. The total lithium inventory per unit electrode area is defined as

$$\mathcal{M}_{\mathrm{Li}} = \int_0^L \varepsilon_e c_e \,\mathrm{d}x + \sum_{k\in\{n,p\}} \int_{\Omega_k} \varepsilon_{s,k} \bar{c}_{s,k} \,\mathrm{d}x, \qquad \bar{c}_s = \frac{3}{R_p^3} \int_0^{R_p} c_s r^2 \,\mathrm{d}r. \tag{65}$$

Since the finite-volume face fluxes and the shared trapezoidal reaction source cancel in the weighted sum, an unmodified accepted step conserves Eq. (65) up to linear-solve roundoff (Theorem 3.3). The inventory suppressed by the near-zero-electrolyte modification is reported separately.

For adaptive time stepping, the local-error estimator retains the three latest accepted values of each controlled field. Solid stoichiometry and the regularized electrolyte field are sampled at electrochemical endpoints, whereas temperature is sampled at its staggered times. Let $\mathbf{Y}$ denote one of these fields, and let $\mathcal{P}_n(t)$ be the quadratic interpolant through the corresponding three accepted values. The estimate at the trial time $t^{n+1}$ is

$$\boldsymbol{\epsilon}^{n+1} = \frac{\Delta t_n^3}{2\prod_{k=n-2}^{n}(t^{n+1} - t^k)} \left[\mathbf{Y}^{n+1} - \mathcal{P}_n(t^{n+1})\right]. \tag{66}$$

For a uniform step, the prefactor is $1/12$, and for the temperature block the abscissae are the staggered half-level times, the trial time is $t^{n+1/2}$, and $\Delta t_n$ is replaced by the staggered interval $\Delta\tau_n$. The regularized electrolyte coordinate is

$$z_e = \log\left(1 + \frac{c_e}{c_{e,\mathrm{reg}}}\right), \qquad c_{e,\mathrm{reg}} = 100 \ \mathrm{mol\,m^{-3}}. \tag{67}$$

The block error excludes the algebraic potentials, and $\epsilon_{\mathrm{hist}} > 0$ denotes the prescribed tolerance for the history-based local-error estimate. For $b \in \mathcal{B} = \{s_n, s_p, e, T\}$, we define

$$E_b^{n+1} = \left[\frac{\displaystyle\sum_{\ell\in b} \omega_{b,\ell} \left(\epsilon_{b,\ell}^{n+1}\right)^2}{\displaystyle\sum_{\ell\in b} \omega_{b,\ell}}\right]^{1/2}, \qquad r_{\mathrm{LTE}} = \max_{b\in\mathcal{B}} \frac{E_b^{n+1}}{\epsilon_{\mathrm{hist}}}. \tag{68}$$

The weights are $\omega_{s_k,(i,m)} = \Delta x_i \mathcal{V}_{i,m}/(4\pi)$, $\omega_{e,i} = \varepsilon_{e,i}\Delta x_i$, and $\omega_T = 1$. The temperature block enters in kelvin, so the shared tolerance $\epsilon_{\mathrm{hist}}$ acts as an absolute kelvin bound for that block and as a dimensionless bound for the concentration blocks. Once the estimate is available, a trial passes the local-error test when $r_{\mathrm{LTE}} \leq 1$, and the next step is proposed as

$$\Delta t_{\mathrm{new}} = \Delta t_n \min\left(f_{\max}, \max\left(f_{\min}, 0.9 r_{\mathrm{LTE}}^{-1/3}\right)\right) \tag{69}$$

within the prescribed step bounds, where $f_{\min} = 0.2$ and $f_{\max}$ is the accepted-step growth limit. An LTE rejection additionally limits the reduction factor to 0.8. An accuracy failure at the minimum step is reported rather than accepted. If the near-zero-electrolyte modification suppresses at least one increment, the accepted step bypasses the LTE test and resets the retained estimator values at the new endpoint.

When the temperature block rejects a trial, reducing the trial interval cannot revise the already fixed left half of the staggered thermal interval. The solver therefore anchors temperature at the current accepted time, clears the stored thermal, coefficient-prediction, and error-estimation values, and retries with the prescribed startup step, while the accepted electrochemical state remains unchanged.

The cell parameterization prescribes the initial concentrations. A damped charge-only solve determines the initial phase potentials at fixed concentrations and enforces the charge equations at the applied current. Regular steps do not repeat this initialization. At a prescribed current change, the concentrations and temperature remain continuous, whereas the phase potentials are reinitialized and the reaction and transference sources are reevaluated. The thermal state is anchored at the event time, and the next thermal update uses a startup half interval.

### *2.8. Solution procedure*

Algorithm 1 summarizes initialization, time advancement, and trial acceptance. The outer loop advances accepted states, and the inner loop retries rejected trials after restoration and step reduction or restart. Each regular trial uses at most one assembly and block solve. Startup and restart first perform the provisional half step associated with Eq. (61).

## 3. Convergence and conservation analysis

After the finite-volume discretization of Section 2.3, with the solid-potential gauge row replaced, the semi-discrete DAE reads

$$\mathsf{M}\dot{\mathbf{y}} = \mathbf{f}_h(\mathbf{y}, \mathbf{z}, T), \qquad \mathbf{0} = \mathbf{g}_h(\mathbf{y}, \mathbf{z}, T), \tag{70}$$

where $\mathbf{y} = (\mathbf{c}_s, \mathbf{c}_e)$ contains the differential variables, $\mathbf{z} = (\Phi_s, \Phi_e)$ the algebraic charge variables, $\mathsf{M}$ is the block mass matrix, and the subscript $h$ denotes the fixed spatial discretization. A regular time interval is one that contains no startup or restart half step of Eq. (61), current change or event reinitialization of Section 2.7, minimum-step depletion modification or local-error bypass of Sections 2.6 and 2.7, or active finite-precision guard, and does not cross a $T_{\min}$ or $T_{\max}$ boundary of the temperature continuation of Section S4.3 of the Supplementary Material. The following assumptions apply on such an interval, and the longer proofs are collected in Appendix B.

**Algorithm 1** BEST-P2D time-marching procedure.

- Prescribe the initial concentrations and temperature, and solve the charge equations.
- Initialize $\mathbf{U}^0$, stored sources, controller data, $\Delta t_0$, and $n \leftarrow 0$.
- **while** neither a prescribed terminal condition nor a failure has been reported **do**
  - Select $\Delta t_n$, end the step at the next event, and set $\texttt{accepted} \leftarrow \texttt{false}$.
  - **repeat**
    - Advance $T^{n+1/2}$ with Eqs. (40), (22), and (23).
    - Evaluate $T_*^{n+1}$ and form the physical coefficient predictors with Eqs. (59)–(61).
    - **if** all required predictors are finite and admissible **then**
      - Evaluate the coefficients, assemble Eqs. (41)–(44), and solve Eq. (52) once with Eqs. (55)–(58).
      - Reconstruct the concentrations with Eqs. (62)–(63); at $\Delta t_{\min}$, first suppress inadmissible depletion increments (Section 2.6); apply all tests.
    - **end if**
    - **if** the predictors and all enabled tests pass **then**
      - Accept $\mathbf{U}^{n+1}$ and $T^{n+1/2}$, update the stored data, and set $\texttt{accepted} \leftarrow \texttt{true}$.
    - **else**
      - Restore the accepted data and apply the retry, step-reduction, and restart rules of Sections 2.6 and 2.7.
    - **end if**
  - **until** $\texttt{accepted} = \texttt{true}$ or a failure is reported
  - **if** $\texttt{accepted} = \texttt{true}$ **then**
    - At a current change, apply the prescribed event reinitialization.
    - Choose the next controller or startup step and set $n \leftarrow n + 1$.
  - **end if**
- **end while**

(A1) The exact semi-discrete solution remains in a compact subset of $0 < c_s < c_{\max}$ and $c_e > 0$ and is $C^3$ in time.

(A2) The constitutive functions and finite-volume coefficient maps are $C^3$ on an open neighborhood of the exact trajectory.

(A3) The gauge-fixed algebraic Jacobian $\mathsf{G}_z = \partial_{\mathbf{z}} \mathbf{g}_h$ is nonsingular with a uniformly bounded inverse, so Eq. (70) is locally index one.

(A4) The constant-step analysis starts from two consecutive numerical states at $t^{n_0-1}$ and $t^{n_0}$ whose differential and algebraic errors are $O(\Delta t^2)$.

Let $\mathbf{U}(t)$ denote the exact semi-discrete trajectory in the latent coordinates of Eq. (45) through the maps in Eq. (15), and let $d^k := \|\mathbf{U}^k - \mathbf{U}(t^k)\|$, $e_y^k := \|\mathbf{y}^k - \mathbf{y}(t^k)\|$, and $e_z^k := \|\mathbf{z}^k - \mathbf{z}(t^k)\|$ be the latent, differential, and algebraic errors of an accepted state. On the compact set of (A1) the latent maps and their inverses are Lipschitz, so $d^k$ and $e_y^k + e_z^k$ bound each other up to constants, and all norms on the fixed grid are equivalent. A state lies in the $\rho$-neighborhood of $\mathbf{U}(t^k)$ if its distance from $\mathbf{U}(t^k)$ is at most $\rho$. For the trial step from $t^n$ to $t^{n+1}$, indexed like $\mathsf{K}^n$ in Eq. (52), the temperature-argument perturbation

$$\eta_T^n := \left|T^{n+1/2} - T(t^{n+1/2})\right| + \left|T_*^{n+1} - T(t^{n+1})\right|$$

collects the errors through which the thermal update enters the electrochemical step. This perturbation vanishes in the prescribed-temperature analysis of Theorem 3.2(i), where $T(t)$ is a given smooth function, the isothermal case included, evaluated exactly at $t^{n+1/2}$ and $t^{n+1}$.

### *3.1. Single-linearization consistency and constant-step convergence*

On a regular interval with constant step $\Delta t_n = \Delta t$, the physical predictors in Eqs. (59) and (60) reduce, for $\mathbf{q} = \mathbf{x}_s$ or $\mathbf{c}_e$, to

$$\widehat{\mathbf{q}}^{\,n+1/2} = \frac{3}{2}\mathbf{q}^n - \frac{1}{2}\mathbf{q}^{n-1}, \qquad \widehat{\mathbf{c}}_e^{\,n+1} = 2\mathbf{c}_e^n - \mathbf{c}_e^{n-1}, \tag{71}$$

and the latent coefficient arguments $\widehat{\boldsymbol{\Theta}}^{\,n+1/2}$, $\widehat{\mathbf{W}}^{\,n+1/2}$, and $\widehat{\mathbf{W}}^{\,n+1}$ are their logit and logarithmic images defined in Section 2.5. If the two history states are second-order accurate, Taylor expansion about the target time gives $\widehat{\mathbf{q}}^{\,n+1/2} = \mathbf{q}(t^{n+1/2}) + O(\Delta t^2)$ and $\widehat{\mathbf{c}}_e^{\,n+1} = \mathbf{c}_e(t^{n+1}) + O(\Delta t^2)$, and for $\Delta t$ small enough the predictors lie in the neighborhood of the exact trajectory in (A1)–(A2), where the Lipschitz bounds of the logit and logarithm transfer the same error to $\widehat{\boldsymbol{\Theta}}^{\,n+1/2}$, $\widehat{\mathbf{W}}^{\,n+1/2}$, and $\widehat{\mathbf{W}}^{\,n+1}$.

Since the concentration components of the increment system are assembly coordinates rather than accepted latent-coordinate differences, the exact assembly increment of one step from the exact history is defined as

$$\begin{aligned} \delta\boldsymbol{\Theta}_{\mathrm{ex}}^n &:= \mathsf{D}_\theta(t^n)^{-1}\left\{\mathbf{c}_s(t^{n+1}) - \mathbf{c}_s(t^n)\right\}, \\ \delta\mathbf{W}_{\mathrm{ex}}^n &:= \mathsf{D}_w(t^n)^{-1}\left\{\mathbf{c}_e(t^{n+1}) - \mathbf{c}_e(t^n)\right\}, \end{aligned} \qquad \delta\mathbf{U}_{\mathrm{ex}}^n := \left(\delta\boldsymbol{\Theta}_{\mathrm{ex}}^n, \delta\mathbf{W}_{\mathrm{ex}}^n, \Delta\Phi_s^n, \Delta\Phi_e^n\right)^\top, \tag{72}$$

where $\Delta\Phi_s^n = \Phi_s(t^{n+1}) - \Phi_s(t^n)$ and $\Delta\Phi_e^n = \Phi_e(t^{n+1}) - \Phi_e(t^n)$, so that inserting $\delta\mathbf{U}_{\mathrm{ex}}^n$ reproduces the exact physical endpoint state.

**Proposition 3.1** (Single-linearization consistency)**.** *Assume (A1)–(A3) on a regular interval, let* $\mathsf{L}(\mathbf{y}, T) = \mathrm{diag}(\mathsf{L}_r, -\mathsf{L}_x)$ *be the transport matrix of Eqs.* (41)*–*(42) *with its coefficients evaluated at* $(\mathbf{y}, T)$*, and let* $\mathcal{F}(\mathbf{y}, T) = \mathsf{L}(\mathbf{y}, T)\mathbf{y}$*. Consider one constant step assembled by Eqs.* (49)*–*(52) *from the exact history state $\mathbf{U}(t^n)$, with a midpoint coefficient state $\mathbf{y}_{\mathrm{co}} = \mathbf{y}(t^{n+1/2}) + O(\Delta t^2)$, an endpoint electrolyte coefficient state within $O(\Delta t^2)$ of $\mathbf{c}_e(t^{n+1})$, coefficient temperatures $T_m$ and $T_*^{n+1}$ with $|T_m - T(t^{n+1/2})| + |T_*^{n+1} - T(t^{n+1})| \leq \eta_T^n$, and the exact assembly increment $\delta \mathbf{U}_{\mathrm{ex}}^n$ of Eq.* (72) *inserted.*

*(i) The midpoint transport flux satisfies*

$$\mathsf{L}(\mathbf{y}_{\mathrm{co}}, T_m) \left[ \frac{\mathbf{y}(t^n) + \mathbf{y}(t^{n+1})}{2} \right] = \frac{\mathcal{F}(t^n) + \mathcal{F}(t^{n+1})}{2} + O(\Delta t^2 + \eta_T^n). \tag{73}$$

*(ii) The linearized reaction and cation-flux sources satisfy*

$$\widehat{\mathbf{j}}^{\,n+1} = \mathbf{j}(t^{n+1}) + O(\Delta t^2 + \eta_T^n), \qquad \widehat{(\mathsf{T}\mathbf{j})}^{\,n+1} = (\mathsf{T}\mathbf{j})\,(t^{n+1}) + O(\Delta t^2 + \eta_T^n), \tag{74}$$

*the endpoint charge operators differ from the exact ones by $O(\Delta t^2 + \eta_T^n)$, and the linearized charge rows leave an $O(\Delta t^2 + \eta_T^n)$ residual in $\mathbf{g}_h = \mathbf{0}$.*

*Consequently, for $O(\Delta t^2)$-accurate coefficient temperatures, the differential balances have an $O(\Delta t^3)$ local defect after the two differential rows of Eq.* (52) *are multiplied by $\Delta t$, the scaling $\mathsf{D}_{\Delta t}$ of Eq.* (B.2)*, and the algebraic constraint has an $O(\Delta t^2)$ endpoint residual.*

The latent images of the physical predictors in Eq. (71), evaluated on exact histories, satisfy the coefficient-state hypotheses by the estimate just given, the temperature hypothesis holds with $\eta_T^n = 0$ for a prescribed temperature, and Appendix B proves both parts. Combined with the uniform solvability of Lemma B.1, this consistency yields the one-step stability estimate of Lemma B.2. The differential error obeys a recurrence with three levels of memory, amplification factor $1 + C\Delta t$, and local term $C\Delta t^3$, and the algebraic error is bounded by the differential errors of the three latest levels plus $C\Delta t^2$, where $C$ denotes a generic positive constant that is independent of $\Delta t$ but may depend on the fixed spatial grid, the regular interval, and the neighborhood radius. A finite-memory discrete Gronwall argument then gives the following result.

**Theorem 3.2** (Constant-step convergence)**.** *Assume (A1)–(A4) on a smooth regular segment containing $[t^{n_0-1}, t^N]$, with the retained endpoint sources of Section 2.2 and a sufficiently small constant step $\Delta t$. The linear systems are solved exactly, and the physical updates are not modified.*

*(i) If $T(t)$ is prescribed and smooth, then*

$$\max_{n_0 \leq n \leq N} \left( e_y^n + e_z^n \right) \leq C\Delta t^2. \tag{75}$$

*(ii) Let $\varepsilon^{n+1/2} = |T^{n+1/2} - T(t^{n+1/2})|$. If, for the coupled electrothermal update, the exact temperature and heat source are $C^3$, the same segment contains $t^{n_0-3/2}$ and $t^{n_0-1/2}$ and the temperatures stored at these half levels have $O(\Delta t^2)$ errors, $C_A(T)$ is bounded below by $C_{A,\min} > 0$ on the coefficient-temperature neighborhood, and $h_A \geq 0$, then*

$$\max_{n_0 \leq n \leq N} \left( e_y^n + e_z^n + \varepsilon^{n-1/2} \right) \leq C \Delta t^2. \tag{76}$$

*Proof sketch.* Part (i) follows from the stability estimate above by induction inside the solvability neighborhood of Lemma B.1. For part (ii), the centered thermal relation propagates $\varepsilon^{n+1/2}$ with a cooling factor of modulus at most one, and the linear endpoint evaluation of Eq. (24) bounds $\eta_T^n$ by $C(\varepsilon^{n+1/2} + \varepsilon^{n-1/2}) + C\Delta t^2$, so the thermal recursion and the perturbed electrochemical recurrence combine into a recurrence with three levels of memory for $e_y^n + \varepsilon^{n-1/2}$, to which the same estimate applies. Appendix B gives the complete proof. $\square$

The update is a linearly implicit extrapolated Crank–Nicolson method in the sense of [48–50], in which the transport and charge operators, which multiply quantities of order one, are evaluated at second-order predictors, whereas the kinetic derivative matrices, whose coefficient errors multiply an $O(\Delta t)$ increment, are evaluated at the predicted midpoint concentrations and the accepted potentials. Theorem 3.2 carries the classical argument to the fixed-grid index-1 DAE with its endpoint algebraic residual, retained old-level sources, and staggered thermal update, using index-1 local solvability [58] and a finite-memory discrete Gronwall estimate [59]. Being confined to a fixed spatial grid and sufficiently small constant steps on a regular interval, the theorem does not cover a general Rosenbrock–W approximation, a Jacobian factorization retained over several steps, the adaptive controller, rejected trials, or event location, and does not provide unconditional stability, a mesh-uniform limit, or a discrete energy or entropy inequality. The discarded-half-step initialization of Eq. (61) lies outside the regular interval. Theorem 3.2 assumes the starting accuracy in (A4) and, for the coupled update, second-order starting half-level temperatures. Proposition 3.1 gives a differential local defect and an algebraic endpoint residual for the stated coefficient accuracy, not an error estimate for the initialization itself.

### *3.2. Discrete conservation*

The rows of Eqs. (41) and (42) are radial-cell- and through-thickness-cell-integrated balances, so that the inventory in Eq. (65) projects onto them through uniform test vectors. Let $\mathbf{u}_s \in \mathbb{R}^{PN_r}$ have the constant entry $3\varepsilon_{s,i}\Delta x_i/R_{p,i}^3$ on every radial cell of particle $i$, so that the solid and electrolyte parts of the inventory in Eq. (65) are $\mathbf{u}_s^T \mathsf{V} \mathbf{c}_s$ and $\mathbf{1}_N^T \mathsf{M}_e \mathbf{c}_e$, respectively. The assembled finite-volume operators satisfy the identities

$$
\begin{aligned}
\mathbf{u}_s^T \mathsf{L}_r &= \mathbf{0}^T, & \qquad \mathbf{u}_s^T \mathsf{Q}_r &= \mathbf{1}_P^T \mathsf{A}, \\
\mathbf{1}_N^T \mathsf{L}_x &= \mathbf{0}^T, & \qquad \mathbf{1}_N^T \mathsf{E}^\top \mathsf{A} &= \mathbf{1}_P^T \mathsf{A},
\end{aligned}
\tag{77}
$$

and, for every reaction vector $\mathbf{j}$,

$$
\mathbf{1}_N^T \mathsf{T}_{t^+} \mathbf{j} = \left. \frac{t^+ i_e}{F} \right|_{x=L} - \left. \frac{t^+ i_e}{F} \right|_{x=0} = 0. \tag{78}
$$

The first line follows from the pairwise cancellation of the interior radial fluxes under the uniform particle weights and from the spherical identity $u_{s,i} R_{p,i}^2 = 3\varepsilon_{s,i} \Delta x_i / R_{p,i} = a_{s,i} \Delta x_i$, while the second line and Eq. (78) follow from the pairwise cancellation of the interior face fluxes and from $i_e = 0$ at both collectors. The boundary identity also holds for the linearized cation-flux representation in Eq. (51), because the columns of $\mathsf{T}_j^n$ have the same accumulated-difference structure, and for the reevaluated source $\mathbf{j}^n$, because the collector faces carry $i_e = 0$ by definition of the accumulated current in Eq. (30).

**Theorem 3.3** (Discrete lithium balance)**.** *Let* $\mathbf{r}_\theta^{n+1}$ *and* $\mathbf{r}_W^{n+1}$ *denote the residuals of Eqs.* (41) *and* (42)*, left side minus right side, at the solved increment of an accepted step (before any modification) with the linearized flux* $\widehat{\mathbf{j}}^{\,n+1}$*, and let* $\rho_{n+1} := \mathbf{u}_s^T \mathbf{r}_\theta^{n+1} + \mathbf{1}_N^T \mathbf{r}_W^{n+1}$*. If the near-zero-electrolyte control of Section 2.6 zeroes the increments* $\delta W_i$*,* $i \in \mathcal{F}_{\mathrm{dep}}$*, let* $\delta_{n+1}^{\mathrm{mod}} := -\sum_{i \in \mathcal{F}_{\mathrm{dep}}} \varepsilon_{e,i} \Delta x_i \, c_{e,i}^n \, \delta W_i$*, and let* $\delta_{n+1}^{\mathrm{mod}} := 0$ *otherwise. The assembled mass balances then have the following properties, independently of the step-size sequence and of the nonlinear defect of the reconstructed endpoint state.*

*(i) If every accepted step is solved exactly and unmodified, so that* $\rho_{k+1} = \delta_{k+1}^{\mathrm{mod}} = 0$*, then*

$$
\mathcal{M}_{\mathrm{Li}}^n = \mathcal{M}_{\mathrm{Li}}^0 \qquad \textit{for every accepted level } n. \tag{79}
$$

*(ii) In general,*

$$
\mathcal{M}_{\mathrm{Li}}^{n+1} - \mathcal{M}_{\mathrm{Li}}^n = \Delta t_n \, \rho_{n+1} + \delta_{n+1}^{\mathrm{mod}}. \tag{80}
$$

Both identities are proved in Appendix B by applying the same uniform test vectors to the assembled balances. The invariant is exact rather than accurate to the order of the scheme, and, apart from roundoff, any observed inventory drift is therefore determined by the projected linear-solve residual or by an explicitly declared mass modification. Note that the identity does not depend on the convergence of a nonlinear iteration. For a fully implicit scheme solved by Newton iteration, the corresponding discrete conservation holds only up to the residual tolerance of that iteration when the assembled balances hold only approximately at the returned iterate [32], whereas the exact particle-scale conservation proved for spherical diffusion schemes [60] does not by itself cover the electrolyte balance and the transference term. An iteration whose every step solves the assembled linearized balances exactly instead retains the identity at any stopping tolerance, as the Newton CN–STD reference of Section S2 of the Supplementary Material verifies.

### *3.3. Block equivalence*

The block algorithm of Section 2.4.3 is the solver actually executed, so the estimates above apply to it only if it returns the increment of the monolithic system, which the following proposition confirms.

**Proposition 3.4** (Exact block-LU equivalence)**.** *If $\mathsf{K}_\theta^n$, $\widehat{\mathsf{K}}_W^n$, and $\mathsf{S}_\Phi^n$ are nonsingular, the block algorithm in Eqs.* (57) *and* (58) *returns the unique increment of the monolithic system* (52).

*Proof.* The product of the factors in Eq. (55) equals $\mathsf{K}^n$ blockwise. Nonsingularity of the three pivots therefore makes $\mathsf{K}^n = \mathsf{L}^n \mathsf{U}^n$ nonsingular, and the lower and upper triangular solves return its unique solution. Lemma B.1 supplies these pivot conditions over the time levels of Theorem 3.2. $\square$

## 4. Numerical results

The numerical study begins with a representative electrothermal discharge, which defines the physical response evaluated in the subsequent tests. Fixed-step refinement then quantifies the temporal and spatial accuracy of the present scheme, and tolerance and work–precision studies assess the adaptive controller. Throughout, CN–STD denotes the staggered Crank–Nicolson discretization of Section 2, Direct CN–STD denotes the variant of Section S1 of the Supplementary Material that stores and assembles the physical concentrations instead of $(\boldsymbol{\Theta}, \mathbf{W})$, and Newton CN–STD denotes the iterated reference of Section S2 of the Supplementary Material, which repeats the one-pass update under the stated stopping criteria. The near-zero-electrolyte modification of Section 2.6 acts only at the minimum step and is disabled in every calculation reported in this section, so that Theorem 3.3(i) applies to every reported lithium drift. The verified calculations are extended to rate and ambient-temperature sweeps with PyBaMM and the experimental discharge data of O'Regan et al. [6]. Finally, a rate–temperature protocol-completion study examines cutoff completion and accepted-state admissibility outside the experimental range, but this last calculation is not used for physical validation.

### *4.1. Reference electrothermal discharge*

As the reference case, we consider a 1C discharge from $25^\circ$C to the 2.5 V cutoff. Unless a refinement study states otherwise, all calculations use $(N_n, N_s, N_p)/N_r = (56, 12, 48)/64$, hereafter called the baseline grid. BEST-P2D and PyBaMM use the same initial state, applied current, cooling condition, O'Regan et al. [6] base parameters, and baseline grid. The BEST-P2D calculation uses a fixed step of $\Delta t = 0.125$ s and terminates at the first accepted endpoint at or below 2.5 V. PyBaMM provides an independently developed method-of-lines implementation with the adaptive IDAKLU BDF integrator. The PyBaMM calculation uses the default relative and absolute tolerances of $10^{-4}$ and $10^{-6}$, respectively, a root tolerance of $10^{-6}$, and the 2.5 V terminal-voltage event defined by the discharge experiment. PyBaMM uses the constitutive functions distributed with its `ORegan2022` parameter set without modification. The constitutive relations, numerical continuations, and solver settings used by BEST-P2D are documented in Section S4 of the Supplementary Material.

Figure 3 shows the terminal voltage and cell temperature histories for the reference discharge. Upon application of the discharge current, the voltage shows an initial polarization response and then decreases gradually over most of the loaded interval, followed by a rapid decrease toward cutoff. The cell temperature rises throughout the discharge and peaks near cutoff. The two numerical histories are nearly indistinguishable on the scale of the graph, whereas the experimental histories retain the observed cell-to-cell variation. One experimental temperature history remains about 3 K below the other two and is retained in the comparison.

Table 1 compares the capacity, cutoff time, voltage error, and temperature error on the matched baseline grid. In this comparison, the code-to-code errors use the common interval ending at the earlier cutoff, each peak temperature is evaluated no later than the cutoff of its own trace, and the experimental entries give the sample mean and cell-to-cell standard deviation. This cutoff-limited definition differs from the complete discharge–rest maximum reported later in Table 5. The two numerical solutions give a voltage RMSE of 0.3886 mV and a temperature RMSE of 0.04180 K, and their cutoff times differ by about 0.4 s, while the relative lithium-inventory drift of BEST-P2D is $6.834 \times 10^{-16}$. The close agreement in both voltage and temperature shows that the two independent implementations produce nearly identical coupled reference responses. However, the model–experiment differences are larger than the code-to-code differences, particularly near the terminal voltage drop and in the experimental temperature spread.

### *4.2. Temporal and spatial error analysis*

The temporal and spatial refinement calculations use fixed time steps, one source linearization, and one coupled increment solve per trial. The reference errors reported below therefore contain both the nonlinear endpoint defect of the reconstructed state and the truncation error of the time difference, each of which is bounded by the same order in the analysis of Section 3.

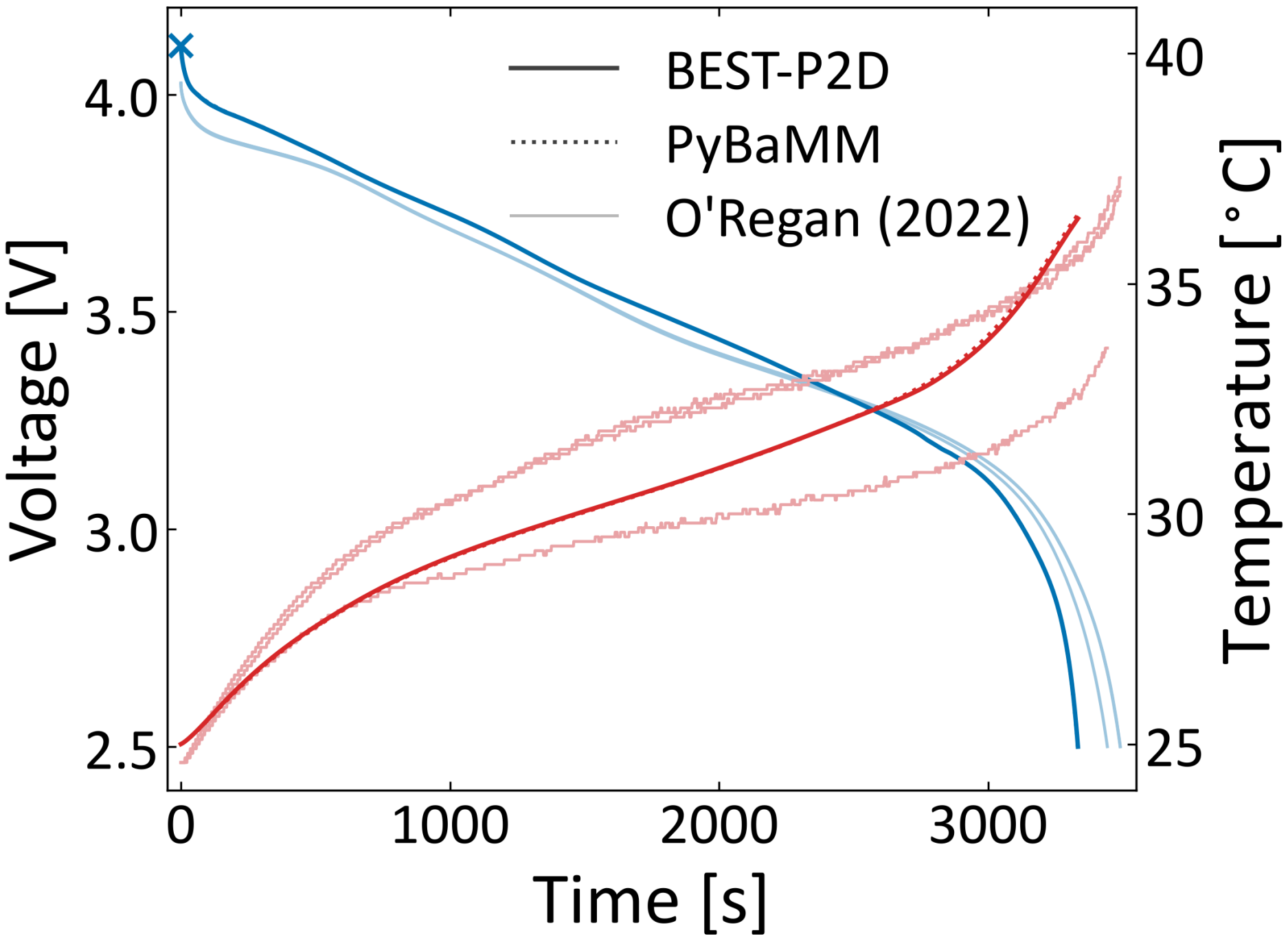

Figure 3: Terminal voltage and cell temperature for the reference 1C discharge at 25°C. Blue and red histories denote voltage and temperature, respectively, and dark solid, dotted, and light curves denote BEST-P2D, PyBaMM, and the measurements of O'Regan et al. [6]. The cross marks current application at $t = 0$.

Table 1: Capacity, cutoff time, and voltage and temperature errors for the reference 1C discharge at 25°C. Peak temperatures are evaluated no later than the 2.5 V cutoff of each trace. BEST-P2D is the numerical error reference, RMSE denotes root-mean-square error, and entries with ± give the sample mean and one standard deviation across the retained cells.

| Source | Capacity [Ah] | Cutoff [s] | $V$ RMSE [mV] | max $\lvert\Delta V\rvert$ [mV] | Peak $T$ [°C] | $T$ RMSE [K] |
|---|---|---|---|---|---|---|
| BEST-P2D | 4.631 | 3334 | – | – | 36.42 | – |
| PyBaMM | 4.630 | 3334 | 0.3886 | 3.440 | 36.49 | 0.04180 |
| O'Regan (2022) | $4.827 \pm 0.03842$ | $3475 \pm 27.66$ | 52.14 | 381.7 | $35.97 \pm 2.055$ | 1.207 |

We define the errors in the physical variables using the phase measures of the finite-volume balances, and the electrolyte, bulk-solid, and surface-trace errors at time $t_\ell$ can be written as

$$
\begin{aligned}
\|e_{e,\ell}\|_e^2 &= \frac{\sum_i \varepsilon_{e,i}\Delta x_i \left(c_{e,i,\ell} - c_{e,i,\ell}^{\mathrm{ref}}\right)^2}{c_{e,0}^2 \sum_i \varepsilon_{e,i}\Delta x_i}, \\
\|e_{s,\ell}\|_s^2 &= \frac{\sum_{i\in\mathcal{E}} \varepsilon_{s,i}\Delta x_i \sum_{m=1}^{N_r} \omega_{i,m}^r \left(x_{s,i,m,\ell} - x_{s,i,m,\ell}^{\mathrm{ref}}\right)^2}{\sum_{i\in\mathcal{E}} \varepsilon_{s,i}\Delta x_i}, \\
\|e_{s,\ell}^{\mathrm{surf}}\|_{\Gamma_s}^2 &= \frac{\sum_{i\in\mathcal{E}} a_{s,i}\Delta x_i \left(x_{s,i,\ell}^{\mathrm{surf}} - x_{s,i,\ell}^{\mathrm{surf,ref}}\right)^2}{\sum_{i\in\mathcal{E}} a_{s,i}\Delta x_i},
\end{aligned}
\tag{81}
$$

where $\ell$ is the sampled time index, $m = 1, \ldots, N_r$ is the radial-cell index, $\omega_{i,m}^r = \Delta(r^3)_{i,m}/R_{p,i}^3$ is the particle-shell volume fraction, and $\mathcal{E} = \mathcal{E}_n \cup \mathcal{E}_p$, with $\mathcal{E}_k$ the control volumes in electrode $k \in \{n, p\}$.

For a temporal comparison, we define the temporal reference error as

$$E_{q,h}^2 = \frac{1}{T_h - t_s} \sum_n \int_{t_n}^{t_{n+1}} \left\| \mathcal{I}_h q_h(t) - \mathcal{I}_{\mathrm{ref}} q_{\mathrm{ref}}(t) \right\|_q^2 \, \mathrm{d}t, \tag{82}$$

where $\mathcal{I}_h q_h$ and $\mathcal{I}_{\mathrm{ref}} q_{\mathrm{ref}}$ denote the piecewise-linear reconstructions on the native time levels of the $h$ solution and the reference solution, respectively. The integration begins at $t_s = 32$ s, and $T_h$ is the last native time level supported by both the electrochemical and staggered-temperature histories before cutoff. Within each interval, we integrate the resulting quadratic squared difference exactly on the union of the two native time-knot sets. The same construction is applied to the voltage in mV and the temperature in K, and the temperature error uses the native half-integer thermal time grids.

For a spatial comparison, we define the spatial reference error as

$$E_{q,G}^2 = \frac{1}{T_G - t_s} \sum_n \int_{t_n}^{t_{n+1}} \left\| \mathcal{I}_G q_G(t) - \mathcal{R}_G \mathcal{I}_{\mathrm{ref}} q_{\mathrm{ref}}(t) \right\|_q^2 \, \mathrm{d}t, \tag{83}$$

where $\mathcal{R}_G$ denotes the conservative finite-volume restriction from the reference grid to grid G, and the restriction uses the same phase measures as Eq. (81). The electrochemical solutions share the fixed 0.25 s endpoint time grid, and we integrate their piecewise-linear difference exactly on every native interval. The voltage is a scalar and requires no grid restriction, whereas the temperature is integrated on the union of the native staggered half-level knots. The resulting reference-solution errors quantify the absolute discrepancy at each reported resolution. For a triplet of resolutions $h$, $h/2$, and $h/4$, the common-interval self-convergence order is defined as $p = \log_2\{E(q_h - q_{h/2})/E(q_{h/2} - q_{h/4})\}$, where both differences are measured with the norms above on the common time interval of the triplet. The finite reference error can affect ratios of tabulated errors, so we use this common-interval self-convergence estimate to assess the order.

To quantify the temporal accuracy of the present scheme, a fixed-step refinement study is performed on the baseline grid with steps from 8 to 0.125 s and a 0.0625 s reference, and each error is integrated from 32 s to its step-specific $T_h$. The calculations with steps through 4 s reach the first accepted endpoint at or below cutoff, whereas the 8 s calculation reaches a bounded coefficient-predictor stop at 3120 s, so that its error interval ends at the last supported native level, $T_h = 3112$ s. Table 2 presents the temporal errors for the 1C discharge at $25^\circ$C. As $\Delta t$ decreases from 8 to 0.125 s, the voltage error decreases from 1.609 to $1.424 \times 10^{-4}$ mV and the normalized electrolyte error from $7.929 \times 10^{-3}$ to $5.433 \times 10^{-7}$, and the solid-concentration and temperature errors decrease in the same manner. The common-interval self-convergence orders of the 0.25/0.125/0.0625 s triplet are 1.971, 2.283, 1.986, 2.009, and 1.921 for voltage, electrolyte concentration, bulk stoichiometry, surface stoichiometry, and temperature, respectively. The measured orders are therefore consistent with second-order temporal accuracy.

Table 2: Temporal errors for the 1C discharge at 25°C on the baseline grid. The $\Delta t = 0.0625$ s solution is the reference, $h = \Delta t$, and $T_h$ is the last native time supported by step $h$. The electrolyte and stoichiometry errors are dimensionless.

| $h$ [s] | $T_h$ [s] | $E_V$ [mV] | $E_{c_e}$ | $E_{x_s}$ | $E_{x_s^{\text{surf}}}$ | $E_T$ [K] |
|---|---|---|---|---|---|---|
| 8 | 3112 | $1.609 \times 10^{0}$ | $7.929 \times 10^{-3}$ | $1.955 \times 10^{-3}$ | $2.005 \times 10^{-3}$ | $1.238 \times 10^{-2}$ |
| 4 | 3332 | $1.690 \times 10^{-1}$ | $1.893 \times 10^{-3}$ | $3.056 \times 10^{-4}$ | $3.755 \times 10^{-4}$ | $9.465 \times 10^{-4}$ |
| 2 | 3332 | $4.303 \times 10^{-2}$ | $3.852 \times 10^{-4}$ | $7.918 \times 10^{-5}$ | $1.130 \times 10^{-4}$ | $2.110 \times 10^{-4}$ |
| 1 | 3333 | $1.108 \times 10^{-2}$ | $8.011 \times 10^{-5}$ | $2.176 \times 10^{-5}$ | $3.269 \times 10^{-5}$ | $4.820 \times 10^{-5}$ |
| 0.5 | 3333.5 | $2.835 \times 10^{-3}$ | $1.627 \times 10^{-5}$ | $5.602 \times 10^{-6}$ | $8.299 \times 10^{-6}$ | $1.225 \times 10^{-5}$ |
| 0.25 | 3333.75 | $6.983 \times 10^{-4}$ | $3.188 \times 10^{-6}$ | $1.358 \times 10^{-6}$ | $1.968 \times 10^{-6}$ | $3.084 \times 10^{-6}$ |
| 0.125 | 3333.875 | $1.424 \times 10^{-4}$ | $5.433 \times 10^{-7}$ | $2.742 \times 10^{-7}$ | $3.919 \times 10^{-7}$ | $6.446 \times 10^{-7}$ |

Table 3: Spatial errors for the 1C discharge at 25°C with $\Delta t = 0.25$ s. G1–G4 are compared with G5 = $(224, 48, 192)/256$ over 32–3199.75 s. The concentration errors are dimensionless.

| | $(N_n, N_s, N_p)/N_r$ | $E_V$ [mV] | $E_{c_e}$ | $E_{x_s}$ | $E_{x_s^{\text{surf}}}$ | $E_T$ [K] |
|---|---|---|---|---|---|---|
| G1 | $(14, 3, 12)/16$ | $8.573 \times 10^{1}$ | $2.222 \times 10^{-2}$ | $1.026 \times 10^{-1}$ | $1.074 \times 10^{-1}$ | $1.433 \times 10^{0}$ |
| G2 | $(28, 6, 24)/32$ | $1.481 \times 10^{1}$ | $1.150 \times 10^{-2}$ | $4.474 \times 10^{-2}$ | $6.486 \times 10^{-2}$ | $2.564 \times 10^{-1}$ |
| G3 | $(56, 12, 48)/64$ | $2.237 \times 10^{0}$ | $3.463 \times 10^{-3}$ | $9.677 \times 10^{-3}$ | $1.266 \times 10^{-2}$ | $3.081 \times 10^{-2}$ |
| G4 | $(112, 24, 96)/128$ | $3.365 \times 10^{-1}$ | $6.262 \times 10^{-4}$ | $1.459 \times 10^{-3}$ | $2.236 \times 10^{-3}$ | $3.853 \times 10^{-3}$ |

Spatial errors are evaluated with $\Delta t = 0.25$ s on through-thickness and particle grids refined proportionally from G1 = $(14, 3, 12)/16$ to G5 = $(224, 48, 192)/256$. G3 is the baseline grid, and the G5 solution is used as the reference. The spatial error norm in Eq. (83) is integrated from 32 to 3199.75 s, which is the final common time supported by the electrochemical and staggered-temperature histories. Table 3 presents the spatial errors for the 1C discharge at 25°C. As the grid is refined from G1 to G4, the voltage error decreases from 85.73 to 0.3365 mV and the normalized electrolyte error from $2.222 \times 10^{-2}$ to $6.262 \times 10^{-4}$, and the bulk-stoichiometry, surface-stoichiometry, and temperature errors decrease in the same manner. The electrolyte error decreases more slowly over G1–G3, where the separator contains only three, six, and twelve cells, and the order estimates therefore use the finest triplet. The common-interval self-convergence orders of the G3/G4/G5 triplet are 2.516, 2.215, 2.543, 2.276, and 2.808 for voltage, electrolyte concentration, bulk stoichiometry, surface stoichiometry, and temperature, respectively. The estimated convergence orders are therefore consistent with second-order spatial accuracy.

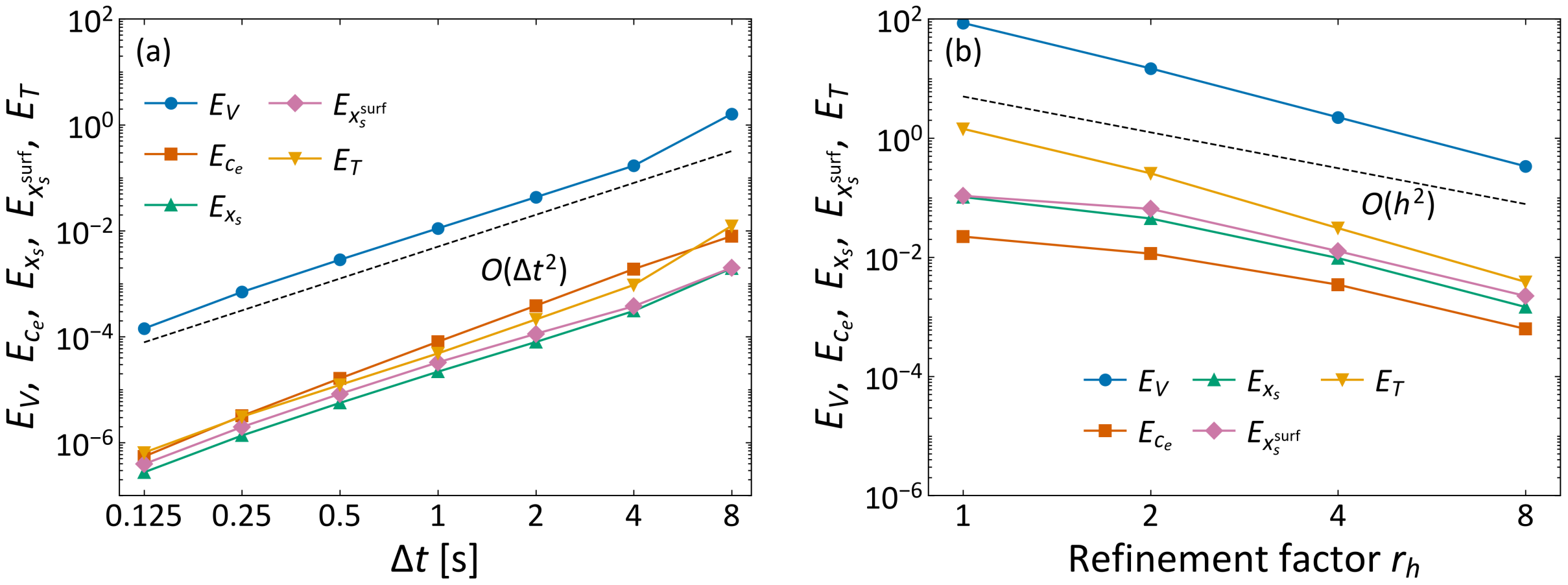

Figure 4: Error convergence for the 1C discharge at 25°C: (a) temporal refinement and (b) proportional spatial refinement. Circles, squares, upward triangles, diamonds, and downward triangles denote $E_V$, $E_{c_e}$, $E_{x_s}$, $E_{x_s^{\mathrm{surf}}}$, and $E_T$, respectively, and dashed lines show second-order guides.

Figure 4 shows the temporal and spatial error sequences for the five monitored quantities. The voltage and temperature errors are reported in mV and K, respectively, whereas the electrolyte and stoichiometry errors are dimensionless. The temporal sequence uses the baseline-grid steps and the 0.0625 s reference on each supported native interval, while the spatial sequence uses G1–G4 and the G5 reference over 32–3199.75 s, where $r_h = 1, 2, 4, 8$ denotes G1–G4. Over the fine-refinement ranges, both sequences show second-order accuracy for all five quantities.

### *4.3. Adaptive performance*

The adaptive controller lies outside the constant-step scope of Theorem 3.2, so its accuracy and cost are assessed numerically. We use the baseline grid for the 1C discharge at 25°C over 32–3200 s, with the fixed $\Delta t = 0.125$ s solution as the reference. The voltage and temperature errors are time RMS differences between piecewise-linear interpolants of the accepted states. Because the comparison ends before cutoff, the reported errors exclude cutoff-time differences. The tolerance study uses $f_{\max} = 1.10$ (the production growth limit of the released solver), a 0.125 s startup step, a prescribed minimum step of $10^{-3}$ s, and an accepted-step upper bound of 60 s. The work measure $N_{\mathrm{solve}}$ counts all block-LU solves, including accepted and rejected trials and the discarded provisional half-step startup solve. The reported wall times are minima over three single-core repetitions on one Intel Core Ultra 7 255H processor with single-threaded linear algebra and the compiled tridiagonal kernel. One trial costs 6.0–8.0 ms across the fixed and adaptive settings and repeated runs. The solve counts ($N_{\mathrm{solve}}$) reported here and in the Direct CN–STD study of Section S1 of the Supplementary Material therefore convert to wall time at this rate, since Direct CN–STD shares the block solution of Section 2.4.3. Table 4 presents the response to $\epsilon_{\mathrm{hist}}$ under these settings. As $\epsilon_{\mathrm{hist}}$ decreases, both errors decrease while the rejected trials and $N_{\text{solve}}$ increase. The $10^{-4}$ result lies between the higher-error $10^{-3}$ result and the higher-work $10^{-5}$ result, so we retain $\epsilon_{\text{hist}} = 10^{-4}$ as an intermediate error–work setting for the subsequent adaptive calculations.

Table 4: Adaptive tolerance response for the 1C discharge at $25^\circ$C on the baseline grid over 32–3200 s, with $f_{\max} = 1.10$ and the fixed $\Delta t = 0.125$ s reference. The quantity $N_{\text{solve}}$ counts the block-LU solves from accepted and rejected trials and the startup initialization. The quantities $\Delta t_{\text{acc,min}}$ and $\Delta t_{\text{acc,max}}$ are the minimum and maximum accepted steps. The wall time $t_{\text{wall}}$ is the minimum of three single-core repetitions.

| $\epsilon_{\text{hist}}$ | rejected | $N_{\text{solve}}$ | $t_{\text{wall}}$ [s] | $\Delta t_{\text{acc,min}}$ [s] | $\Delta t_{\text{acc,max}}$ [s] | $E_V$ [mV] | $E_T$ [K] |
|---|---|---|---|---|---|---|---|
| $10^{-3}$ | 2 | 349 | 2.35 | 0.125 | 19.53 | $1.285 \times 10^{0}$ | $2.907 \times 10^{-2}$ |
| $10^{-4}$ | 8 | 641 | 4.33 | 0.125 | 11.82 | $6.024 \times 10^{-2}$ | $1.711 \times 10^{-3}$ |
| $10^{-5}$ | 119 | 1732 | 12.0 | 0.1027 | 5.502 | $1.397 \times 10^{-2}$ | $2.162 \times 10^{-4}$ |

Figure 5 compares the fixed-step and adaptive work–precision on the same grid, reference, time interval, and error definition. The fixed-step set uses $\Delta t \in \{4, 2, 1, 0.5, 0.25\}$ s, while the adaptive set combines $\epsilon_{\text{hist}} \in \{10^{-3}, 10^{-4}, 10^{-5}\}$ with $f_{\max} \in \{1.05, 1.10, 1.25, 1.50\}$. All 12 adaptive calculations cover the complete interval, so the comparison is not affected by early termination. At $\epsilon_{\text{hist}} = 10^{-4}$, $f_{\max} = 1.25$ uses the fewest solves, $f_{\max} = 1.05$ gives the smallest temperature error, and $f_{\max} = 1.10$ gives the smallest voltage error, so no single value of $f_{\max}$ minimizes the work and both errors. At comparable work, the retained $(10^{-4}, 1.10)$ adaptive calculation gives a smaller voltage error but a larger temperature error than the fixed $\Delta t = 4$ s calculation. Adaptive stepping therefore improves voltage work–precision in this test, whereas fixed-step integration remains competitive for temperature, so that the comparison does not support a universal efficiency advantage for either approach.

The cost of the single linearization is assessed against Newton CN–STD in Section S2 of the Supplementary Material. Table S1 compares full 1C discharges with steps from 4 to 0.125 s. Over the common interval 0–3332 s, the voltage RMS difference decreases at approximately second order, with fine-sequence orders 2.017, 2.032, and 2.025. The Newton-to-BEST-P2D solve ratio increases from 2.015 at $\Delta t = 0.125$ s to 4.296 at $\Delta t = 4$ s. Table S2 reports the separately measured completion costs and wall times.

### *4.4. Cross-code comparison and experimental evaluation*

The reference-case comparison is extended to $C \in \{0.5, 1, 2\}$ at $25^\circ$C and $T_\infty \in \{0, 10, 25\}^\circ$C at 1C. Each constant-current discharge is followed by rest to include voltage recovery, the thermal response to current interruption, and cooling. All calculations use the baseline grid and O'Regan et al. [6] base parameters specified in Section 4.1. PyBaMM also retains the integrator, tolerances, terminal-voltage event, and property implementation defined there. BEST-P2D uses tolerance $10^{-4}$, a 0.125 s startup and event-restart step, a $10^{-3}$ s minimum step, growth limit 1.25, and the temperature-history restart. The constant-current and rest upper bounds are $60/C$ s and 2.0 s, respectively. These settings are referred to below as the adaptive default, and the growth limit differs from the 1.10 retained in Section 4.3.

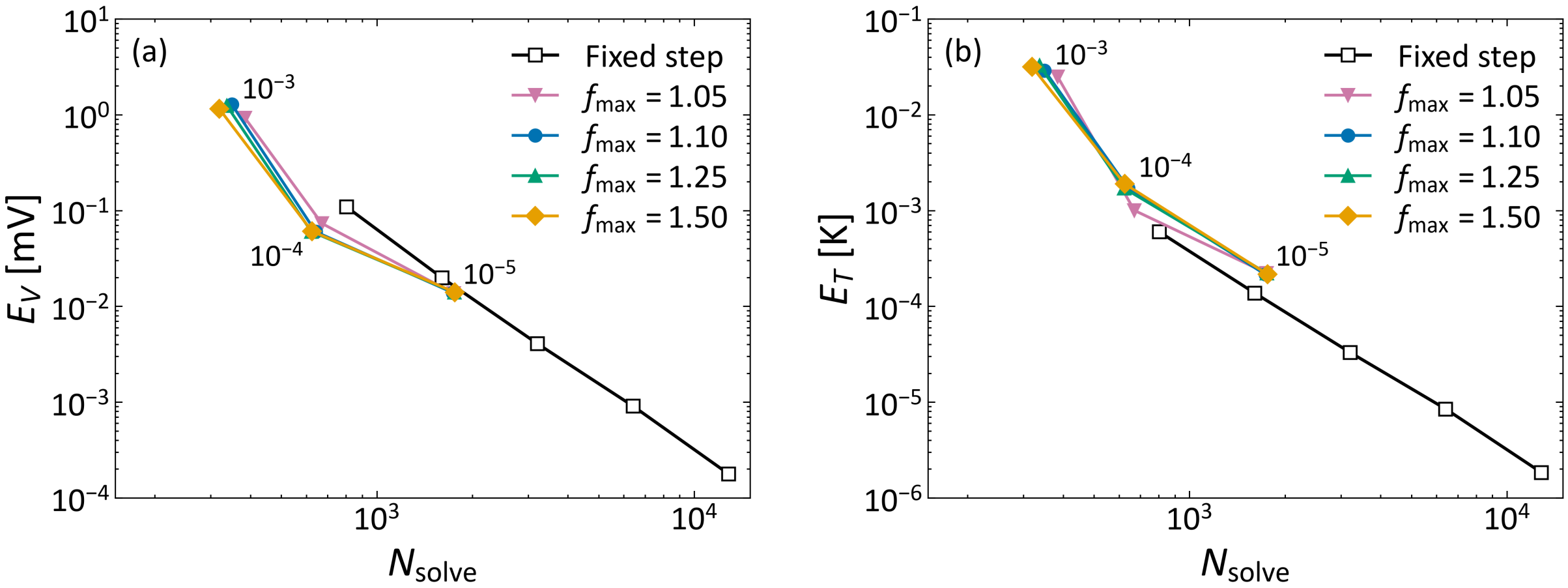

Figure 5: Work–precision results for the 1C discharge at $25^\circ$C on the baseline grid: (a) terminal-voltage error and (b) temperature error. Open squares denote fixed steps. Downward triangles, circles, upward triangles, and diamonds denote $f_{\max} = 1.05$, 1.10, 1.25, and 1.50, respectively. The labels $10^{-3}$, $10^{-4}$, and $10^{-5}$ identify the values of $\epsilon_{\text{hist}}$ on the $f_{\max} = 1.10$ curve.

Figure 6 compares BEST-P2D, PyBaMM, and the retained measurements for the rate and ambient-temperature sweeps. The histories begin at current application and continue through rest, and the cutoff is identified on each trace. Increasing the discharge rate reduces the voltage under load, shortens the loaded interval, and increases the temperature difference relative to ambient. At 1C, decreasing the ambient temperature reduces the voltage under load and advances the cutoff, while the absolute temperature histories remain ordered by ambient temperature. Current interruption is followed by voltage recovery and cooling in every condition, and the two numerical solutions reproduce the same rate and ambient-temperature ordering. These trajectory-level trends are consistent with the current- and temperature-dependent transport, kinetic, and heat-source terms of the common P2D model. However, the simulated post-cutoff voltage does not consistently agree with the measurements. The discrepancy is most pronounced at 2C, where both numerical solutions overpredict the recovery voltage.

Over the common discharge interval, the voltage RMS difference between the two implementations remains below 1.4 mV in four of the five conditions and reaches 4.412 mV at 2C, where the difference is concentrated during the rapid voltage decrease near cutoff and the maximum difference reaches 211.8 mV. This maximum reflects the steep terminal slope combined with the 13 s cutoff-time offset between the codes rather than a disagreement over the loaded interval. The capacity, peak-temperature, and cutoff entries of the two codes in Table 5 differ by at most 37 mAh, 0.35 K, and 13 s, so the matched-grid results show close agreement between the independent implementations.

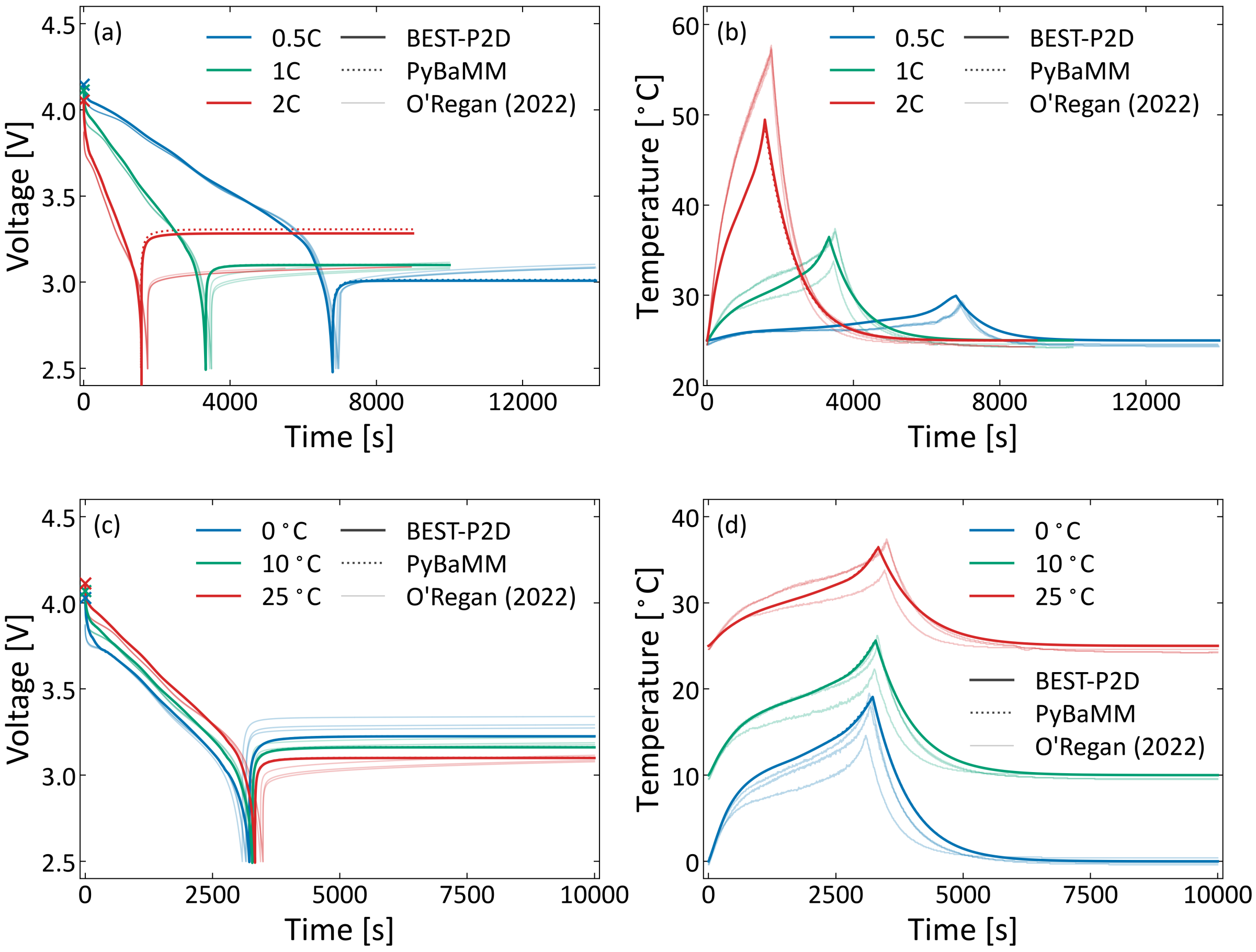

Figure 6: O'Regan discharge–rest comparisons: (a) voltage and (b) temperature for the 0.5C, 1C, and 2C sweeps at 25°C, and (c) voltage and (d) temperature for the 1C sweeps at 0, 10, and 25°C. Blue, green, and red denote increasing C-rate in (a,b) and increasing ambient temperature in (c,d). Dark solid, dotted, and light curves denote BEST-P2D, PyBaMM, and the measurements, respectively, and crosses mark current application.

Table 5 presents the delivered capacity, peak temperature, and cutoff time together with the cell-to-cell experimental scatter, with the experimental entries given as the sample mean and standard deviation. Peak temperature is evaluated over the complete discharge–rest record, explaining the small difference between the 1C, 25°C experimental value here and the cutoff-limited value in Table 1. The solver entries also differ slightly from Table 1 because the present calculations use the adaptive default rather than the fixed reference step. The chamber-specific heat-transfer coefficient reported by O'Regan et al. [6] is used without fitting to these evaluation cases. The BEST-P2D cutoff is the first accepted endpoint at or below 2.5 V, PyBaMM uses its event locator, and the experimental cutoff is the last sample of each retained discharge segment. The two codes give the same coupled rate and ambient-temperature trends in Table 5, and in every condition the code-to-code cutoff difference is smaller than the distance from the experimental mean. At 2C, both codes underpredict the measured peak temperature by more than 7 K while differing from each other by only 0.343 K.

Table 5: Capacity, peak temperature, and cutoff time for the retained O'Regan evaluation cases. Peak temperatures use the complete discharge–rest record, and entries with ± give the sample mean and one standard deviation across the retained cells.

| Condition | Capacity [Ah] | | | Peak $T$ [$^\circ$C] | | | Cutoff time [s] | | |
|---|---|---|---|---|---|---|---|---|---|
| | BEST-P2D | PyBaMM | O'Regan (2022) | BEST-P2D | PyBaMM | O'Regan (2022) | BEST-P2D | PyBaMM | O'Regan (2022) |
| 0.5C, 25$^\circ$C | 4.725 | 4.721 | $4.819 \pm 0.027$ | 29.95 | 29.97 | $29.20 \pm 0.14$ | 6804 | 6798 | $6939 \pm 39$ |
| 1C, 25$^\circ$C | 4.632 | 4.630 | $4.827 \pm 0.038$ | 36.42 | 36.49 | $36.07 \pm 1.97$ | 3335 | 3334 | $3475 \pm 28$ |
| 2C, 25$^\circ$C | 4.388 | 4.351 | $4.852 \pm 0.018$ | 49.45 | 49.11 | $57.20 \pm 0.51$ | 1580 | 1567 | $1747 \pm 7$ |
| 1C, 0$^\circ$C | 4.477 | 4.476 | $4.352 \pm 0.058$ | 19.08 | 19.19 | $17.40 \pm 2.52$ | 3224 | 3223 | $3133 \pm 42$ |
| 1C, 10$^\circ$C | 4.559 | 4.556 | $4.570 \pm 0.046$ | 25.62 | 25.72 | $24.50 \pm 2.00$ | 3282 | 3280 | $3290 \pm 33$ |

## *4.5. Rate–temperature protocol completion and admissible domain*

In order to examine cutoff completion, bounded stops, and accepted-state admissibility of the latent-coordinate formulation, the final calculations extend the adopted constitutive functions over a 36-case rate–temperature plane. In these calculations, BEST-P2D reconstructs the electrolyte state by Eq. (62) and rejects an inadmissible trial without clipping or projection, and the constitutive arguments follow Section S4.3 of the Supplementary Material.

The 36 conditions combine the C-rates and ambient temperatures

$$C \in \{0.5, 1, 2, 3, 5, 8\}, \qquad T_\infty \in \{-20, -10, 0, 10, 25, 40\}^\circ\mathrm{C}.$$

Each discharge uses the baseline grid, a tolerance of $10^{-4}$, a 0.125 s startup step, the initial upper bound $C\Delta t = 60$ s, a growth limit of 1.05, and a minimum step of $10^{-6}$ s, with completion defined as the first accepted endpoint at or below 2.5 V. The protocol-completion archive was generated with an instrumented build of the released solver in which the experimental variable-regrowth policies were disabled. The fixed growth limit 1.05 is specific to this study. No near-zero-electrolyte increment suppression is applied, and a trial that violates an open-domain or increment bound at the minimum step is stopped before acceptance.

### *4.5.1. Numerical outcomes and minimum-step sensitivity*

In the present analysis, we distinguish local electrolyte depletion, accepted-state admissibility, and cutoff completion. Local depletion is a limiting state represented by the transport model, whereas accepted-state admissibility identifies whether the retained endpoints remain in the open concentration domain. A bounded stop is recorded when no admissible trial can be obtained at the prescribed minimum step. For PyBaMM, admissibility refers only to the stored output samples and is not an accepted-step invariant, and we therefore report its nominal cutoff and sampled-state admissibility separately.

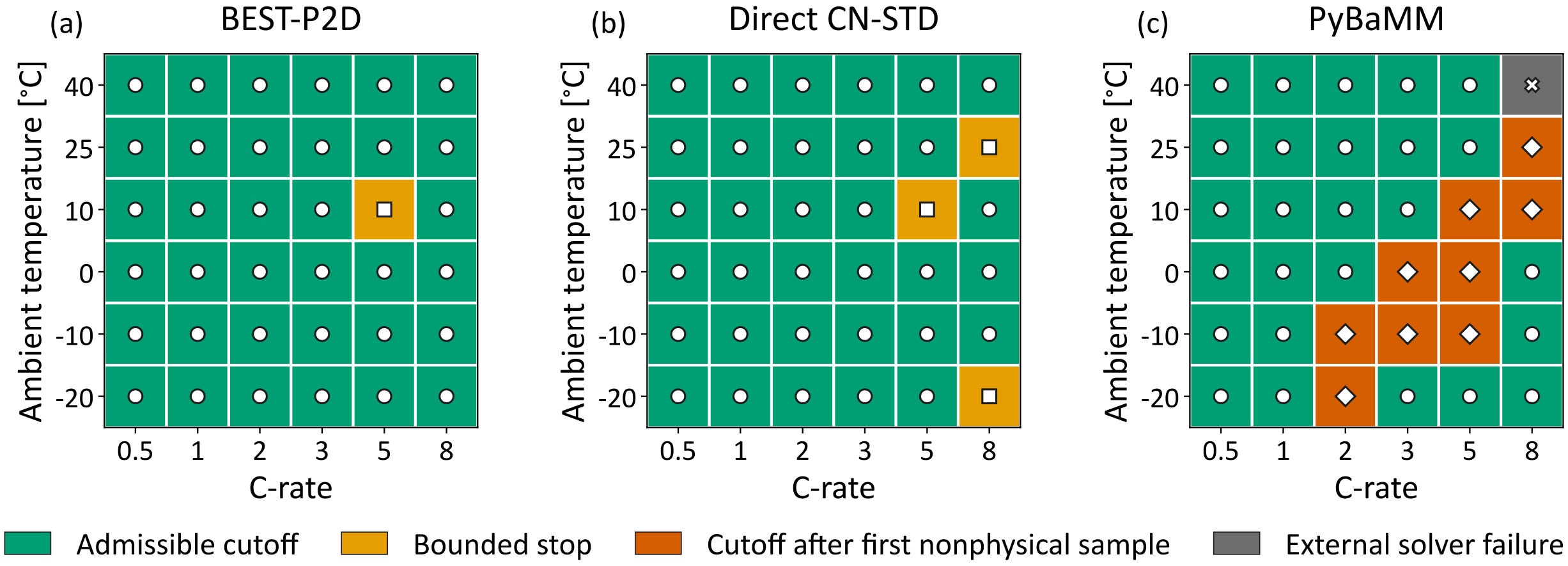

Figure 7: Categorical outcomes of the baseline-grid 36-condition protocol-completion study: (a) BEST-P2D, (b) Direct CN–STD, and (c) PyBaMM. Green cells with circles, amber cells with squares, orange cells with diamonds, and gray cells with crosses denote admissible cutoff, bounded stop, cutoff after a first nonphysical sample, and external solver failure, respectively.

Figure 7 compares the categorical outcomes of BEST-P2D, Direct CN–STD, and PyBaMM 26.7.1. The two CN–STD calculations use the same baseline grid and constitutive-argument policy, whereas PyBaMM uses the constitutive functions distributed with its `ORegan2022` parameter set without modification. BEST-P2D reaches 35 admissible cutoffs and has one bounded stop, while Direct CN–STD reaches 33 admissible cutoffs and has three bounded stops. Note that the latent mapping neither removes depletion nor guarantees cutoff completion, whereas the physical reconstruction and admissibility test prevent a nonpositive electrolyte concentration from entering the accepted BEST-P2D history. PyBaMM reaches 35 nominal cutoffs, of which nine occur after a stored nonpositive electrolyte state and the remaining 26 contain no sampled concentration-state violation, while the PyBaMM 8C, 40°C calculation fails in its external time integrator. The categorical outcomes distinguish nominal completion from retained-state admissibility.

Figure 8(a) shows how the termination boundary changes with $\Delta t_{\min} = 10^{-2}$–$10^{-7}$ s while the spatial grid, growth limit, and constitutive treatment remain unchanged. As the minimum time step is reduced, both formulations complete more conditions, and BEST-P2D completes more conditions than Direct CN–STD at every value. The complete counts are listed in Section S3 of the Supplementary Material. The additional completions indicate that several of the stops at the larger minimum time steps result from the interaction between the controller and the near-depleted state rather than from an absolute failure of the semidiscretization, while the remaining Direct non-finite and coefficient-domain stops are retained as observed outcomes. Figure 8(b) gives the total $N_{\mathrm{solve}}$ over all 36 cases. At $10^{-6}$ s both formulations use about 2.2 times their $10^{-2}$ s linear-solve work, and at $10^{-7}$ s the corresponding factors are 5.02 and 2.61 for BEST-P2D and Direct CN–STD, respectively, with the Direct totals including the documented same-configuration replays. The work counts are implementation-specific and do not define a matched-cost comparison, and reducing the minimum step therefore enlarges the completed domain at a substantial increase in linear-solve work.

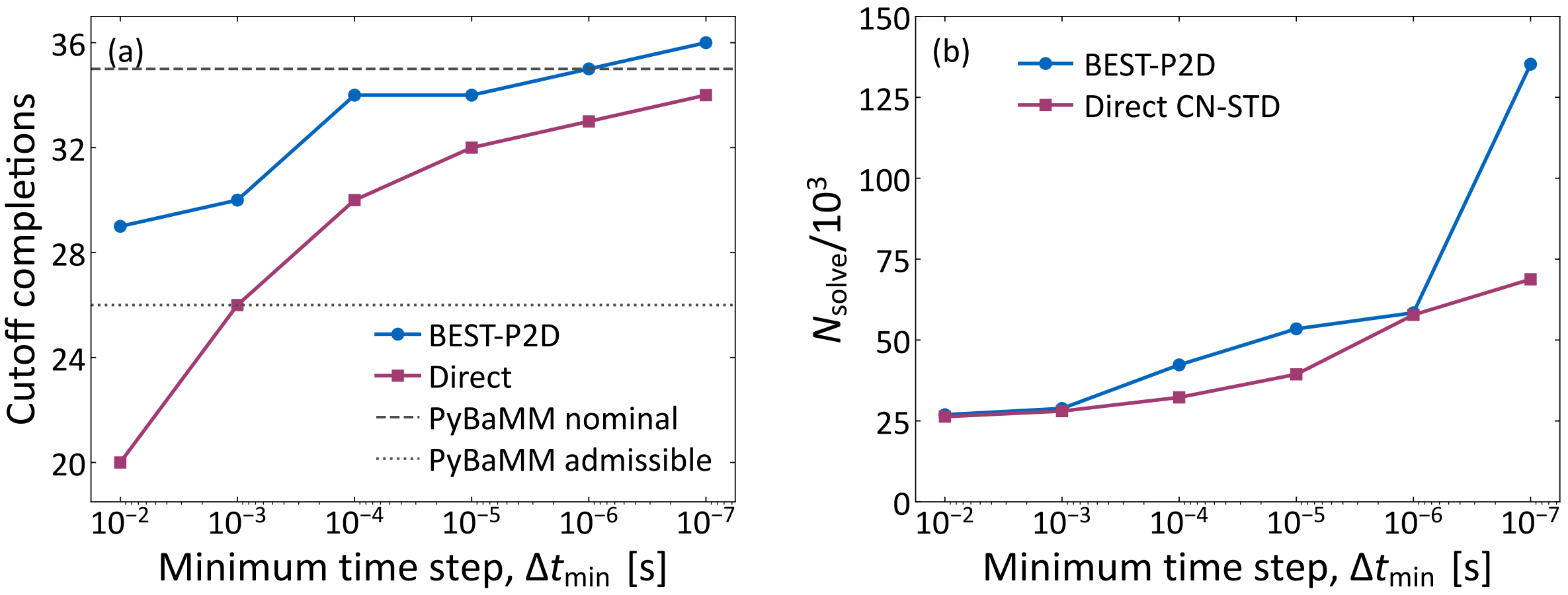

Figure 8: Minimum-step sensitivity over the baseline-grid 36-condition protocol-completion study: (a) cutoff completions and (b) total $N_{\mathrm{solve}}/10^3$. Circles and squares denote BEST-P2D and Direct CN–STD, respectively. The dashed and dotted horizontal lines in (a) give the nominal and sampled-state-admissible PyBaMM completion counts.

#### *4.5.2. Voltage and temperature histories*

Figure 9 compares the terminal-voltage histories over the six ambient temperatures, in which a completed history ends at the linearly interpolated first downward crossing of 2.5 V without an additional completion marker. The three solvers give similar voltage histories for most of the lower-rate cases without a marked state event, but their differences increase at the higher rates, where the calculations approach different state or termination limits. A PyBaMM diamond marks the first stored nonpositive electrolyte sample, and the subsequent dashed curve is retained only to show the nominal continuation. For Direct CN–STD at 8C and $-20^\circ$C, the final archived accepted point is separated from the preceding state by an isolated voltage–temperature jump. This point is omitted from both atlases, and the cross is placed at the preceding accepted state. The PyBaMM 8C, $40^\circ$C history is absent because the external integrator fails. The histories therefore show why nominal cutoff completion must be interpreted together with the state and termination classifications in Fig. 7.

Figure 10 gives the corresponding temperature differences over the same plotted intervals and marker locations, with each ordinate beginning at zero and its upper limit selected for the corresponding ambient temperature. The completed histories use the same cutoff-time interpolation as the voltage histories. The temperature differences among the solvers remain small where their voltage histories overlap, whereas the larger separations accompany different near-depletion trajectories or termination events. At the interpolated cutoffs, the BEST-P2D 8C calculations at 25 and 40°C give temperature differences of 75.634 and 62.925 K, respectively. Note that these values are outputs of the discrete model under the prescribed constitutive continuations, and they neither identify a physical heat-generation mechanism nor validate the extrapolated high-temperature states.

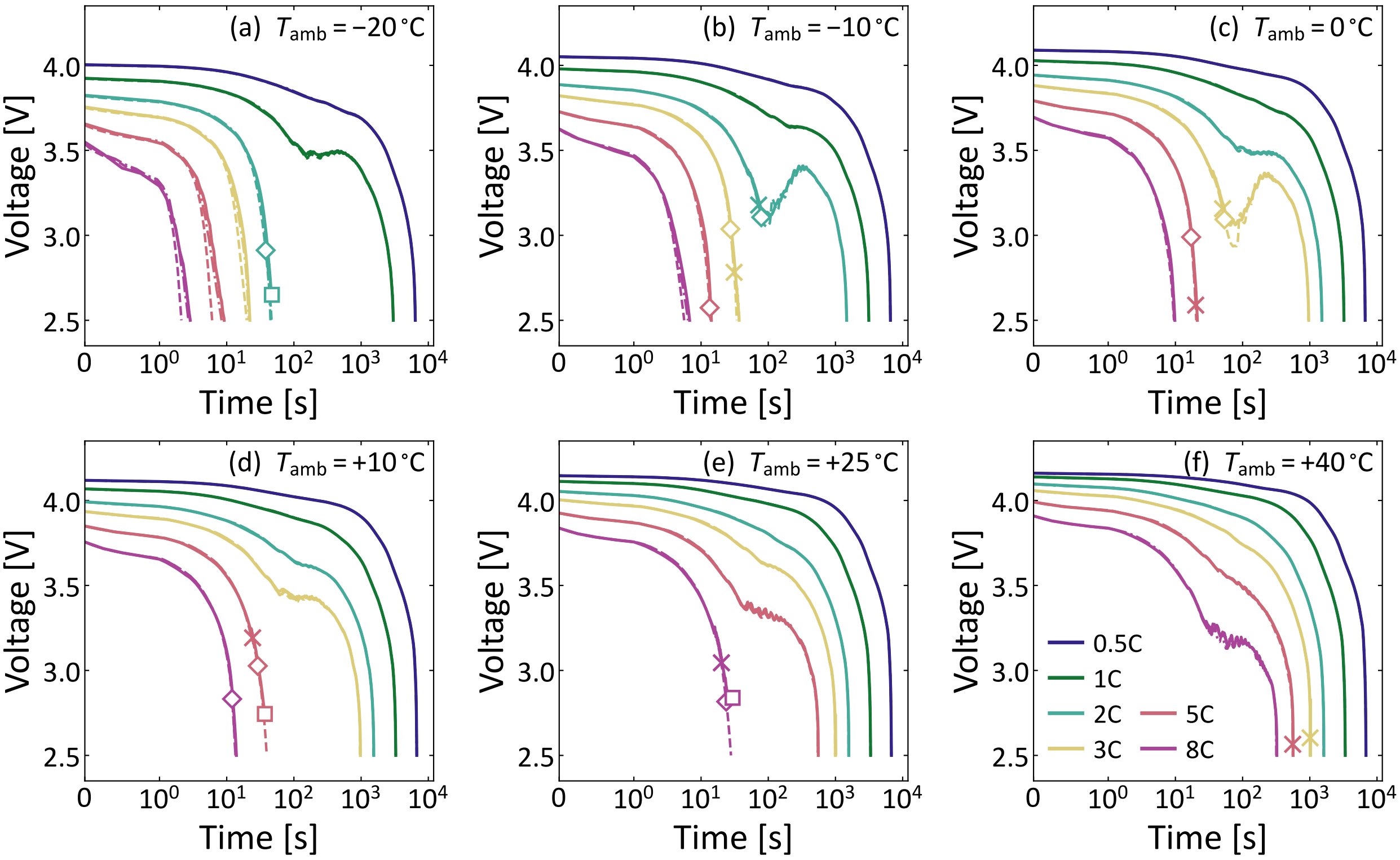

Figure 9: Terminal-voltage histories for the baseline-grid 36-condition protocol-completion study at (a) −20, (b) −10, (c) 0, (d) 10, (e) 25, and (f) 40°C. Colors denote C-rate. Solid, dash-dotted, and dashed curves denote BEST-P2D, Direct CN–STD, and PyBaMM, respectively. Open diamonds mark the first stored nonpositive PyBaMM sample, and the dashed curves thereafter show the nominal continuations. Open squares mark non-cutoff BEST-P2D endpoints. Crosses mark the plotted Direct CN–STD non-cutoff locations. The 8C, −20°C cross is placed at the accepted state immediately before the omitted jump. Ordinary cutoff completion has no marker. Time is shown on a symmetric logarithmic scale with a 1 s linear interval.

#### *4.5.3. Electrolyte depletion and accepted-state admissibility*

Figure 11 compares the histories of $\min_x c_e(x,t)$ retained by BEST-P2D and stored by PyBaMM for 2C at −10°C, 5C at 10°C, and 8C at 25°C, in which the ordinate is $\log_{10}(|\min_x c_e|/c_{e,0})$ with $c_{e,0} = 1000\ \mathrm{mol\,m^{-3}}$, the first stored nonpositive and most-negative PyBaMM samples are denoted by $t_{\mathrm{np}}^{\mathrm{PB}}$ and $t_{\mathrm{min}}^{\mathrm{PB}}$, and the quoted event times are stored-output times rather than interpolated crossings. The electrolyte minimum remains positive throughout the plotted BEST-P2D accepted histories, whereas the first nonpositive PyBaMM minima occur at 78.757, 28.964, and 23.676 s for the three conditions, respectively. The 2C, −10°C history shows sampled recovery, with every stored minimum positive after 157.041 s, while the other two histories remain negative through the latest times covered by both codes, so that panel (a) is distinguished from the persistent negative minima in panels (b) and (c). Repeating the nine flagged PyBaMM cases with tolerances of $10^{-8}$ and $10^{-10}$ and a 0.1 s output interval again gives at least one nonpositive sample in every case, with most-negative magnitudes between $2.04 \times 10^{-14}$ and $3.18 \times 10^{-5}$ $\mathrm{mol\,m^{-3}}$. Because the tolerances and output spacing change together, this check does not isolate their individual effects, and the negative values are not interpreted as physical concentrations.

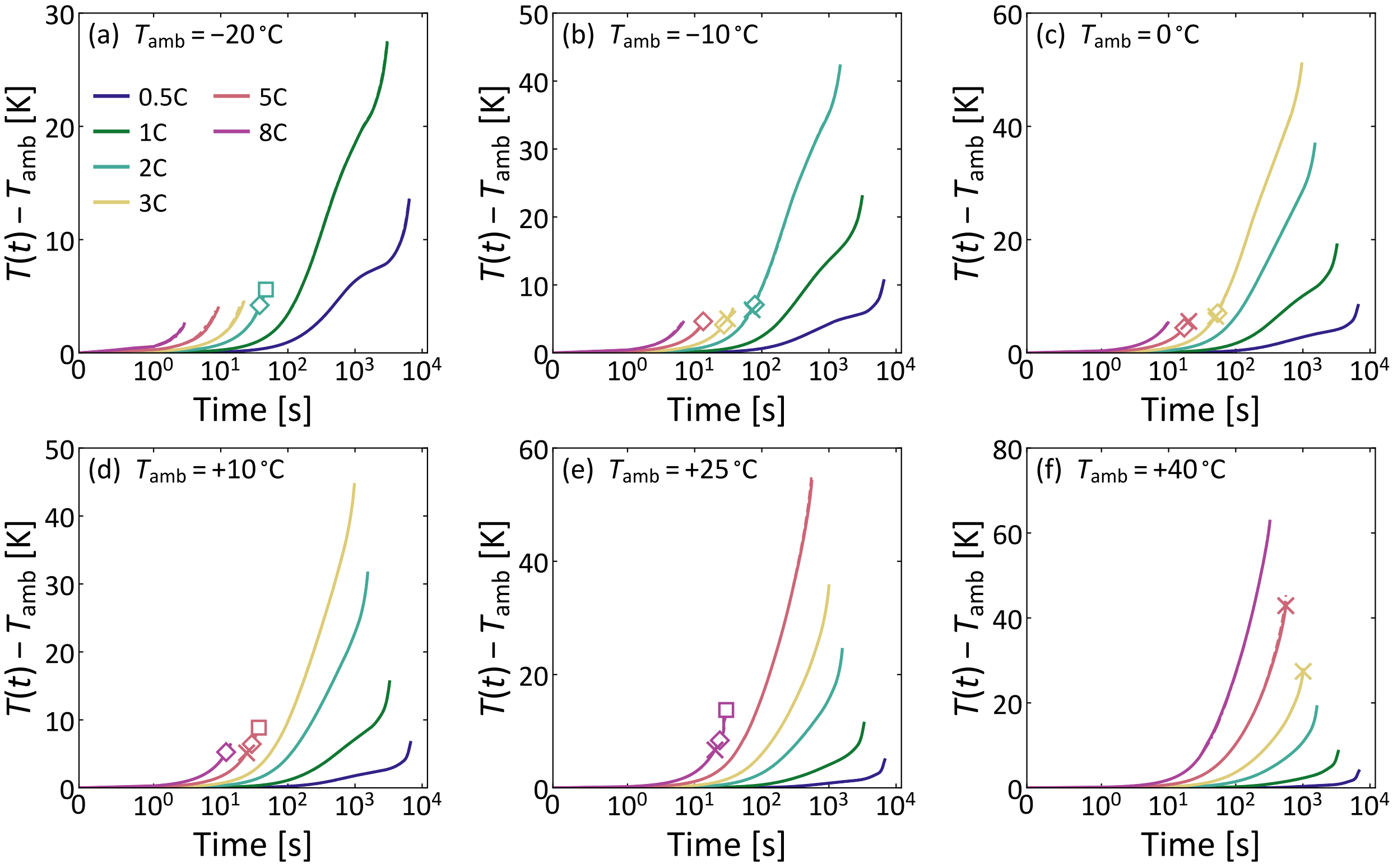

Figure 10: Temperature differences relative to ambient for the baseline-grid 36-condition protocol-completion study at (a) −20, (b) −10, (c) 0, (d) 10, (e) 25, and (f) 40°C. Colors denote C-rate. Solid, dash-dotted, and dashed curves denote BEST-P2D, Direct CN–STD, and PyBaMM, respectively. Open diamonds mark the first stored nonpositive PyBaMM sample, and the dashed curves thereafter show the nominal continuations. Open squares mark non-cutoff BEST-P2D endpoints. Crosses mark the plotted Direct CN–STD non-cutoff locations. The 8C, −20°C cross is placed at the accepted state immediately before the omitted jump. Ordinary cutoff completion has no marker. All ordinates begin at zero and use ambient-specific upper limits. Time is shown on a symmetric logarithmic scale with a 1 s linear interval.

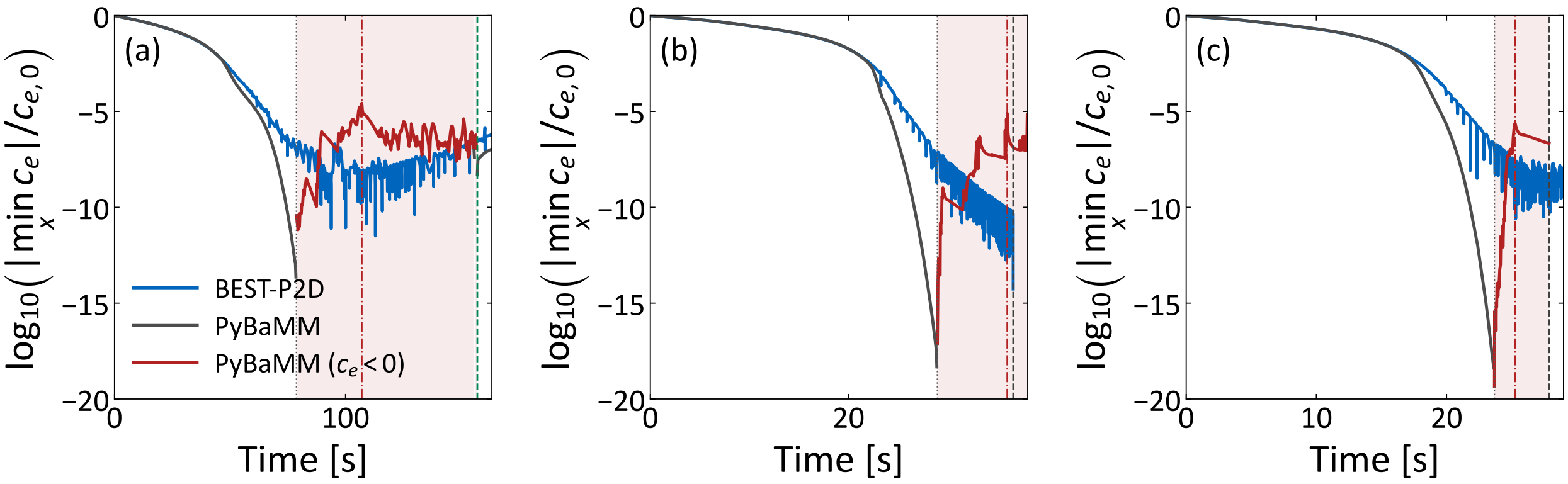

Figure 11: Histories of $\log_{10}(|\min_x c_e|/c_{e,0})$, with $c_{e,0} = 1000\ \mathrm{mol\,m^{-3}}$, for (a) 2C at −10°C, (b) 5C at 10°C, and (c) 8C at 25°C. Blue curves denote BEST-P2D. Gray and dark-red segments denote positive and negative PyBaMM minima, respectively, and shading marks intervals in which the stored PyBaMM minimum is negative. Dotted and dash-dotted vertical lines identify the first nonpositive and most-negative PyBaMM samples. Dashed lines identify the first positive sample after the final negative sample in (a) and the latest time covered by both histories in (b) and (c).

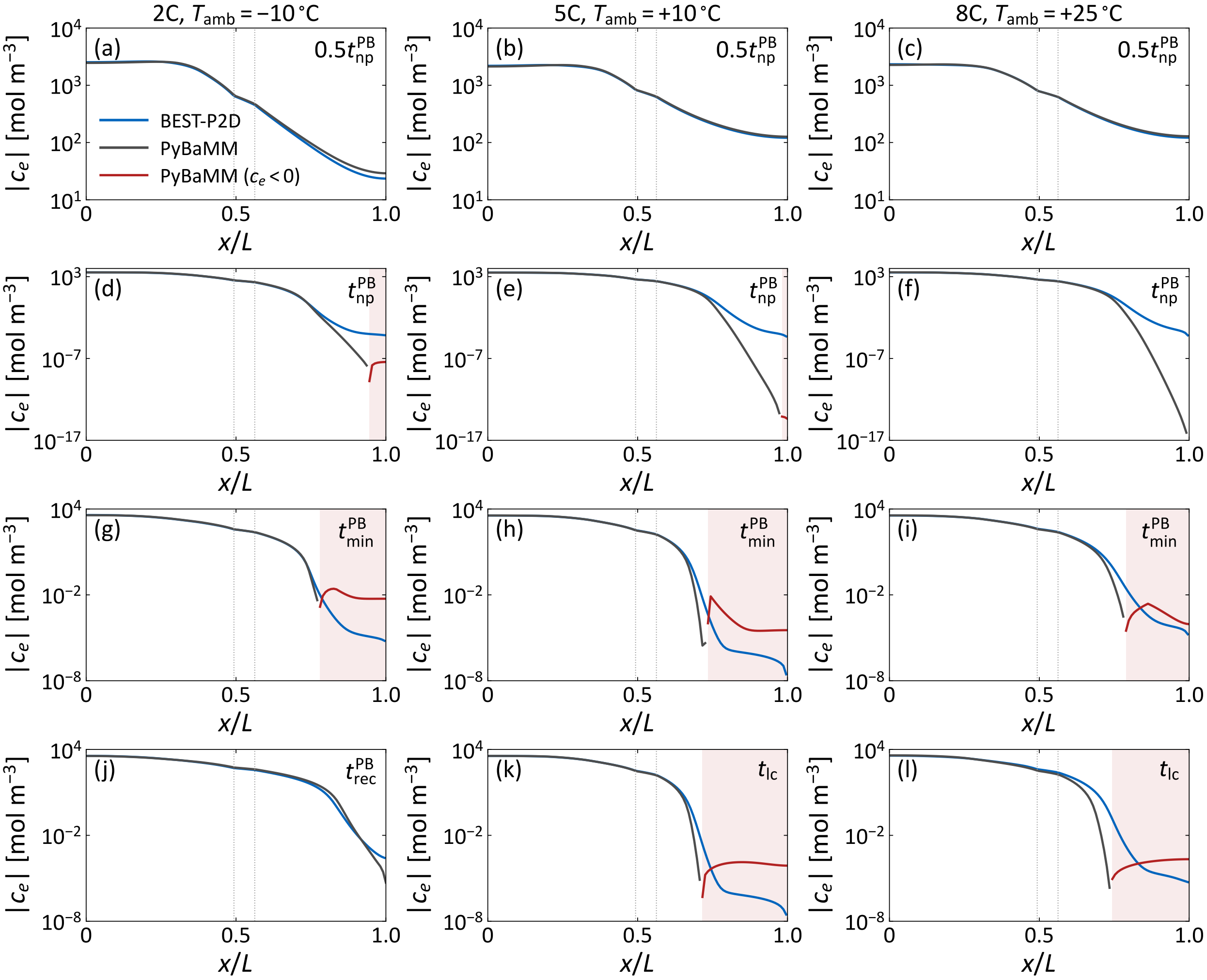

Figure 12: Through-cell electrolyte-concentration magnitudes for BEST-P2D accepted states and PyBaMM stored states. The columns correspond to 2C at $-10^\circ$C, 5C at $10^\circ$C, and 8C at $25^\circ$C. Rows (a–c), (d–f), and (g–i) show the pre-depletion, first-nonpositive, and most-negative targets $0.5t_{\mathrm{np}}^{\mathrm{PB}}$, $t_{\mathrm{np}}^{\mathrm{PB}}$, and $t_{\mathrm{min}}^{\mathrm{PB}}$, respectively. The final row, (j)–(l), shows the sustained-recovery target for the first condition and the latest-common-time targets for the other two. Each curve uses the nearest native state without temporal interpolation. The maximum intersolver sampling-time difference is 0.941 s. Blue curves denote BEST-P2D profiles, and gray curves denote positive portions of the PyBaMM profiles. Dark-red curves show the magnitudes of negative PyBaMM values, and shading marks their through-cell locations. Dotted vertical lines mark the electrode–separator interfaces. No lower display bound is applied.

Figure 12 compares the same three cases in the through-cell coordinate, in which the BEST-P2D

and PyBaMM curves use the nearest solver-native accepted and stored states without temporal interpolation, the largest sampling-time difference is 0.941 s, and no lower display bound is applied. At $0.5t_{\mathrm{np}}^{\mathrm{PB}}$, all profiles remain positive and close across the cell. At $t_{\mathrm{np}}^{\mathrm{PB}}$ and $t_{\mathrm{min}}^{\mathrm{PB}}$, the stored PyBaMM profiles contain negative values on the positive-electrode side while the nearest BEST-P2D profiles remain positive. At the outcome targets, the 2C, $-10^{\circ}\mathrm{C}$ profile has returned to the positive domain whereas the other two retain negative regions. The figure therefore localizes the transient and persistent sampled-sign behavior of Fig. 11. Because the comparison uses nearby solver-native states and PyBaMM retains its independent property implementation, it is a diagnostic cross-code comparison rather than an exact same-time algorithmic ablation.

The only BEST-P2D bounded stop in the 36-condition protocol occurs at $t = 36.611$ s for 5C at $10^{\circ}\mathrm{C}$, and the minimum electrolyte concentration over its accepted history is $5.454 \times 10^{-12}\ \mathrm{mol\,m^{-3}}$. The stop time and these terminal digits are specific to the archived floating-point environment. For the same condition, PyBaMM first stores a nonpositive electrolyte sample at 28.964 s and reaches its nominal cutoff at 39.459 s, and this ordering shows that nominal cutoff completion and accepted-state admissibility are distinct. The complete bounded-stop records are given in Section S3 of the Supplementary Material. Across the same 36 BEST-P2D calculations, the maximum terminal relative lithium drift of the base update is $1.196 \times 10^{-14}$ with near-zero-electrolyte increment suppression disabled. This roundoff-level global diagnostic is consistent with the discrete lithium identity and indicates that local depletion on the positive-electrode side is not accompanied by a detectable loss of total lithium in the discrete update.

## 5. Conclusion

We developed BEST-P2D, an open-source linearly implicit Crank–Nicolson solver for thermally coupled P2D models. The formulation combines staggered electrochemical–thermal integration with conservative finite-volume resolution of through-thickness transport and radial particle diffusion. One source linearization forms a four-field increment system. For nonsingular block pivots, exact block-LU reduction gives a two-potential Schur solve that is algebraically equivalent to the monolithic increment solve. Physical-increment reconstruction and step acceptance keep accepted concentrations within their open domains without clipping. The analysis gives an $O(\Delta t^3)$ local defect in the differential balances and an $O(\Delta t^2)$ endpoint residual in the algebraic constraints. Under the stated regularity and nonsingularity assumptions, the complete electrochemical–thermal update converges at second order on regular constant-step intervals at fixed spatial resolution. For exact linear solves without optional mass modification, the assembled mass balances satisfy an exact total-lithium identity that includes the transference contribution.

Temporal and proportional spatial refinement show second-order accuracy for all five monitored variables over the fine-refinement sequences. In full 1C discharge comparisons, the voltage RMS difference from the converged frozen-coefficient Newton reference decreases at approximately second order, and the reference requires 2.0–4.3 times as many structured solves as BEST-P2D over the tested steps from 0.125 to 4 s. Adaptive stepping lowers the voltage error at comparable block-solve work in the 1C study, whereas a fixed step remains competitive for temperature. Across five O'Regan conditions, matched-grid BEST-P2D and PyBaMM calculations agree within 5 mV in discharge-voltage RMS and 0.4 K in peak temperature. Both calculations overpredict the post-cutoff recovery voltage at 2C and underpredict the measured peak temperature by more than 7 K. Under the documented 36-condition protocol with $\Delta t_{\min} = 10^{-6}$ s, BEST-P2D gives 35 admissible cutoffs and one bounded stop, compared with 33 cutoffs and 3 bounded stops for Direct CN–STD. The 36-condition comparison supports the improved accepted-state robustness of the clipping-free formulation and provides an explicit bounded-termination diagnostic near electrolyte depletion. The extended-condition map characterizes numerical protocol completion under the documented constitutive continuations and does not extend physical validation beyond the measured range.

## Declaration of competing interest

The author declares that he has no known competing financial interests.

## CRediT authorship contribution statement

Jung-Il Choi: Conceptualization, Methodology, Software, Formal analysis, Validation, Investigation, Data curation, Visualization, Writing – original draft, Writing – review & editing.

## Declaration of generative AI and AI-assisted technologies in the writing process

During the preparation of this work, the author used OpenAI Codex to assist with language editing, manuscript organization, and consistency checks. After using these tools, the author reviewed and edited the content as needed and takes full responsibility for the content of the publication.

## Acknowledgements

This work was supported by the AI+S&T Innovation Technology Development Program through the National Research Foundation of Korea (NRF), funded by the Ministry of Science and ICT (MSIT) (Grant No. RS-2026-25541157). Additional support was provided by a grant from the Korea Institute for Advancement of Technology (KIAT) under the HRD Program for Industrial Innovation (Grant No. RS-2024-00420590), funded by the Ministry of Trade, Industry and Energy (MOTIE, Korea).

## Data and code availability

The BEST-P2D v1.0.0 solver (Python package `best-p2d`, import namespace `best_p2d`) is available to editors and reviewers through the anonymized repository `https://anonymous.4open.science/r/BEST-P2D-7E48/`. The repository contains the solver, verification drivers, validation manifest, archived comparison data, and scripts for regenerating the reported verification outputs and comparison figures. The source repository `https://github.com/MPMC-Lab/BEST-P2D` will be made public upon acceptance.

## Appendix A. Butler–Volmer sensitivity coefficients

For the symmetric Butler–Volmer relation in Eq. (10) and the general exchange-current density in Eq. (12), we let $x = x_{s,k}$, $\alpha = \alpha_k$, $\beta = F/(2RT)$, and $j = 2i_0 \sinh(\beta\eta)/F$, so that at fixed temperature the sensitivity coefficients can be written as

$$
\begin{aligned}
\frac{\partial i_0}{\partial x} &= i_0 \left( \frac{\alpha}{x} - \frac{1-\alpha}{1-x} \right), & \frac{\partial i_0}{\partial w} &= (1-\alpha) i_0, \\
\frac{\partial j}{\partial x} &= \frac{2}{F} \left[ \frac{\partial i_0}{\partial x} \sinh(\beta\eta) - i_0 \beta \frac{\partial U}{\partial x} \cosh(\beta\eta) \right], & \frac{\partial j}{\partial w} &= (1-\alpha) j, \\
\frac{\partial j}{\partial \phi_s} &= -\frac{\partial j}{\partial \phi_e} = \frac{i_0}{RT} \cosh(\beta\eta).
\end{aligned}
\tag{A.1}
$$

Since $\partial x/\partial \theta^{\text{surf}} = x(1-x)$, it follows that $\partial i_0/\partial \theta^{\text{surf}} = i_0(\alpha - x)$. For the temperature-dependent equilibrium potential in Eq. (11), the fixed-temperature derivative is $\partial U/\partial x = \partial U^{\text{ref}}/\partial x + (T - T_{\text{ref}})\partial(\partial U/\partial T)/\partial x$. The particle sensitivity $\mathsf{B}_\theta$ then follows from Eq. (A.1), the derivative of the logistic map, and the surface restriction in Eq. (35). In the present formulation, all kinetic derivatives are evaluated analytically, and no finite-difference kinetic Jacobian is used.

## Appendix B. Proofs of consistency, convergence, and conservation

We retain the error notation of Section 3, and $\overline{\Delta t}$ denotes the step-size threshold below which the estimates hold, as distinct from the first step $\Delta t_0$ of Section 2.2. Throughout this appendix, $C$ denotes a generic positive constant independent of $\Delta t$, and $\varepsilon^{k+1/2} = |T^{k+1/2} - T(t^{k+1/2})|$ denotes the half-level temperature error. On the compact neighborhoods used below, let $L_U \geq 1$ satisfy

$d^k \leq L_U(e_y^k + e_z^k)$, as supplied by the Lipschitz latent maps. All Taylor estimates use the smooth regular segment of Theorem 3.2, including the starting levels, without crossing a constitutive continuation junction.

The exact assembly increment $\delta\mathbf{U}_{\mathrm{ex}}^n$ of Eq. (72) satisfies, by Taylor expansion of the two latent maps,

$$\delta\boldsymbol{\Theta}_{\mathrm{ex}}^n = \boldsymbol{\Theta}(t^{n+1}) - \boldsymbol{\Theta}(t^n) + O(\Delta t^2), \qquad \delta\mathbf{W}_{\mathrm{ex}}^n = \mathbf{W}(t^{n+1}) - \mathbf{W}(t^n) + O(\Delta t^2). \tag{B.1}$$

*Proof of Proposition 3.1.* For the midpoint flux of part (i), set $t_m = t^{n+1/2}$, $\mathsf{L}_m = \mathsf{L}(\mathbf{y}(t_m), T(t_m))$, and $\mathcal{F}_m = \mathsf{L}_m\mathbf{y}(t_m)$. Taylor expansion about $t_m$ and the coefficient-state hypotheses give

$$\begin{aligned}
\frac{\mathbf{y}(t^n) + \mathbf{y}(t^{n+1})}{2} &= \mathbf{y}(t_m) + O(\Delta t^2), & \qquad \frac{\mathcal{F}(t^n) + \mathcal{F}(t^{n+1})}{2} &= \mathcal{F}_m + O(\Delta t^2), \\
\mathsf{L}(\mathbf{y}_{\mathrm{co}}, T_m) &= \mathsf{L}_m + O(\Delta t^2 + \eta_T^n),
\end{aligned}$$

where the temperature term follows from the Lipschitz continuity of $\mathsf{L}$ in its temperature argument by (A2). Consequently,

$$\mathsf{L}(\mathbf{y}_{\mathrm{co}}, T_m)\left[\frac{\mathbf{y}(t^n) + \mathbf{y}(t^{n+1})}{2}\right] = \mathsf{L}_m\mathbf{y}(t_m) + O(\Delta t^2 + \eta_T^n) = \frac{\mathcal{F}(t^n) + \mathcal{F}(t^{n+1})}{2} + O(\Delta t^2 + \eta_T^n),$$

which proves Eq. (73). This is the standard midpoint consistency estimate for extrapolated Crank–Nicolson stepping [49, 50, 54], [61, Chapter 13].

For the reaction and cation-flux sources, let

$$\widetilde{\mathbf{U}}_{\mathrm{ex}}^{\,n+1} := \mathbf{U}(t^n) + \delta\mathbf{U}_{\mathrm{ex}}^n, \qquad \mathsf{B}^n := \begin{bmatrix} \mathsf{B}_\theta^n & \mathsf{B}_w^n & \mathsf{B}_s^n & \mathsf{B}_e^n \end{bmatrix}.$$

Equation (B.1) and smoothness of the exact trajectory imply

$$\widetilde{\mathbf{U}}_{\mathrm{ex}}^{\,n+1} = \mathbf{U}(t^{n+1}) + O(\Delta t^2), \qquad \|\delta\mathbf{U}_{\mathrm{ex}}^n\| \leq C\Delta t.$$

Let $\mathsf{J}^n$ denote the derivative of the reaction map at $(\mathbf{U}(t^n), T(t^{n+1}))$, expressed in the same assembly-increment columns as $\mathsf{B}^n$. The midpoint and endpoint predictors, the smooth latent maps, and the temperature perturbation yield

$$\|\mathsf{B}^n - \mathsf{J}^n\| \leq C(\Delta t + \eta_T^n), \qquad \|\mathbf{j}_b^{\,n+1} - \mathbf{j}(\mathbf{U}(t^n), T(t^{n+1}))\| \leq C\eta_T^n.$$

Taylor expansion at the exact history state gives

$$\mathbf{j}(t^{n+1}) = \mathbf{j}(\mathbf{U}(t^n), T(t^{n+1})) + \mathsf{J}^n\delta\mathbf{U}_{\mathrm{ex}}^n + O(\Delta t^2).$$

Using Eq. (50) in this relation gives

$$\|\widehat{\mathbf{j}}^{\,n+1} - \mathbf{j}(t^{n+1})\| \leq C\eta_T^n + C(\Delta t + \eta_T^n)\Delta t + C\Delta t^2 \leq C(\Delta t^2 + \eta_T^n).$$

At fixed transference, the accumulated cation-flux map is linear in $\mathbf{j}$, so Eq. (51) gives $\widehat{(\mathsf{T}\mathbf{j})}^{\,n+1} = \mathsf{T}_{\widehat{t}^{+,n+1}} \widehat{\mathbf{j}}^{\,n+1}$. The endpoint coefficient estimate is

$$\|\mathsf{T}_{\widehat{t}^{+,n+1}} - \mathsf{T}_{t^+(t^{n+1})}\| \le C(\Delta t^2 + \eta_T^n).$$

Therefore,

$$\|\widehat{(\mathsf{T}\mathbf{j})}^{\,n+1} - (\mathsf{T}\mathbf{j})(t^{n+1})\| \le C(\Delta t^2 + \eta_T^n).$$

These two estimates prove Eq. (74). The same endpoint predictor and temperature bounds give

$$\sum_{\lambda \in \{\sigma,\kappa,\kappa_D\}} \|\mathsf{L}_\lambda^{n+1} - \mathsf{L}_\lambda(t^{n+1})\| \le C(\Delta t^2 + \eta_T^n).$$

For the differential rows, let $\mathbf{r}_d^{n+1}$ denote the derivative-form residual obtained by assembling the two mass-balance rows from the exact history and inserting $\delta \mathbf{U}_{\mathrm{ex}}^n$. The trapezoidal time-difference error, Eq. (73), and the two source estimates above give

$$\|\mathbf{r}_d^{n+1}\| \le C(\Delta t^2 + \eta_T^n), \qquad \|\Delta t\, \mathbf{r}_d^{n+1}\| \le C(\Delta t^3 + \Delta t\, \eta_T^n).$$

For $O(\Delta t^2)$-accurate coefficient temperatures, the differential-row scaling therefore gives the stated $O(\Delta t^3)$ local defect.

Insert the exact assembly increment $\delta \mathbf{U}_{\mathrm{ex}}^n$ of Eq. (72) into the exact-history charge rows. The potential components satisfy

$$\Phi_s(t^n) + \Delta\Phi_s^n = \Phi_s(t^{n+1}), \qquad \Phi_e(t^n) + \Delta\Phi_e^n = \Phi_e(t^{n+1}),$$

and Eq. (B.1) gives

$$\widetilde{\mathbf{W}}^{\,n+1} = \mathbf{W}(t^n) + \delta \mathbf{W}_{\mathrm{ex}}^n = \mathbf{W}(t^{n+1}) + O(\Delta t^2).$$

Since $\ln \mathbf{c}_e = \mathbf{W} + (\ln c_{e,\mathrm{scale}})\mathbf{1}$, Eqs. (27) and (9) imply

$$\mathsf{L}_{\kappa_D} \ln \mathbf{c}_e = \mathsf{L}_{\kappa_D} \mathbf{W}.$$

The exact algebraic constraint and its boundary conditions cancel all unperturbed terms, leaving

$$\begin{aligned}
\mathbf{r}_s^{n+1} &= \mathsf{P}_g \Big[ \big(\mathsf{L}_\sigma^{n+1} - \mathsf{L}_\sigma(t^{n+1})\big) \Phi_s(t^{n+1}) - F\mathsf{A}\big(\widehat{\mathbf{j}}^{\,n+1} - \mathbf{j}(t^{n+1})\big) \Big], \\
\mathbf{r}_e^{n+1} &= -\big(\mathsf{L}_\kappa^{n+1} - \mathsf{L}_\kappa(t^{n+1})\big) \Phi_e(t^{n+1}) + \mathsf{L}_{\kappa_D}^{n+1} \big(\widetilde{\mathbf{W}}^{\,n+1} - \mathbf{W}(t^{n+1})\big) \\
&\quad + \big(\mathsf{L}_{\kappa_D}^{n+1} - \mathsf{L}_{\kappa_D}(t^{n+1})\big) \mathbf{W}(t^{n+1}) - F\mathsf{E}^\top \mathsf{A}\big(\widehat{\mathbf{j}}^{\,n+1} - \mathbf{j}(t^{n+1})\big).
\end{aligned}$$

$\mathsf{P}_g$ removes the solid balance row replaced by the gauge condition, whose residual vanishes at the exact insertion. The charge-operator estimate, Eq. (B.1), and Eq. (74), together with boundedness of $\mathsf{L}_{\kappa_D}^{n+1}$ on the compact predictor set, give

$$\|\mathbf{r}_s^{n+1}\| + \|\mathbf{r}_e^{n+1}\| \leq C(\Delta t^2 + \eta_T^n).$$

$\square$

**Lemma B.1** (Uniform solvability and increment bound)**.** *Assume (A1)–(A3) on a regular constant-step interval. There exist $\rho, \overline{\Delta t}, C > 0$ such that, if $d^{n-1}, d^n \leq \rho$, $\eta_T^n \leq \rho$, $0 < \Delta t \leq \overline{\Delta t}$, and the retained endpoint sources $\mathbf{j}^n$ and $\mathsf{T}_{t^{+,n}}\mathbf{j}^n$ in Eqs.* (41)*–*(42) *are the reevaluations at $\mathbf{U}^n$ and at an endpoint temperature $T_*^n$ with $|T_*^n - T(t^n)| \leq \rho$ (automatic for a prescribed temperature, where $T_*^n = T(t^n)$, and implied by $\eta_T^{n-1} \leq \rho$ for the coupled update), then the regular trial step has the following properties.*

*(i)* *The predicted coefficient states, the coefficient-temperature arguments, and the reconstructed trial state lie in fixed compact subsets of their domains, with $0 < c_s < c_{\max}$ and $c_e > 0$.*

*(ii)* *$\mathsf{K}^n$, $\mathsf{K}_\theta^n$, $\widehat{\mathsf{K}}_W^n$, and $\mathsf{S}_\Phi^n$ are nonsingular, so that the factorization* (55) *exists, and*

$$\|(\mathsf{K}_\theta^n)^{-1}\| + \|(\widehat{\mathsf{K}}_W^n)^{-1}\| \leq C\Delta t, \qquad \|(\mathsf{S}_\Phi^n)^{-1}\| \leq C.$$

*(iii)* $\|\delta\mathbf{U}\| \leq C\left(\Delta t + d^n + d^{n-1} + \eta_T^n\right).$

*Proof of Lemma B.1.* Let $\mathsf{K}_{\mathrm{ex}}^n$ denote the regular-step matrix assembled from the exact states at $t^{n-1}$ and $t^n$ and the exact coefficient temperatures at $t^{n+1/2}$ and $t^{n+1}$. With the row scaling

$$\mathsf{D}_{\Delta t} = \operatorname{diag}\left(\Delta t\,\mathsf{I}_{PN_r},\, \Delta t\,\mathsf{I}_N,\, \mathsf{I}_P,\, \mathsf{I}_N\right), \tag{B.2}$$

the exact-history predictors satisfy

$$\begin{aligned}
\|\widehat{\mathbf{p}}_{\mathrm{ex}}^{\,n+1/2} - \mathbf{p}(t^n)\| &\leq \frac{\Delta t}{2} \sup_{\tau\in[t^{n-1},t^n]} \|\dot{\mathbf{p}}(\tau)\|, & \mathbf{p} \in \{\mathbf{x}_s, \mathbf{c}_e\}, \\
\|\widehat{\mathbf{c}}_{e,\mathrm{ex}}^{\,n+1} - \mathbf{c}_e(t^n)\| &\leq \Delta t \sup_{\tau\in[t^{n-1},t^n]} \|\dot{\mathbf{c}}_e(\tau)\|.
\end{aligned}$$

Smoothness then gives

$$\mathsf{D}_{\Delta t}\mathsf{K}_{\mathrm{ex}}^n = \mathsf{K}_0(t^{n+1}) + O(\Delta t), \qquad \mathsf{K}_0(t) = \begin{bmatrix} \mathsf{V}\mathsf{D}_\theta(t) & \mathsf{0} & \mathsf{0} \\ \mathsf{0} & \mathsf{M}_e\mathsf{D}_w(t) & \mathsf{0} \\ \mathsf{G}_\theta(t) & \mathsf{G}_W(t) & \mathsf{G}_z(t) \end{bmatrix},$$

where $\mathsf{G}_z = \partial_{\mathbf{z}} \mathbf{g}_h$ is the gauge-fixed algebraic Jacobian in (A3). The matrices $\mathsf{G}_\theta$ and $\mathsf{G}_W$ are the bounded exact-history limits of the corresponding charge-row blocks in Eq. (53), rather than derivatives of $\mathbf{g}_h$. Assumptions (A1) and (A3) and the block lower-triangular form of $\mathsf{K}_0$ imply

$$\kappa_0 := \sup_t \|\mathsf{K}_0(t)^{-1}\| < \infty.$$

Set $\varrho_n := \rho + \eta_T^n + \Delta t$. The fixed predictor weights, the history and temperature bounds, and (A1)–(A2) yield

$$\|\mathsf{D}_{\Delta t} \mathsf{K}^n - \mathsf{K}_0(t^{n+1})\| \leq C_1 \varrho_n.$$

Reducing $\rho$ and $\overline{\Delta t}$ so that $C_1 \kappa_0 \varrho_n \leq 1/2$ gives

$$\|(\mathsf{D}_{\Delta t} \mathsf{K}^n)^{-1}\| \leq \frac{\kappa_0}{1 - C_1 \kappa_0 \varrho_n} \leq 2\kappa_0.$$

This is the standard local index-1 perturbation argument [62, Chapter 3], [58, Sections VI.1–VI.3].

The differential-row couplings are $O(\varrho_n)$ after scaling, while the charge-row couplings remain bounded. Successive use of Eq. (56) gives

$$\Delta t \mathsf{K}_\theta^n = \mathsf{V}\mathsf{D}_\theta(t^{n+1}) + O(\varrho_n), \qquad \Delta t \widehat{\mathsf{K}}_W^n = \mathsf{M}_e \mathsf{D}_w(t^{n+1}) + O(\varrho_n), \qquad \mathsf{S}_\Phi^n = \mathsf{G}_z(t^{n+1}) + O(\varrho_n).$$

Assumptions (A1) and (A3), followed by a final reduction of $\rho$ and $\overline{\Delta t}$, therefore give

$$\|(\mathsf{K}_\theta^n)^{-1}\| + \|(\widehat{\mathsf{K}}_W^n)^{-1}\| \leq C \Delta t, \qquad \|(\mathsf{S}_\Phi^n)^{-1}\| \leq C,$$

which proves part (ii).

For exact histories, Eq. (54) and (A2) make the scaled differential rows $O(\Delta t)$, including the retained endpoint sources. The exact charge rows vanish at $t^n$, while their endpoint arguments differ from the exact $t^n$ values by $O(\Delta t + \eta_T^n)$. Lipschitz continuity in the two history states now gives

$$\|\mathsf{D}_{\Delta t} \mathbf{b}^n\| \leq C \left( \Delta t + d^n + d^{n-1} + \eta_T^n \right).$$

Consequently,

$$\|\delta \mathbf{U}\| \leq \|(\mathsf{D}_{\Delta t} \mathsf{K}^n)^{-1}\| \|\mathsf{D}_{\Delta t} \mathbf{b}^n\| \leq C \left( \Delta t + d^n + d^{n-1} + \eta_T^n \right),$$

which proves part (iii). Finally, compactness of the exact trajectory and continuity of the predictors, the inverse maps, and the trial update keep the coefficient arguments and reconstructed state in compact admissible neighborhoods after the same reduction of $\rho$ and $\overline{\Delta t}$. This proves part (i). $\square$

**Lemma B.2** (Stability of one regular step)**.** *Assume (A1)–(A4) with prescribed temperature, so that $\eta_T^n = 0$ and $T_*^n = T(t^n)$, and let $0 < \Delta t \leq \overline{\Delta t}$. If $\mathbf{U}^{n-1}$ and $\mathbf{U}^n$ lie in the $\rho$-neighborhood of Lemma B.1 with $e_y^k + e_z^k \leq \Delta t$ for $k = n-1, n$, then one constant-step update satisfies*

$$e_z^{n+1} \leq C\left(e_y^{n+1} + e_y^n + e_y^{n-1} + \Delta t^2\right). \tag{B.3}$$

*If $e_z^n \leq C(e_y^n + e_y^{n-1} + e_y^{n-2} + \Delta t^2)$, then*

$$e_y^{n+1} \leq (1 + C\Delta t)e_y^n + C\Delta t\left(e_y^{n-1} + e_y^{n-2}\right) + C\Delta t^3. \tag{B.4}$$

*At the first regular step $n = n_0$, (A4) gives $e_z^{n_0} \leq C_0\Delta t^2$, where $C_0$ denotes the constant implicit in (A4), and Eq.* (B.4) *holds without the $e_y^{n-2}$ term.*

*Proof of Lemma B.2.* Inserting $\delta\mathbf{U}_{\mathrm{ex}}^n$ of Eq. (72) into the exact-history assembly gives the scaled differential and algebraic residuals

$$\|\boldsymbol{\tau}_d^n\| \leq C\Delta t^3, \qquad \|\boldsymbol{\tau}_a^n\| \leq C\Delta t^2.$$

These bounds follow from Eqs. (73), (B.1), and (74), with the differential-row scaling of Eq. (B.2). Set $\Xi_n := e_y^n + e_y^{n-1} + e_z^n$. Lemma B.1 and the local error hypothesis give $\|\delta\mathbf{U}\| \leq C\Delta t$. The predicted kinetic matrices differ from the base-state derivative in the same assembly columns by $O(\Delta t + \Xi_n)$, and Lipschitz continuity bounds the coefficient and retained-source perturbations by $C\Xi_n$.

In physical concentration coordinates, let $\mathsf{D}_c^n = \mathrm{diag}(\mathsf{D}_\theta^n, \mathsf{D}_w^n)$ and $\delta\mathbf{y}^n = \mathsf{D}_c^n(\delta\boldsymbol{\Theta}, \delta\mathbf{W})^\top$, so that Eq. (62) gives $\mathbf{y}^{n+1} = \mathbf{y}^n + \delta\mathbf{y}^n$ exactly. Write $\mathbf{e}_y^k := \mathbf{y}^k - \mathbf{y}(t^k)$ and $\mathbf{e}_z^k := \mathbf{z}^k - \mathbf{z}(t^k)$, whose norms are $e_y^k$ and $e_z^k$. With $\delta\mathbf{z}^n$ denoting the numerical potential increment, define the increment errors by

$$\boldsymbol{\kappa}_y^n = \delta\mathbf{y}^n - \{\mathbf{y}(t^{n+1}) - \mathbf{y}(t^n)\}, \qquad \boldsymbol{\kappa}_z^n = \delta\mathbf{z}^n - \{\mathbf{z}(t^{n+1}) - \mathbf{z}(t^n)\}.$$

Multiplying the differential rows by $\Delta t$ and changing columns by $\mathrm{diag}((\mathsf{D}_c^n)^{-1}, \mathsf{I})$ removes the coordinate Jacobians from the mass blocks of Eq. (53). Subtracting the exact-history system in the same physical increment coordinates therefore gives

$$\begin{bmatrix} \mathsf{M} + \Delta t\,\mathcal{A}_n & \Delta t\,\mathcal{B}_n \\ \mathcal{C}_n & \mathcal{H}_n \end{bmatrix} \begin{bmatrix} \boldsymbol{\kappa}_y^n \\ \boldsymbol{\kappa}_z^n \end{bmatrix} = \begin{bmatrix} \mathbf{f}_d^n \\ \mathbf{f}_a^n \end{bmatrix}. \tag{B.5}$$

The blocks $\mathcal{A}_n$, $\mathcal{B}_n$, and $\mathcal{C}_n$ are uniformly bounded. The potential block $\mathcal{H}_n = \mathsf{K}_{\Phi\Phi}^n$ is unchanged by the concentration-column transformation. The endpoint charge operators and the kinetic potential derivatives in Eq. (53) therefore give

$$\|\mathcal{H}_n - \mathsf{G}_z(t^{n+1})\| \leq C(\Delta t + \Xi_n).$$

Let $\gamma := \sup_t \|\mathsf{G}_z(t)^{-1}\|$, which is finite by (A3). Since $\Xi_n \leq 2\Delta t$, a sufficiently small $\overline{\Delta t}$ gives

$$\|\mathsf{G}_z(t^{n+1})^{-1}(\mathcal{H}_n - \mathsf{G}_z(t^{n+1}))\| \leq \tfrac{1}{2}, \qquad \|\mathcal{H}_n^{-1}\| \leq 2\gamma.$$

The residual and perturbation estimates give

$$\|\mathbf{f}_d^n\| \leq C\Delta t\,\Xi_n + C\Delta t^3, \qquad \|\mathbf{f}_a^n\| \leq C\Xi_n + C\Delta t^2.$$

In particular, the mass matrix $\mathsf{M}$ is the same in both systems. All remaining differential-row coefficient and right-hand-side differences carry $\Delta t$, and coefficient differences multiply exact physical increments of size $O(\Delta t)$.

Eliminating $\boldsymbol{\kappa}_z^n$ from Eq. (B.5) yields

$$\left[\mathsf{M} + \Delta t(\mathcal{A}_n - \mathcal{B}_n\mathcal{H}_n^{-1}\mathcal{C}_n)\right]\boldsymbol{\kappa}_y^n = \mathbf{f}_d^n - \Delta t\,\mathcal{B}_n\mathcal{H}_n^{-1}\mathbf{f}_a^n.$$

The inverse on the left is $\mathsf{M}^{-1} + O(\Delta t)$, so that

$$\|\boldsymbol{\kappa}_y^n\| \leq C\Delta t\,\Xi_n + C\Delta t^3, \qquad \mathbf{y}^{n+1} - \mathbf{y}(t^{n+1}) = \mathbf{y}^n - \mathbf{y}(t^n) + \boldsymbol{\kappa}_y^n.$$

Taking norms gives

$$e_y^{n+1} \leq (1 + C\Delta t)e_y^n + C\Delta t\left(e_y^{n-1} + e_z^n\right) + C\Delta t^3. \tag{B.6}$$

The potential transport and gauge terms in Eq. (54) are linear in $\mathbf{z}^n$. Taylor expansion of the base reaction flux in the accepted potentials gives

$$\begin{aligned}
\mathbf{f}_a^n &= -\mathcal{H}_n\mathbf{e}_z^n + \mathbf{r}_a^n, \\
\|\mathbf{r}_a^n\| &\leq C\left(e_y^n + e_y^{n-1} + \Delta t^2\right) + C(\Delta t + \Xi_n)e_z^n \leq C\left(e_y^n + e_y^{n-1} + \Delta t^2\right).
\end{aligned}$$

The last inequality uses $e_z^n \leq \Delta t$ and $\Xi_n \leq 2\Delta t$. The difference between the base-state potential derivative and $\mathcal{H}_n$ therefore contributes only $O(\Delta t^2)$. The lower row of Eq. (B.5) now gives

$$\mathcal{H}_n\mathbf{e}_z^{n+1} = \mathcal{H}_n(\mathbf{e}_z^n + \boldsymbol{\kappa}_z^n) = \mathbf{r}_a^n - \mathcal{C}_n\boldsymbol{\kappa}_y^n.$$

Since $\boldsymbol{\kappa}_y^n = \mathbf{e}_y^{n+1} - \mathbf{e}_y^n$ and $\mathcal{C}_n$ is bounded,

$$\|\mathcal{H}_n\mathbf{e}_z^{n+1}\| \leq C\left(e_y^{n+1} + e_y^n + e_y^{n-1} + \Delta t^2\right).$$

The uniform bound on $\mathcal{H}_n^{-1}$ gives Eq. (B.3). Substitution of its old-level form into Eq. (B.6) gives Eq. (B.4). At the first regular step, (A4) supplies $e_z^{n_0} \leq C_0\Delta t^2$, so the $e_y^{n-2}$ term is absent. $\square$

For use in the remaining proofs, let $\{e^n\}$ be a nonnegative sequence satisfying

$$e^{n+1} \leq (1 + c_1 \Delta t) e^n + c_2 \Delta t \left( e^{n-1} + e^{n-2} \right) + b \Delta t^3$$

for constants $c_1, c_2, b > 0$. Define $\mathcal{E}^n := \max\{e^n, e^{n-1}, e^{n-2}\}$ and $a := c_1 + 2c_2$. Then

$$\mathcal{E}^{n+1} \leq (1 + a \Delta t) \mathcal{E}^n + b \Delta t^3.$$

Iteration on the constant-step grid gives

$$\mathcal{E}^n \leq (1 + a \Delta t)^{n-n_0} \left( \mathcal{E}^{n_0} + \frac{b}{a} \Delta t^2 \right) \leq e^{a(t^n - t^{n_0})} \left( \mathcal{E}^{n_0} + \frac{b}{a} \Delta t^2 \right).$$

*Proof of Theorem 3.2(i).* Fix $\rho$, $\overline{\Delta t}$, and the constants of Lemmas B.1 and B.2, let $a$, $b$ be the finite-memory constants for Eq. (B.4), and let $C_0$ be the starting constant of (A4). Set

$$C_* := e^{a(t^N - t^{n_0})} \left( C_0 + \frac{b}{a} \right), \qquad e_y^k + e_z^k \leq C_0 \Delta t^2, \qquad k \in \{n_0 - 1, n_0\}.$$

Suppose $e_y^k \leq C_* \Delta t^2$ for $n_0 - 1 \leq k \leq n$ and Eq. (B.3) holds for $n_0 < k \leq n$. Then

$$e_z^k \leq C_z \Delta t^2, \qquad C_z := \max\{C_0, C(3C_* + 1)\}, \qquad n_0 - 1 \leq k \leq n.$$

Reduce $\overline{\Delta t}$ so that

$$(C_* + C_z) \overline{\Delta t} \leq 1, \qquad L_U (C_* + C_z) \overline{\Delta t}^2 \leq \rho.$$

The Lipschitz latent maps then keep the states in the $\rho$-neighborhood with $e_y^k + e_z^k \leq \Delta t$, so both lemmas apply. The finite-memory estimate with $\mathcal{E}_y^n := \max\{e_y^n, e_y^{n-1}, e_y^{n-2}\}$ and $e_y^{n_0-2} := e_y^{n_0-1}$ gives

$$e_y^{n+1} \leq e^{a(t^{n+1} - t^{n_0})} \left( \mathcal{E}_y^{n_0} + \frac{b}{a} \Delta t^2 \right) \leq C_* \Delta t^2,$$

while Lemma B.2 gives Eq. (B.3) at level $n + 1$. Induction and Eq. (B.3) give Eq. (75). $\square$

On the same smooth regular segment, including the starting half levels $t^{n_0-3/2}$ and $t^{n_0-1/2}$, write $\mathbf{u}^n = (\mathbf{y}^n, \mathbf{z}^n)$ and let $\dot{Q}(\mathbf{u}^n, T_*^n)$ and $\dot{Q}_{\mathrm{ex}}(t) = \dot{Q}(\mathbf{y}(t), \mathbf{z}(t), T(t))$ denote the numerical source evaluation of Section 2.2 and the source map along the exact semi-discrete solution. The uniform-grid extrapolation satisfies

$$|T_*^n - T(t^n)| \leq \frac{3}{2} \varepsilon^{n-1/2} + \frac{1}{2} \varepsilon^{n-3/2} + C \Delta t^2.$$

The spatial quadrature in Eq. (40) is Lipschitz on the compact set of (A1)–(A2), which gives

$$\left| \dot{Q}(\mathbf{u}^n, T_*^n) - \dot{Q}_{\mathrm{ex}}(t^n) \right| \leq C \left( e_y^n + e_z^n + \varepsilon^{n-1/2} + \varepsilon^{n-3/2} \right) + C \Delta t^2. \tag{B.7}$$

*Proof of Theorem 3.2(ii).* Let $C_{A,\mathrm{ex}}^{n} = C_A(T(t^n))$. The centered trapezoidal rule on $[t^{n-1/2}, t^{n+1/2}]$ has a defect $\tau_T^n$ satisfying $|\tau_T^n| \leq C\Delta t^3$. Subtracting the exact thermal relation from Eq. (21) and using $C_A^n + \frac{1}{2} h_A \Delta t \geq C_{A,\min} > 0$ gives

$$\varepsilon^{n+1/2} \leq \varepsilon^{n-1/2} + C\Delta t \left| \dot{Q}(\mathbf{u}^n, T_*^n) - \dot{Q}_{\mathrm{ex}}(t^n) \right| + C\Delta t \left| T_*^n - T(t^n) \right| + C\Delta t^3. \tag{B.8}$$

The conditions $C_A^n > 0$ and $h_A \geq 0$ imply

$$\left| C_A^n - \tfrac{1}{2} h_A \Delta t \right| \leq C_A^n + \tfrac{1}{2} h_A \Delta t.$$

Division by the positive denominator in the thermal error relation bounds the multiplier of $\varepsilon^{n-1/2}$ by one in modulus. Assumption (A2) also gives

$$|C_A^n - C_{A,\mathrm{ex}}^n| \leq C |T_*^n - T(t^n)|.$$

The temperature estimate and Eq. (B.7) convert Eq. (B.8) into

$$\varepsilon^{n+1/2} \leq \varepsilon^{n-1/2} + C\Delta t \left( e_y^n + e_z^n + \varepsilon^{n-1/2} + \varepsilon^{n-3/2} \right) + C\Delta t^3. \tag{B.9}$$

The electrochemical coefficient temperatures satisfy

$$|T^{n+1/2} - T(t^{n+1/2})| = \varepsilon^{n+1/2}, \qquad |T_*^{n+1} - T(t^{n+1})| \leq C(\varepsilon^{n+1/2} + \varepsilon^{n-1/2}) + C\Delta t^2.$$

Proposition 3.1 and (A2) therefore preserve the differential and algebraic defect orders up to these temperature errors. The retained endpoint sources satisfy

$$\|\mathbf{j}^n - \mathbf{j}(t^n)\| + \|\mathsf{T}_{t^{+,n}} \mathbf{j}^n - (\mathsf{T}\mathbf{j})(t^n)\| \leq C \left( e_y^n + e_y^{n-1} + e_z^n \right) + C \left( \varepsilon^{n-1/2} + \varepsilon^{n-3/2} \right) + C\Delta t^2,$$

and enter only the differential rows with the factor $\Delta t$ from Eq. (B.2). The argument of Lemma B.2 then gives

$$e_y^{n+1} \leq (1 + C\Delta t) e_y^n + C\Delta t \left( e_y^{n-1} + e_z^n \right) + C\Delta t \left( \varepsilon^{n+1/2} + \varepsilon^{n-1/2} + \varepsilon^{n-3/2} \right) + C\Delta t^3, \tag{B.10}$$

$$e_z^{n+1} \leq C \left( e_y^{n+1} + e_y^n + e_y^{n-1} + \varepsilon^{n+1/2} + \varepsilon^{n-1/2} + \Delta t^2 \right). \tag{B.11}$$

For $n > n_0$, Eq. (B.11) at the previous level gives

$$e_z^n \leq C \left( e_y^n + e_y^{n-1} + e_y^{n-2} + \varepsilon^{n-1/2} + \varepsilon^{n-3/2} + \Delta t^2 \right).$$

At $n = n_0$, (A4) instead supplies $e_z^{n_0} \leq C_0 \Delta t^2$. With $q^n := e_y^n + \varepsilon^{n-1/2}$, substitution into Eqs. (B.9) and (B.10) gives

$$q^{n+1} \leq (1 + C\Delta t) q^n + C\Delta t q^{n-1} + C\Delta t q^{n-2} + C\Delta t^3. \tag{B.12}$$

Assumption (A4) and the two starting half-level temperatures give $q^k \leq C_0 \Delta t^2$ for $k \in \{n_0 - 1, n_0\}$. Set $q^{n_0-2} := q^{n_0-1}$, $C^* := e^{a(t^N - t^{n_0})}(C_0 + b/a)$, and $C_z := \max\{C_0, C(5C^* + 1)\}$, where $a$ and $b$ are the finite-memory constants for Eq. (B.12). Define $\mathcal{Q}^n := \max\{q^n, q^{n-1}, q^{n-2}\}$ and reduce $\overline{\Delta t}$ so that

$$(C^* + C_z)\overline{\Delta t} \leq 1, \qquad \max\{L_U(C^* + C_z), C(C^* + 1)\}\overline{\Delta t}^2 < \rho.$$

Suppose $q^k \leq C^* \Delta t^2$ for $n_0 - 1 \leq k \leq n$ and Eq. (B.11) holds for $n_0 < k \leq n$. The starting bounds and the old-level algebraic estimate give

$$e_z^k \leq C_z \Delta t^2, \qquad n_0 - 1 \leq k \leq n.$$

The state errors are at most $\Delta t$ and remain in the $\rho$-neighborhood, and the two preceding half-level errors bound $T_*^n$ in its coefficient neighborhood. The thermal update uses only these known states, so Eq. (B.9) first gives

$$\varepsilon^{n+1/2} \leq C(C^* + 1)\Delta t^2, \qquad \eta_T^n + |T_*^n - T(t^n)| \leq C(C^* + 1)\Delta t^2 < \rho.$$

Lemma B.1 therefore applies to the electrochemical step, and the perturbed recurrences hold. The finite-memory estimate gives

$$q^{n+1} \leq \mathcal{Q}^{n+1} \leq e^{a(t^{n+1} - t^{n_0})} \left( \mathcal{Q}^{n_0} + \frac{b}{a} \Delta t^2 \right) \leq C^* \Delta t^2.$$

Equation (B.11) gives the algebraic bound at level $n + 1$ and closes the induction. These estimates imply Eq. (76). $\square$

*Proof of Theorem 3.3.* Premultiply Eq. (41) by $\mathbf{u}_s^T$ and Eq. (42) by $\mathbf{1}_N^T$. Equations (77) and (78) cancel the transport and transference fluxes, and the boundary vectors of Eq. (38) vanish in both rows, so that no boundary term survives the projection. The two reaction terms satisfy

$$-\frac{1}{2}\mathbf{1}_P^T \mathsf{A}(\widehat{\mathbf{j}}^{\,n+1} + \mathbf{j}^n) + \frac{1}{2}\mathbf{1}_P^T \mathsf{A}(\widehat{\mathbf{j}}^{\,n+1} + \mathbf{j}^n) = 0.$$

The projected residual and the explicit mass modification therefore give

$$\mathcal{M}_{\mathrm{Li}}^{n+1} - \mathcal{M}_{\mathrm{Li}}^n = \Delta t_n \left( \mathbf{u}_s^T \mathbf{r}_\theta^{n+1} + \mathbf{1}_N^T \mathbf{r}_W^{n+1} \right) + \delta_{n+1}^{\mathrm{mod}} = \Delta t_n \rho_{n+1} + \delta_{n+1}^{\mathrm{mod}}.$$

This is Eq. (80). For an exactly solved and unmodified step, $\rho_{n+1} = \delta_{n+1}^{\mathrm{mod}} = 0$. Summation over accepted steps gives Eq. (79).

$\square$

## References

[1] M. Doyle, T. F. Fuller, J. Newman, Modeling of galvanostatic charge and discharge of the lithium/polymer/insertion cell, Journal of the Electrochemical Society 140 (6) (1993) 1526–1533.

[2] T. F. Fuller, M. Doyle, J. Newman, Simulation and optimization of the dual lithium ion insertion cell, Journal of the Electrochemical Society 141 (1) (1994) 1–10.

[3] J. Newman, K. E. Thomas-Alyea, Electrochemical Systems, 3rd Edition, Wiley-Interscience, Hoboken, NJ, 2004.

[4] V. Ramadesigan, P. W. C. Northrop, S. De, S. Santhanagopalan, R. D. Braatz, V. R. Subramanian, Modeling and simulation of lithium-ion batteries from a systems engineering perspective, Journal of the Electrochemical Society 159 (3) (2012) R31–R45.

[5] C.-H. Chen, F. Brosa Planella, K. O'Regan, D. Gastol, W. D. Widanage, E. Kendrick, Development of experimental techniques for parameterization of multi-scale lithium-ion battery models, Journal of the Electrochemical Society 167 (8) (2020) 080534.

[6] K. O'Regan, F. Brosa Planella, W. D. Widanage, E. Kendrick, Thermal-electrochemical parameters of a high energy lithium-ion cylindrical battery, Electrochimica Acta 425 (2022) 140700.

[7] A. Zuo, R. Fang, Z. Wu, Z. Li, Diffusion-limited C-rate: A criterion of rate performance for lithium-ion batteries, Journal of Energy Storage 56 (2022) 105920. doi:10.1016/j.est.2022.105920.

[8] P. W. C. Northrop, V. Ramadesigan, S. De, V. R. Subramanian, Coordinate transformation, orthogonal collocation, model reformulation and simulation of electrochemical-thermal behavior of lithium-ion battery stacks, Journal of the Electrochemical Society 158 (12) (2011) A1461–A1477.

[9] P. W. C. Northrop, B. Suthar, V. Ramadesigan, S. Santhanagopalan, R. D. Braatz, V. R. Subramanian, Efficient simulation and reformulation of lithium-ion battery models for enabling electric transportation, Journal of the Electrochemical Society 161 (8) (2014) E3149–E3157.

[10] Z. Mao, R. E. White, A finite-difference method for pseudo-two-dimensional boundary value problems, Journal of The Electrochemical Society 141 (1) (1994) 151–156.

[11] M. D. Berliner, D. A. Cogswell, M. Z. Bazant, R. D. Braatz, Methods—PETLION: Open-source software for millisecond-scale porous electrode theory-based lithium-ion battery simulations, Journal of the Electrochemical Society 168 (9) (2021) 090504.

[12] I. Korotkin, S. Sahu, S. E. J. O'Kane, G. Richardson, J. M. Foster, DandeLiion v1: An extremely fast solver for the Newman model of lithium-ion battery (dis)charge, Journal of the Electrochemical Society 168 (6) (2021) 060544.

[13] M. Torchio, L. Magni, R. B. Gopaluni, R. D. Braatz, D. M. Raimondo, LIONSIMBA: A MATLAB framework based on a finite volume model suitable for Li-ion battery design, simulation, and control, Journal of the Electrochemical Society 163 (7) (2016) A1192–A1205.

[14] V. Sulzer, S. G. Marquis, R. Timms, M. Robinson, S. J. Chapman, Python Battery Mathematical Modelling (PyBaMM), Journal of Open Research Software 9 (1) (2021) 14.

[15] R. Fang, M. Kronbichler, M. Wurzer, W. A. Wall, Parallel, physics-oriented, monolithic solvers for three-dimensional, coupled finite element models of lithium-ion cells, Computer Methods in Applied Mechanics and Engineering 350 (2019) 803–835.

[16] S. Han, Y. Tang, S. Khaleghi Rahimian, A numerically efficient method of solving the full-order pseudo-2-dimensional (P2D) Li-ion cell model, Journal of Power Sources 490 (2021) 229571. doi:10.1016/j.jpowsour.2021.229571.

[17] M. T. Lawder, V. Ramadesigan, B. Suthar, V. R. Subramanian, Extending explicit and linearly implicit ODE solvers for index-1 DAEs, Computers & Chemical Engineering 82 (2015) 283–292. doi:10.1016/j.compchemeng.2015.07.002.

[18] Q. Chen, X. S. Chen, Z. Li, A fast numerical method with non-iterative source term for pseudo-two-dimension lithium-ion battery model, Journal of Power Sources 577 (2023) 233258. doi:10.1016/j.jpowsour.2023.233258.

[19] J. Kim, A. Mallarapu, S. Santhanagopalan, J. Newman, A robust numerical treatment of solid-phase diffusion in pseudo two-dimensional lithium-ion battery models, Journal of Power Sources 556 (2023) 232413.

[20] Y. Li, T. Wik, Q. Zhu, Y. Huang, Y. Cai, C. Zou, A fast fixed-point solution framework for the P2D model of lithium-ion batteries, Journal of Power Sources 661 (2026) 238591. doi:10.1016/j.jpowsour.2025.238591.

[21] K. Haghverdi, D. L. Danilov, G. Mulder, L. D. Couto, R.-A. Eichel, Joint dynamics and efficient initialization techniques for potentials and currents in the P2D battery model, Scientific Reports 15 (2025) 16477. doi:10.1038/s41598-025-99733-y.

[22] D. Gotti, M. Prodanovic, S. Pinilla, D. Muñoz-Torrero, E. García-Quismondo, J. Palma, A novel Doyle-Fuller-Newman battery model formulation for online parameter estimation, Journal of Energy Storage 141 (2026) 119115. doi:10.1016/j.est.2025.119115.

[23] S. M. Ayalasomayajula, D. Cogswell, D. Zhuang, R. E. García, Performance benchmarks for open source porous electrode theory models, Heliyon 10 (7) (2024) e27830.

[24] Y. Ji, Y. Zhang, C.-Y. Wang, Li-ion cell operation at low temperatures, Journal of The Electrochemical Society 160 (4) (2013) A636–A649. doi:10.1149/2.047304jes.

[25] S. Tippmann, D. Walper, L. Balboa, B. Spier, W. G. Bessler, Low-temperature charging of lithium-ion cells part I: Electrochemical modeling and experimental investigation of degradation behavior, Journal of Power Sources 252 (2014) 305–316. doi:10.1016/j.jpowsour.2013.12.022.

[26] A. M. Bizeray, S. Zhao, S. R. Duncan, D. A. Howey, Lithium-ion battery thermal-electrochemical model-based state estimation using orthogonal collocation and a modified extended Kalman filter, Journal of Power Sources 296 (2015) 400–412. doi:10.1016/j.jpowsour.2015.07.019.

[27] A. Subramaniam, S. Kolluri, S. Santhanagopalan, V. R. Subramanian, An efficient electrochemical-thermal tanks-in-series model for lithium-ion batteries, Journal of The Electrochemical Society 167 (11) (2020) 113506. doi:10.1149/1945-7111/aba700.

[28] S. Carelli, W. G. Bessler, Prediction of reversible lithium plating with a pseudo-3d lithium-ion battery model, Journal of The Electrochemical Society 167 (10) (2020) 100515. doi:10.1149/1945-7111/ab95c8.

[29] A. M. Ramos, On the well-posedness of a mathematical model for lithium-ion batteries, Applied Mathematical Modelling 40 (1) (2016) 115–125.

[30] J. I. Díaz, D. Gómez-Castro, A. M. Ramos, On the well-posedness of a multiscale mathematical model for lithium-ion batteries, Advances in Nonlinear Analysis 8 (1) (2019) 1132–1157.

[31] R. Bermejo, Numerical analysis of a finite element formulation of the P2D model for lithium-ion cells, Numerische Mathematik 149 (2021) 463–505.

[32] S. Xu, L. Cao, Optimal-rate error estimates and a twice decoupled solver for a backward Euler finite element scheme of the Doyle–Fuller–Newman model of lithium-ion cells, Journal of Computational and Applied Mathematics 476 (2026) 117131. doi:10.1016/j.cam.2025.117131.

[33] S. Xu, L. Cao, Optimal convergence in finite element semidiscrete error analysis of the Doyle–Fuller–Newman model beyond one dimension with a novel projection operator, IMA Journal of Numerical Analysis (2025) draf065. doi:10.1093/imanum/draf065.

[34] R. Bermejo, P. Galán del Sastre, An implicit-explicit Runge–Kutta–Chebyshev finite element method for the nonlinear lithium-ion battery equations, Applied Mathematics and Computation 361 (2019) 398–420. doi:10.1016/j.amc.2019.05.011.

[35] S. Kosch, Y. Zhao, J. Sturm, J. Schuster, G. Mulder, E. Ayerbe, A. Jossen, A computationally efficient multi-scale model for lithium-ion cells, Journal of the Electrochemical Society 165 (10) (2018) A2374–A2388. doi:10.1149/2.1241810jes.

[36] V. Esfahanian, F. Chaychizadeh, H. Dehghandorost, H. Shokouhmand, An efficient thermal-electrochemical simulation of lithium-ion battery using proper mathematical-physical CFD schemes, Journal of The Electrochemical Society 166 (8) (2019) A1520–A1534. doi:10.1149/2.0681908jes.

[37] J. Mora-Paz, High-order transient multidimensional simulation of a thermo-electro-chemo-mechanical model for lithium-ion batteries, Journal of Computational Physics 519 (2024) 113392. doi:10.1016/j.jcp.2024.113392.

[38] S. Kim, J. Ko, J. Ha, S. Kim, Y. M. Lee, J.-I. Choi, VOLTA_PXD: Efficient pseudo-four-dimensional electrochemical-thermal simulation framework for large-format lithium-ion batteries, Computer Physics Communications 329 (2026) 110374. doi:10.1016/j.cpc.2026.110374.

[39] M. S. Metti, J. Xu, C. Liu, Energetically stable discretizations for charge transport and electrokinetic models, Journal of Computational Physics 306 (2016) 1–18.

[40] J. Ding, Z. Wang, S. Zhou, Structure-preserving and efficient numerical methods for ion transport, Journal of Computational Physics 418 (2020) 109597.

[41] C. Liu, C. Wang, S. M. Wise, X. Yue, S. Zhou, A positivity-preserving, energy stable and convergent numerical scheme for the Poisson–Nernst–Planck system, Mathematics of Computation 90 (331) (2021) 2071–2106.

[42] Q. Cheng, J. Shen, A new Lagrange multiplier approach for constructing structure preserving schemes, I. Positivity preserving, Computer Methods in Applied Mechanics and Engineering 391 (2022) 114585.

[43] J. Shen, J. Xu, Unconditionally positivity preserving and energy dissipative schemes for Poisson–Nernst–Planck equations, Numerische Mathematik 148 (3) (2021) 671–697.

[44] J. Ding, X. Ji, S. Zhou, Entropy increasing numerical methods for prediction of reversible and irreversible heating in supercapacitors, SIAM Journal on Scientific Computing 48 (3) (2026) B490–B516. doi:10.1137/24M1693623.

[45] COMSOL AB, Battery Design Module User’s Guide, Version 6.3, https://doc.comsol.com/6.3/doc/com.comsol.help.battery/battery_ug_electrochem_battery.06.02.html, Section “The Lithium-Ion Battery Interface,” advanced setting “Use logarithm formulation for electrolyte salt concentration”; accessed 23 August 2026 (2024).

[46] S. B. Lee, S. Onori, A robust and sleek electrochemical battery model implementation: A MATLAB framework, Journal of The Electrochemical Society 168 (9) (2021) 090527. doi:10.1149/1945-7111/ac22c8.

[47] S. Ha, S. Onori, COBRAPRO: An open-source software for the Doyle–Fuller–Newman model with co-simulation parameter optimization framework, Journal of The Electrochemical Society 171 (9) (2024) 090522. doi:10.1149/1945-7111/ad7292.

[48] M. Lees, An extrapolated Crank–Nicolson difference scheme for quasilinear parabolic equations, in: W. F. Ames (Ed.), Nonlinear Partial Differential Equations: A Symposium on Methods of Solution, Academic Press, New York, 1967, pp. 193–201. doi:10.1016/B978-1-4831-9647-3.50017-0.

[49] J. Douglas, Jr., T. Dupont, Galerkin methods for parabolic equations, SIAM Journal on Numerical Analysis 7 (4) (1970) 575–626. doi:10.1137/0707048.

[50] T. Dupont, G. Fairweather, J. P. Johnson, Three-level Galerkin methods for parabolic equations, SIAM Journal on Numerical Analysis 11 (2) (1974) 392–410. doi:10.1137/0711034.

[51] J. R. Cannon, R. E. Ewing, A Galerkin procedure for systems of differential equations, Calcolo 17 (1) (1980) 1–23. doi:10.1007/BF02575859.

[52] U. M. Ascher, S. J. Ruuth, B. T. R. Wetton, Implicit-explicit methods for time-dependent partial differential equations, SIAM Journal on Numerical Analysis 32 (3) (1995) 797–823. doi:10.1137/0732037.

[53] Y. He, W. Sun, Stability and convergence of the Crank–Nicolson/Adams–Bashforth scheme for the time-dependent Navier–Stokes equations, SIAM Journal on Numerical Analysis 45 (2) (2007) 837–869. doi:10.1137/050639910.

[54] B. Li, H. Gao, W. Sun, Unconditionally optimal error estimates of a Crank–Nicolson Galerkin method for the nonlinear thermistor equations, SIAM Journal on Numerical Analysis 52 (2) (2014) 933–954. doi:10.1137/120892465.

[55] X. Pan, K.-H. Kim, J.-I. Choi, Efficient monolithic projection method with staggered time discretization for natural convection problems, International Journal of Heat and Mass Transfer 144 (2019) 118677. doi:10.1016/j.ijheatmasstransfer.2019.118677.

[56] X. Pan, K.-H. Kim, J.-I. Choi, Monolithic projection-based method with staggered time discretization for solving non-Oberbeck–Boussinesq natural convection flows, Journal of Computational Physics 463 (2022) 111238. doi:10.1016/j.jcp.2022.111238.

[57] T. Xu, J.-I. Choi, Efficient monolithic immersed boundary projection method for incompressible flows with heat transfer, Journal of Computational Physics 477 (2023) 111929. doi:10.1016/j.jcp.2023.111929.

[58] E. Hairer, G. Wanner, Solving Ordinary Differential Equations II: Stiff and Differential-Algebraic Problems, 2nd Edition, Vol. 14 of Springer Series in Computational Mathematics, Springer, Berlin, 1996.

[59] E. Hairer, S. P. Nørsett, G. Wanner, Solving Ordinary Differential Equations I: Nonstiff Problems, 2nd Edition, Vol. 8 of Springer Series in Computational Mathematics, Springer, Berlin, 1993. doi:10.1007/978-3-540-78862-1.

[60] Y. Zeng, P. Albertus, R. Klein, N. Chaturvedi, A. Kojic, M. Z. Bazant, J. Christensen, Efficient conservative numerical schemes for 1D nonlinear spherical diffusion equations with applications in battery modeling, Journal of the Electrochemical Society 160 (9) (2013) A1565–A1571. doi:10.1149/2.102309jes.

[61] V. Thomée, Galerkin Finite Element Methods for Parabolic Problems, 2nd Edition, Vol. 25 of Springer Series in Computational Mathematics, Springer, Berlin, 2006. doi:10.1007/3-540-33122-0.

[62] E. Hairer, C. Lubich, M. Roche, The Numerical Solution of Differential-Algebraic Systems by Runge–Kutta Methods, Vol. 1409 of Lecture Notes in Mathematics, Springer, Berlin, 1989. doi:10.1007/BFb0093947.

[63] J. Landesfeind, H. A. Gasteiger, Temperature and concentration dependence of the ionic transport properties of lithium-ion battery electrolytes, Journal of the Electrochemical Society 166 (14) (2019) A3079–A3097.

# Supplementary material for “BEST-P2D: A conservative, admissibility-preserving Crank–Nicolson solver with staggered thermal coupling for electrothermal lithium-ion battery models”

Jung-Il Choi[a,b,c]

[a] *School of Mathematics and Computing (Computational Science and Engineering), Yonsei University, Seoul 03722, Republic of Korea*
[b] *Department of Battery Engineering, Yonsei University, Seoul 03722, Republic of Korea*
[c] *Innovative & Intelligent Computational Science Institute (IN2CSI), Yonsei University, Seoul 03722, Republic of Korea*

## S1. Direct-concentration CN–STD formulation

Direct CN–STD uses the governing equations, finite-volume operators, two-time-level differences, staggered thermal time levels, coefficient temperatures, and endpoint charge constraints of Section 2 of the main article, but stores and assembles $(\mathbf{c}_s, \mathbf{c}_e)$ directly, whereas BEST-P2D uses $(\boldsymbol{\Theta}, \mathbf{W})$ as its storage and assembly coordinates. Both formulations predict physical concentrations, and BEST-P2D maps the admissible predictors to latent coordinates before assembly. The coordinate choice changes the kinetic linearization and finite-grid particle-surface reconstruction, not the bulk physical-concentration extrapolation. The two formulations discretize the same continuous P2D model and use the same two-time-level time-difference construction, but they are not algebraically identical at finite $\Delta t$ and $\Delta r$. The term direct-concentration distinguishes this coordinate choice from the structured direct solution of the coupled block system.

### *S1.1. Physical-coordinate formulation*

The direct state, increment, and endpoint update are defined as

$$\mathbf{U}_c^n = (\mathbf{c}_s^n, \mathbf{c}_e^n, \Phi_s^n, \Phi_e^n)^\top, \quad \delta\mathbf{U}_c = (\delta\mathbf{c}_s, \delta\mathbf{c}_e, \delta\Phi_s, \delta\Phi_e)^\top, \quad \mathbf{U}_c^{n+1} = \mathbf{U}_c^n + \delta\mathbf{U}_c. \tag{S1}$$

For $i = 1, \ldots, P$, the surface value and its increment are reconstructed from the two outer shell values as

$$c_{s,i}^{\mathrm{surf},n} = (1 + \gamma_r)c_{s,i,N_r}^n - \gamma_r c_{s,i,N_r-1}^n, \quad \delta c_{s,i}^{\mathrm{surf}} = (1 + \gamma_r)\delta c_{s,i,N_r} - \gamma_r \delta c_{s,i,N_r-1}, \tag{S2}$$

with the endpoint surface value given by $c_{s,i}^{\mathrm{surf},n+1} = c_{s,i}^{\mathrm{surf},n} + \delta c_{s,i}^{\mathrm{surf}}$. Equation (S2) extrapolates the physical shell concentrations, whereas BEST-P2D extrapolates $\theta$ before applying the logistic map in Eq. (35) of the main article, so that the two surface values differ at finite radial resolution.

*Email address:* `jic@yonsei.ac.kr` (Jung-Il Choi)

For $\mathbf{q} \in \{\mathbf{c}_s, \mathbf{c}_e\}$, the regular predictors are defined as

$$\widehat{\mathbf{q}}^{\,n+1/2} = \mathbf{q}^n + \frac{r_n}{2}\left(\mathbf{q}^n - \mathbf{q}^{n-1}\right), \quad \widehat{\mathbf{c}}_e^{\,n+1} = \mathbf{c}_e^n + r_n\left(\mathbf{c}_e^n - \mathbf{c}_e^{n-1}\right). \tag{S3}$$

For a smooth solution separated from the concentration bounds on a regular interval with bounded adjacent step ratios, Eq. (S3) is second-order accurate at both predicted time levels. The midpoint concentrations define the transport coefficients and kinetic derivatives, while the endpoint electrolyte predictor defines the charge coefficients. At startup or restart, a provisional half step gives the state $\mathbf{q}_h$, so that

$$\widehat{\mathbf{q}}^{\,n+1/2} = \mathbf{q}_h, \qquad \widehat{\mathbf{c}}_e^{\,n+1} = 2\mathbf{c}_{e,h} - \mathbf{c}_e^n, \tag{S4}$$

after which the provisional state and its source and thermal histories are discarded.

The direct concentration predictors must lie in the open domains of all evaluated material and kinetic functions, and after the solve, the reconstructed endpoint is accepted only if

$$0 < c_{s,i,m}^{n+1} < c_{s,i}^{\max}, \qquad 0 < c_{s,i}^{\mathrm{surf},n+1} < c_{s,i}^{\max}, \qquad c_{e,\ell}^{n+1} > 0 \tag{S5}$$

for $i = 1, \ldots, P$, $m = 1, \ldots, N_r$, and $\ell = 1, \ldots, N$. A violation rejects the trial, after which the adaptive controller reduces the step, whereas a fixed-step or minimum-step violation is reported as a bounded stop. Direct CN–STD applies no clipping, projection, or minimum-step depletion modification. The corresponding BEST-P2D physical reconstruction and concentration-bound treatment are given in Section 2.6 of the main article.

### *S1.2. Single linearization and coupled system*

The electrolyte logarithm in the charge row is linearized in the direct coordinate as

$$\widetilde{\boldsymbol{\ell}}_e^{\,n+1} = \ln \mathbf{c}_e^n + \mathsf{H}_e^n \delta\mathbf{c}_e, \qquad \mathsf{H}_e^n = \operatorname{diag}\left\{\frac{1}{c_{e,i}^n}\right\}_{i=1}^{N}, \tag{S6}$$

where the logarithm acts componentwise. The vector $\widetilde{\boldsymbol{\ell}}_e^{\,n+1}$ is the charge-row assembly coordinate, not the logarithm of the accepted physical endpoint in Eq. (S1). The endpoint-temperature base reaction and its single linearization can be written as

$$\begin{aligned}
\mathbf{j}_{b,c}^{\,n+1} &= \mathbf{j}\left(\mathbf{c}_s^n, \mathbf{c}_e^n, \Phi_s^n, \Phi_e^n, T_*^{n+1}\right), \\
\widehat{\mathbf{j}}_c^{\,n+1} &= \mathbf{j}_{b,c}^{\,n+1} + \mathsf{B}_{c_s}^n \delta\mathbf{c}_s + \mathsf{B}_{c_e}^n \delta\mathbf{c}_e + \mathsf{B}_s^n \delta\Phi_s + \mathsf{B}_e^n \delta\Phi_e,
\end{aligned} \tag{S7}$$

where the reaction operator $\mathbf{j}(\mathbf{c}_s^n, \ldots)$ and $\mathsf{B}_{c_s}^n$ include the particle-surface restriction in Eq. (S2), and the matrices $\mathsf{B}_{c_s}^n$ and $\mathsf{B}_{c_e}^n$ are the analytical Butler–Volmer derivatives in the direct coordinates.

The cation-flux linearization follows Eq. (51) of the main article with $\widehat{\mathbf{j}}^{\,n+1}$ and $\mathbf{j}_b^{n+1}$ replaced by their direct-coordinate counterparts.

The uncoupled concentration blocks are defined as

$$\mathsf{K}^n_{c_s,0} = \frac{\mathsf{V}}{\Delta t_n} + \frac{1}{2}\mathsf{L}_r^{n+1/2}, \qquad \mathsf{K}^n_{c_e,0} = \frac{\mathsf{M}_e}{\Delta t_n} - \frac{1}{2}\mathsf{L}_x^{n+1/2}. \tag{S8}$$

Substitution in Eqs. (41)–(44) of the main article gives the coupled system

$$\mathsf{K}^n_c \delta \mathbf{U}_c = \mathbf{b}^n_c, \tag{S9}$$

where

$$\mathsf{K}^n_c = \begin{bmatrix} \mathsf{K}^n_{c_s,0} & \mathsf{0} & \mathsf{0} & \mathsf{0} \\ \mathsf{0} & \mathsf{K}^n_{c_e,0} & \mathsf{0} & \mathsf{0} \\ \mathsf{0} & \mathsf{0} & \mathsf{P}_g\mathsf{L}_\sigma^{n+1} + \mathbf{e}_1\mathbf{e}_1^\top & \mathsf{0} \\ \mathsf{0} & \mathsf{L}_{\kappa_D}^{n+1}\mathsf{H}_e^n & \mathsf{0} & -\mathsf{L}_\kappa^{n+1} \end{bmatrix} + \begin{bmatrix} \frac{1}{2}\mathsf{Q}_r \\ \frac{1}{2}\left(-\mathsf{E}^\top\mathsf{A} + \mathsf{T}_j^n\right) \\ -F\mathsf{P}_g\mathsf{A} \\ -F\mathsf{E}^\top\mathsf{A} \end{bmatrix} \begin{bmatrix} \left(\mathsf{B}^n_{c_s}\right)^\top \\ \left(\mathsf{B}^n_{c_e}\right)^\top \\ \left(\mathsf{B}^n_s\right)^\top \\ \left(\mathsf{B}^n_e\right)^\top \end{bmatrix}^\top. \tag{S10}$$

The right-hand side is given by

$$\mathbf{b}^n_c = \left(\mathbf{R}^n_{c_s} + \mathbf{bc}_{c_s}, \mathbf{R}^n_{c_e} + \mathbf{bc}_{c_e}, \mathbf{R}^n_{\phi_s} + \mathbf{bc}_{\phi_s}, \mathbf{R}^n_{\phi_e} + \mathbf{bc}_{\phi_e}\right)^\top. \tag{S11}$$

The four known terms follow Eq. (54) of the main article under the exact replacements $\mathbf{R}^n_p \mapsto \mathbf{R}^n_{c_s}$, $\mathbf{R}^n_W \mapsto \mathbf{R}^n_{c_e}$, $\mathbf{R}^n_s \mapsto \mathbf{R}^n_{\phi_s}$, $\mathbf{R}^n_e \mapsto \mathbf{R}^n_{\phi_e}$, $\mathbf{j}_b^{n+1} \mapsto \mathbf{j}_{b,c}^{n+1}$, and $\mathbf{W}^n \mapsto \ln \mathbf{c}_e^n$ in the electrolyte-potential row, while the boundary vectors are unchanged. The block LU decomposition in Section 2.4.3 of the main article applies after replacing the two concentration blocks and their couplings by Eq. (S10), so that each regular step uses one structured solve without a nonlinear endpoint correction. Applying $\mathbf{u}_s^\top$ and $\mathbf{1}_N^\top$ to the direct solid and electrolyte mass-balance rows, respectively, gives the discrete lithium-cancellation identity of Section 3.2 of the main article for every accepted Direct step.

### *S1.3. Direct-coordinate verification*

Figure S1 presents the reference-error convergence of Direct CN–STD, computed with the native-interval error definitions of Section 4.2 of the main article. The temporal study compares $\Delta t = 0.125$–$8$ s on the baseline grid with the 0.0625 s reference, and the spatial study compares G1–G4 with G5 at $\Delta t = 0.25$ s over 32–3199.75 s. For $\Delta t = 4$ and 8 s, each supported interval ends immediately before the midpoint solid-coefficient predictor leaves its open domain. The finest temporal self-convergence triplet, $\Delta t = 0.25$, 0.125, and 0.0625 s, gives orders from 1.919 to 2.282, and the G3/G4/G5 spatial triplet gives orders from 2.188 to 2.821 over the five monitored quantities. The two incomplete sequences are excluded from the temporal-order estimate. These rates show second-order accuracy on the fine sequences.

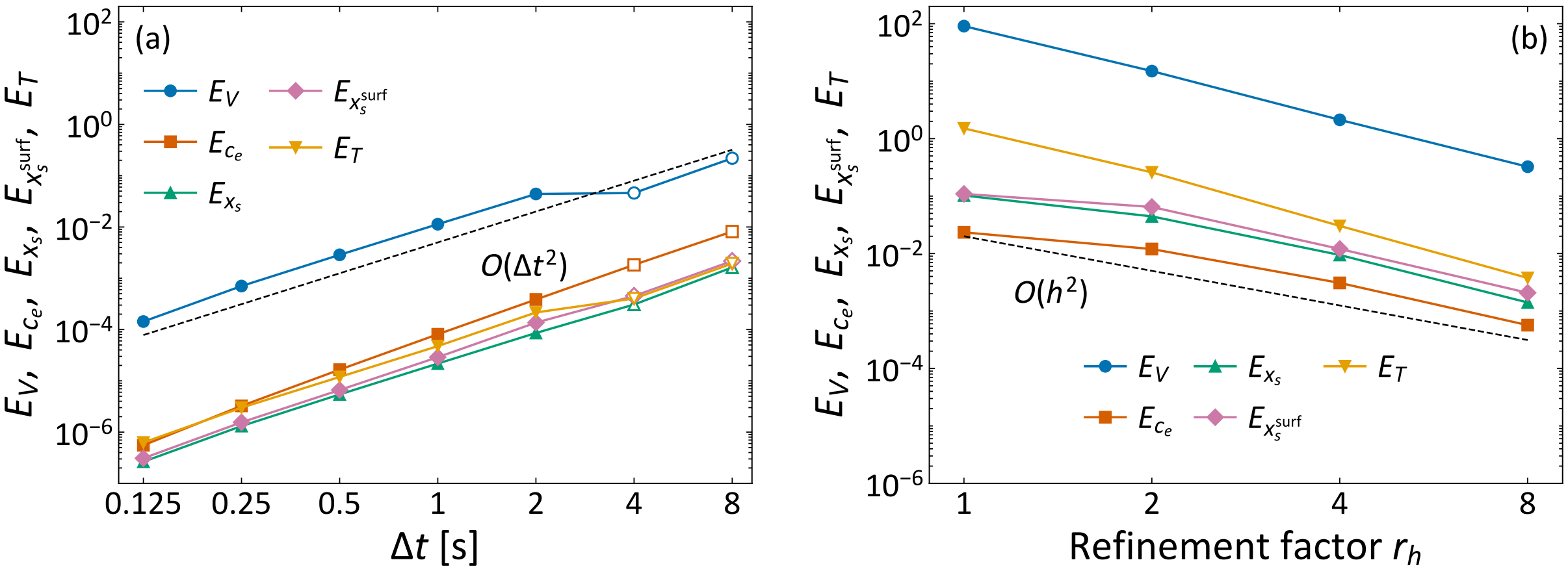

Figure S1: Reference-error convergence for Direct CN–STD at 1C and 25°C: (a) temporal refinement and (b) proportional spatial refinement. Circles, squares, upward triangles, diamonds, and downward triangles denote $E_V$, $E_{c_e}$, $E_{x_s}$, $E_{x_s^{\mathrm{surf}}}$, and $E_T$, respectively. Filled and open temporal symbols identify cutoff completion and truncated supported intervals, and dashed lines show second-order guides.

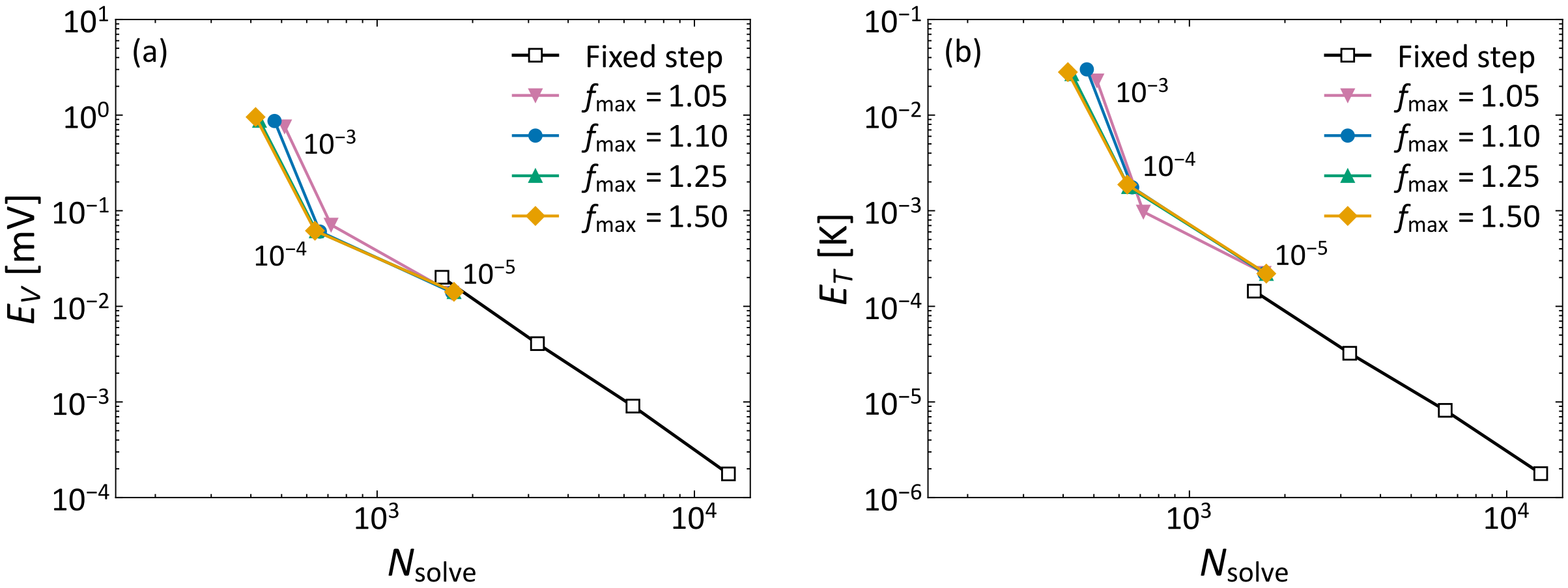

Figure S2: Direct CN–STD work–precision results at 1C and 25°C on the baseline grid: (a) terminal-voltage error and (b) temperature error. Open squares denote fixed steps. Downward triangles, circles, upward triangles, and diamonds denote $f_{\max} = 1.05$, 1.10, 1.25, and 1.50, respectively. The labels $10^{-3}$, $10^{-4}$, and $10^{-5}$ identify the history tolerances on the $f_{\max} = 1.10$ curve.

Figure S2 compares the fixed-step and adaptive work–precision over 32–3200 s against the Direct CN–STD reference at $\Delta t = 0.125$ s. All 16 combinations of tolerances $10^{-2}$–$10^{-5}$ and $f_{\max} = 1.05$, 1.10, 1.25, and 1.50 reach 3200 s. The figure shows the 12 results for $10^{-3}$–$10^{-5}$, with the $10^{-2}$ results remaining in the data package. Both errors decrease as the tolerance is tightened. The fixed-step curve includes $\Delta t = 0.25$–2 s. At $\Delta t = 4$ and 8 s, the midpoint solid-coefficient predictor lies outside its open domain. Adaptive rejection and step reduction complete the full interval for every tested controller pair, whereas the two largest fixed steps retain the direct-coordinate domain limitation.

# S2. Newton CN–STD comparison for the single linearization

Section S1 isolates the effect of the latent coordinates through a direct-concentration formulation. The present comparison instead isolates the single-linearization approximation by iterating the released update under the stopping criteria below. We refer to this iterated formulation as Newton CN–STD.

## *S2.1. Frozen-coefficient formulation*

The regular step of Section 2.4.2 of the main article performs one linearization and one block solve, so that the accepted state is a single inexact Newton step for a frozen-coefficient endpoint system. In order to state this system, let $\mathbf{U}_c = \mathbf{U}_c^{n+1}$ denote the physical endpoint state in the direct coordinates of Eq. (S1), and let $\mathbf{j}(\mathbf{U}_c)$ denote the reaction flux of Eq. (10) of the main article evaluated at the latent surface reconstruction of Eq. (35) of the main article applied to $\mathbf{U}_c$ and at the endpoint temperature $T_*^{n+1}$. With the accepted histories, the staggered temperatures $T^{n+1/2}$ and $T_*^{n+1}$, the predictor-evaluated transport and charge operators, and the transference coefficient $\widehat{t}^{+,n+1}$ held at their step values, Eqs. (41)–(44) of the main article define the frozen-coefficient residuals

$$
\begin{aligned}
\mathbf{G}_p(\mathbf{U}_c) &= \left(\tfrac{\mathsf{V}}{\Delta t_n} + \tfrac{1}{2}\mathsf{L}_r^{n+1/2}\right)\mathbf{c}_s^{n+1} + \tfrac{1}{2}\mathsf{Q}_r\,\mathbf{j}(\mathbf{U}_c) - \left(\tfrac{\mathsf{V}}{\Delta t_n} - \tfrac{1}{2}\mathsf{L}_r^{n+1/2}\right)\mathbf{c}_s^{n} + \tfrac{1}{2}\mathsf{Q}_r\,\mathbf{j}^{n} - \mathbf{bc}_{c_s}, \\
\mathbf{G}_W(\mathbf{U}_c) &= \left(\tfrac{\mathsf{M}_e}{\Delta t_n} - \tfrac{1}{2}\mathsf{L}_x^{n+1/2}\right)\mathbf{c}_e^{n+1} - \tfrac{1}{2}\mathsf{E}^{\top}\mathsf{A}\,\mathbf{j}(\mathbf{U}_c) + \tfrac{1}{2}\mathsf{T}_{\widehat{t}^{+,n+1}}\mathbf{j}(\mathbf{U}_c) \\
&\quad - \left(\tfrac{\mathsf{M}_e}{\Delta t_n} + \tfrac{1}{2}\mathsf{L}_x^{n+1/2}\right)\mathbf{c}_e^{n} - \tfrac{1}{2}\mathsf{E}^{\top}\mathsf{A}\,\mathbf{j}^{n} + \tfrac{1}{2}\mathsf{T}_{t^{+,n}}\mathbf{j}^{n} - \mathbf{bc}_{c_e}, \\
\mathbf{G}_s(\mathbf{U}_c) &= \mathsf{L}_{\sigma}^{n+1}\Phi_s^{n+1} - F\mathsf{A}\,\mathbf{j}(\mathbf{U}_c) - \mathbf{bc}_{\phi_s}, \\
\mathbf{G}_e(\mathbf{U}_c) &= -\mathsf{L}_{\kappa}^{n+1}\Phi_e^{n+1} + \mathsf{L}_{\kappa_D}^{n+1}\ln \mathbf{c}_e^{n+1} - F\mathsf{E}^{\top}\mathsf{A}\,\mathbf{j}(\mathbf{U}_c) - \mathbf{bc}_{\phi_e},
\end{aligned}
\tag{S12}
$$

with the solid-potential gauge row replaced as in Section 2.4.2 of the main article. Only $\mathbf{j}(\mathbf{U}_c)$ and $\ln \mathbf{c}_e^{n+1}$ are nonlinear in $\mathbf{U}_c$, and the reference solution $\mathbf{U}_c^{\infty}$ solves $\mathbf{G}(\mathbf{U}_c^{\infty}) = \mathbf{0}$.

Starting from the one-pass state $\mathbf{U}_c^{(1)}$, Newton CN–STD repeats the released update with the linearization point moved to the current iterate,

$$
\mathsf{K}^{(m)}\delta\mathbf{U}^{(m)} = -\mathbf{G}(\mathbf{U}_c^{(m)}), \qquad \mathbf{c}_s^{(m+1)} = \mathbf{c}_s^{(m)} + \mathsf{D}_{\theta}^{(m)}\delta\mathbf{\Theta}^{(m)}, \qquad \mathbf{c}_e^{(m+1)} = \mathbf{c}_e^{(m)} + \mathsf{D}_{w}^{(m)}\delta\mathbf{W}^{(m)}, \tag{S13}
$$

with the potentials updated additively. At each iteration, the base reaction flux and the increment scalings $\mathsf{D}_{\theta}$ and $\mathsf{D}_{w}$ of Eq. (46) of the main article are evaluated at $\mathbf{U}_c^{(m)}$. The kinetic derivatives use current potentials and frozen predicted concentrations. The transport and charge operators and coefficient temperatures remain fixed, so $\mathsf{K}^{(m)}$ of Eq. (53) of the main article is an approximate Jacobian. Each iteration reuses the block solution of Section 2.4.3 of the main article. The residual of Eq. (S12), scaled blockwise by the mass-row capacity magnitudes and applied current, determines termination. Iteration stops below $10^{-10}$, after two consecutive residual reductions of less than 10%, or at 50 iterations. The returned state is the iterated reference, with tolerance convergence, stagnation, and iteration-cap stops distinguished. A trial increment outside an open domain is halved before reapplication. For a fixed step, BEST-P2D and this reference use the same predicted coefficients and differ in the number of endpoint linearizations. At the algebraic level, each exactly solved Newton correction preserves the discrete lithium identity of Section 3.2 of the main article because the uniform test vectors annihilate the inserted reaction and transference sources.

Table S1: Full 1C discharge comparison between BEST-P2D and the converged frozen-coefficient Newton CN–STD reference at $25^\circ$C on the baseline grid. Trajectory differences are evaluated over 0–3332 s. The symbols $N_{\text{solve}}^{\text{BEST}}$ and $N_{\text{solve}}^{\text{Newton}}$ denote the structured solves through the accepted 2.5 V cutoff, including startup and every Newton correction.

| $\Delta t$ [s] | $\Delta V_{\text{RMS}}$ [$\mu$V] | $\Delta V_{\max}$ [$\mu$V] | $\Delta T_{\max}$ [K] | $N_{\text{solve}}^{\text{BEST}}$ | $N_{\text{solve}}^{\text{Newton}}$ | $N_{\text{solve}}^{\text{Newton}}/N_{\text{solve}}^{\text{BEST}}$ |
|---|---|---|---|---|---|---|
| 4 | 100.8 | 1,296 | $3.431 \times 10^{-3}$ | 835 | 3,587 | 4.296 |
| 2 | 28.29 | 368.1 | $9.053 \times 10^{-4}$ | 1,669 | 5,460 | 3.271 |
| 1 | 7.252 | 104.9 | $2.314 \times 10^{-4}$ | 3,336 | 9,545 | 2.861 |
| 0.5 | 1.792 | 30.98 | $5.857 \times 10^{-5}$ | 6,669 | 14,460 | 2.168 |
| 0.25 | 0.4381 | 7.868 | $1.477 \times 10^{-5}$ | 13,337 | 27,343 | 2.050 |
| 0.125 | 0.1077 | 1.680 | $3.715 \times 10^{-6}$ | 26,673 | 53,756 | 2.015 |

### *S2.2. Full-discharge comparison*

Table S1 compares BEST-P2D and Newton CN–STD for separately integrated full 1C discharges at $25^\circ$C on the baseline grid. All 52,513 Newton steps satisfy the scaled residual tolerance $10^{-10}$, with no stagnation or iteration-cap stops and no damping halvings. Both integrations reach the same accepted cutoff time level at each step size. The voltage RMS difference between BEST-P2D and Newton CN–STD is evaluated by the trapezoidal rule on the paired native time levels without interpolation. The quantities $\Delta V_{\max}$ and $\Delta T_{\max}$ are the sampled maximum absolute voltage and temperature differences over the same interval. Over the fine sequence from $\Delta t = 1$ to 0.125 s, the voltage RMS difference decreases with orders 2.017, 2.032, and 2.025. The two coarser refinements give orders 1.833 and 1.964, and the maximum temperature difference decreases at approximately second order over all six steps. These are trajectory differences, not errors against an exact solution. We use $N_{\text{solve}}$ as the primary work measure. The Newton-to-BEST-P2D solve ratio increases monotonically from 2.015 at $\Delta t = 0.125$ s to 4.296 at $\Delta t = 4$ s, so the reduction is greater at larger steps. Each regular BEST-P2D update uses one structured solve and no nonlinear stopping criterion. The maximum relative lithium drift over all 12 trajectories is below $5 \times 10^{-15}$.

Table S2: Completion cost of BEST-P2D, Direct CN–STD, and Newton CN–STD for two baseline-grid discharge cases.

| Case | Integration | Accepted (rejected) | $N_{\text{solve}}$ | $t_{\text{wall}}$ [s] | $c_{e,\min}$ [$\text{mol}\,\text{m}^{-3}$] | Li drift |
| --- | --- | --- | --- | --- | --- | --- |
| A | BEST-P2D | 26,672 (0) | 26,673 | 161.2 | 711.5 | $5.1 \times 10^{-16}$ |
| | Direct CN–STD | 26,667 (0) | 26,668 | 177.0 | 712.3 | $6.8 \times 10^{-16}$ |
| | Newton CN–STD | 26,672 (0) | 53,756 | 373.0 | 711.5 | $1.7 \times 10^{-16}$ |
| B | BEST-P2D | 5,336 (326) | 5,455 | 35.8 | $2.9 \times 10^{-8}$ | $3.4 \times 10^{-16}$ |
| | Direct CN–STD | 8,411 (540) | 8,952 | 58.1 | $8.0 \times 10^{-10}$ | $1.2 \times 10^{-15}$ |
| | Newton CN–STD | 1,774 (103) | 9,276 | 63.3 | $6.6 \times 10^{-6}$ | $1.7 \times 10^{-16}$ |

### *S2.3. Completion-cost comparison*

Table S2 adds Direct CN–STD and measured completion costs to the finest fixed-step comparison of Table S1. Case A uses a constant step $\Delta t = 0.125$ s for the 1C, $25^\circ$C discharge to the 2.5 V cutoff. Case B uses the 2C, $-10^\circ$C protocol of Section 4.5 of the main article and is a depletion-sensitive condition for which all three integrations reach cutoff. The quantity $N_{\text{solve}}$ counts startup and every assembled structured solve, including Newton corrections and rejected trials that reach assembly. Pre-assembly predictor rejections add no solve, whereas each minimum-step restart adds one provisional half-step solve. The quantity $c_{e,\min}$ denotes the minimum electrolyte concentration over the accepted states, and Li drift denotes the maximum relative lithium drift. The wall times are auxiliary single-core measurements. BEST-P2D and Direct CN–STD report the minimum of two runs, whereas Newton CN–STD reports one instrumented run that includes diagnostic residual evaluation. The wall times therefore supplement the solve-count comparison rather than define the primary work measure. For Case A, the three integrations reach cutoff within 0.6 s. BEST-P2D and Direct CN–STD differ by less than 10% in solve count and wall time, whereas the Newton reference uses 2.015 times as many structured solves as BEST-P2D. For Case B, the Direct and Newton calculations use 1.64 and 1.70 times as many solves as BEST-P2D, respectively, and the cutoff times differ by at most 2.3 s. All completions retain roundoff-level lithium drift. The accepted minimum electrolyte concentrations differ near depletion, as reported in Table S2.

## S3. Minimum-step sensitivity and bounded-stop records

This section details the conditions and termination mechanisms underlying the minimum-step sensitivity results summarized in Fig. 8 of the main article. All CN–STD sweeps use the baseline grid, history tolerance $10^{-4}$, startup step 0.125 s, fixed growth limit 1.05, and initial upper bound $C\Delta t = 60$ s, while the only varied control is $\Delta t_{\min} \in \{10^{-2}, 10^{-3}, \ldots, 10^{-7}\}$ s. The $\Delta t_{\min} = 10^{-6}$ s sweep supplies the categorical map in Fig. 7 and the voltage and temperature histories in Figs. 9 and 10 of the main article.

Table S3: Non-cutoff CN–STD outcomes on the baseline grid at $\Delta t_{\min} = 10^{-6}$ s, $\epsilon_{\mathrm{hist}} = 10^{-4}$, and $f_{\max} = 1.05$. The minimum electrolyte concentration is evaluated over accepted states. The 8C, $-20^\circ$C row records the archived final accepted state, reached by an isolated jump that the atlas figures omit in favor of the preceding accepted state. The symbols $N_{\mathrm{a}}$, $N_{\mathrm{r}}$, and $N_{\mathrm{solve}}$ denote accepted steps, rejected steps, and structured linear solves, respectively, and $N_{\mathrm{solve}}$ excludes the rejected trials that fail the predictor admissibility test before assembly.

| solver | condition | trigger | $t_{\mathrm{stop}}$ [s] | $V$ [V] | $\min c_e$ [$\mathrm{mol\,m^{-3}}$] | $T_{\max}$ [$^\circ$C] | $N_{\mathrm{a}}$ | $N_{\mathrm{r}}$ | $N_{\mathrm{solve}}$ |
|---|---|---|---|---|---|---|---|---|---|
| BEST-P2D | 5C, $10^\circ$C | electrolyte trial bound | 36.611 | 2.762 | $5.454 \times 10^{-12}$ | 18.75 | 7781 | 552 | 7866 |
| Direct CN–STD | 5C, $10^\circ$C | electrolyte predictor domain | 34.916 | 2.772 | $1.665 \times 10^{-12}$ | 18.30 | 7266 | 512 | 7779 |
| Direct CN–STD | 8C, $-20^\circ$C | non-finite increment | 2.497 | 5.658 | $3.645 \times 10^{2}$ | 24.51 | 21 | 32 | 63 |
| Direct CN–STD | 8C, $25^\circ$C | electrolyte predictor domain | 27.103 | 2.589 | $3.405 \times 10^{-11}$ | 35.18 | 3766 | 275 | 4042 |

Table S4: Non-completion outcomes for the baseline-grid protocol-completion sweep with $f_{\max} = 1.05$. The quantity $N_{\mathrm{cut}}$ counts completions among the 36 conditions, and $(C, T_\infty)$ gives C-rate and ambient temperature in $^\circ$C. The symbols $E_{\mathrm{t}}$, $E_{\mathrm{p}}$, $S_{\mathrm{p}}$, and $N$ denote electrolyte-trial, electrolyte-predictor, solid-surface-predictor, and non-finite-increment stops, respectively.

| $\Delta t_{\min}$ [s] | solver | $N_{\mathrm{cut}}$ | non-completion conditions |
|---|---|---|---|
| $10^{-2}$ | BEST-P2D | 29 | $(2,-20)E_{\mathrm{t}}$, $(2,-10)E_{\mathrm{t}}$, $(3,-10)E_{\mathrm{p}}$, $(3,0)E_{\mathrm{t}}$, $(5,0)E_{\mathrm{p}}$, $(5,10)E_{\mathrm{t}}$, $(8,25)E_{\mathrm{t}}$ |
| $10^{-2}$ | Direct CN–STD | 20 | $(2,-20)E_{\mathrm{t}}$, $(2,-10)E_{\mathrm{p}}$, $(2,25)S_{\mathrm{p}}$, $(2,40)S_{\mathrm{p}}$, $(3,-10)E_{\mathrm{t}}$, $(3,0)E_{\mathrm{p}}$, $(3,10)S_{\mathrm{p}}$, $(3,25)S_{\mathrm{p}}$, $(3,40)S_{\mathrm{p}}$, $(5,0)E_{\mathrm{p}}$, $(5,10)E_{\mathrm{p}}$, $(5,25)S_{\mathrm{p}}$, $(5,40)S_{\mathrm{p}}$, $(8,-20)E_{\mathrm{p}}$, $(8,25)E_{\mathrm{p}}$, $(8,40)S_{\mathrm{p}}$ |
| $10^{-3}$ | BEST-P2D | 30 | $(2,-20)E_{\mathrm{t}}$, $(2,-10)E_{\mathrm{t}}$, $(3,-10)E_{\mathrm{t}}$, $(3,0)E_{\mathrm{t}}$, $(5,10)E_{\mathrm{t}}$, $(8,25)E_{\mathrm{t}}$ |
| $10^{-3}$ | Direct CN–STD | 26 | $(2,-10)E_{\mathrm{p}}$, $(3,-10)E_{\mathrm{p}}$, $(3,0)E_{\mathrm{p}}$, $(3,25)S_{\mathrm{p}}$, $(3,40)S_{\mathrm{p}}$, $(5,0)E_{\mathrm{p}}$, $(5,10)E_{\mathrm{t}}$, $(5,40)S_{\mathrm{p}}$, $(8,-20)N$, $(8,25)E_{\mathrm{p}}$ |
| $10^{-4}$ | BEST-P2D | 34 | $(5,10)E_{\mathrm{t}}$, $(8,25)E_{\mathrm{t}}$ |
| $10^{-4}$ | Direct CN–STD | 30 | $(2,-10)E_{\mathrm{p}}$, $(3,0)E_{\mathrm{p}}$, $(3,25)S_{\mathrm{p}}$, $(5,10)E_{\mathrm{p}}$, $(8,-20)N$, $(8,25)E_{\mathrm{t}}$ |
| $10^{-5}$ | BEST-P2D | 34 | $(5,10)E_{\mathrm{p}}$, $(8,25)E_{\mathrm{t}}$ |
| $10^{-5}$ | Direct CN–STD | 32 | $(3,0)E_{\mathrm{p}}$, $(5,10)E_{\mathrm{p}}$, $(8,-20)N$, $(8,25)E_{\mathrm{p}}$ |
| $10^{-6}$ | BEST-P2D | 35 | $(5,10)E_{\mathrm{t}}$ |
| $10^{-6}$ | Direct CN–STD | 33 | $(5,10)E_{\mathrm{p}}$, $(8,-20)N$, $(8,25)E_{\mathrm{p}}$ |
| $10^{-7}$ | BEST-P2D | 36 | none |
| $10^{-7}$ | Direct CN–STD | 34 | $(5,10)E_{\mathrm{p}}$, $(8,-20)N$ |

Table S3 presents the accepted state immediately preceding every non-cutoff CN–STD outcome at $\Delta t_{\min} = 10^{-6}$ s. BEST-P2D has one electrolyte-trial-bound stop at 5C and $10^\circ$C, while Direct CN–STD has an electrolyte-predictor-domain stop at the same condition, a non-finite increment at 8C and $-20^\circ$C, and an electrolyte-predictor-domain stop at 8C and $25^\circ$C. The three electrolyte-bound or predictor-domain outcomes follow accepted states with $\min c_e = 1.665 \times 10^{-12}$–$3.405 \times 10^{-11}$ $\mathrm{mol\,m^{-3}}$, whereas the Direct non-finite outcome occurs with $\min c_e = 3.645 \times 10^{2}$ $\mathrm{mol\,m^{-3}}$. Independent same-configuration replays reproduce each trigger class, and since the predictor-domain stop times can shift within the final sequence of rejected trials, Table S3 retains the archived-sweep values used in the figures.

Table S4 lists every non-completion over the six values of $\Delta t_{\min}$. Newton CN–STD is not included in this sweep, and Section S2 reports its completion cost for two selected cases. Five parallel-run exceptions occurred for Direct CN–STD at 3C and 10°C, one at each value from $10^{-3}$ to $10^{-7}$ s. Independent same-configuration replays reached cutoff. As $\Delta t_{\min}$ decreases from $10^{-2}$ to $10^{-7}$ s, the number of BEST-P2D non-completions decreases from seven to zero, and the Direct CN–STD count decreases from 16 to 2. BEST-P2D reaches cutoff in all 36 conditions at $10^{-7}$ s, whereas Direct CN–STD retains the 5C, 10°C predictor-domain stop and the 8C, −20°C non-finite stop. Both of these conditions remain non-completions throughout the tested range, even though the recorded trigger class changes at the larger minimum time steps. Table S4 separates the stops removed by step reduction from the persistent Direct CN–STD predictor-domain stop at 5C and 10°C and non-finite stop at 8C and −20°C under this protocol. Numerical completion alone does not provide physical validation of an extreme-condition trajectory.

## S4. Constitutive relations, parameter provenance, and numerical settings

The present implementation uses the electrochemical and thermal material functions of the LG INR21700–M50 parameterization of O’Regan et al. [1]. The electrolyte diffusivity, ionic conductivity, cation transference number, and thermodynamic factor follow the $LiPF_6$ in EC:EMC (3:7) correlations of Landesfeind and Gasteiger [2]. The relations below give the functions, coefficients, reported calibration domains, numerical continuations, and experiment-specific protocols.

### *S4.1. Reference parameters*

The reference temperature is $T_{\mathrm{ref}} = 298.15$ K, and the initial electrolyte concentration is $c_{e,0} = 1000\ \mathrm{mol\,m^{-3}}$, both from the adopted parameter set [1, 3]. Table S5 lists the principal porous-electrode quantities that enter the constitutive relations. The through-thickness ordering is negative electrode, separator, and positive electrode.

### *S4.2. Constitutive functions*

*Electrolyte transport.* Let $c = c_e/1000$ denote the electrolyte concentration in $\mathrm{mol\,dm^{-3}}$ and let $T$ be measured in kelvin. The intrinsic electrolyte conductivity [2] can be written as

$$\kappa(c, T) = \frac{p_1[1 + (T - p_2)]c\left[1 + p_3\sqrt{c} + p_4\left(1 + p_5 e^{1000/T}\right)c\right]}{10\left(1 + p_6 e^{1000/T} c^4\right)},$$

where $(p_1, p_2, p_3, p_4, p_5, p_6) = (5.21 \times 10^{-1}, 2.28 \times 10^{2}, -1.06, 3.53 \times 10^{-1}, -3.59 \times 10^{-3}, 1.48 \times 10^{-3})$, and the electrolyte diffusivity is given by

$$D_e(c, T) = 10^{-10} q_1 \exp\left(q_2 c + \frac{q_3}{T} + \frac{q_4 c}{T}\right),$$

Table S5: Principal geometric and material parameters of the O'Regan LG M50 cell used by BEST-P2D, with the geometric quantities following Chen et al. [3].

| quantity | negative electrode | separator | positive electrode |
| --- | --- | --- | --- |
| thickness $L_k$ [m] | $8.52 \times 10^{-5}$ | $1.20 \times 10^{-5}$ | $7.56 \times 10^{-5}$ |
| electrolyte volume fraction $\varepsilon_{e,k}$ | 0.250 | 0.470 | 0.335 |
| active-material fraction $\varepsilon_{s,k}$ | 0.750 | – | 0.665 |
| particle radius $R_{p,k}$ [m] | $5.86 \times 10^{-6}$ | – | $5.22 \times 10^{-6}$ |
| $c_{s,k}^{\max}$ [$\mathrm{mol\,m^{-3}}$] | 29583 | – | 51765 |
| $c_{s,k}^{0}$ [$\mathrm{mol\,m^{-3}}$] | 28866 | – | 13975 |
| solid conductivity $\sigma_k$ [$\mathrm{S\,m^{-1}}$] | 215 | – | 0.8473 |

Table S6: Polynomial coefficients of Landesfeind and Gasteiger [2] for the cation transference number $t^+$ and thermodynamic factor $\Gamma$. The concentration $c$ is in $\mathrm{mol\,dm^{-3}}$ and $T$ is in K.

| | $a_0$ | $a_1$ | $a_2$ | $a_3$ | $a_4$ | $a_5$ | $a_6$ | $a_7$ | $a_8$ |
| --- | --- | --- | --- | --- | --- | --- | --- | --- | --- |
| $\mathbf{a}^t$ | $-1.28 \times 10^{1}$ | $-6.12$ | $8.21 \times 10^{-2}$ | $9.04 \times 10^{-1}$ | $3.18 \times 10^{-2}$ | $-1.27 \times 10^{-4}$ | $1.75 \times 10^{-2}$ | $-3.12 \times 10^{-3}$ | $-3.96 \times 10^{-5}$ |
| $\mathbf{a}^\Gamma$ | $2.57 \times 10^{1}$ | $-4.51 \times 10^{1}$ | $-1.77 \times 10^{-1}$ | $1.94$ | $2.95 \times 10^{-1}$ | $3.08 \times 10^{-4}$ | $2.59 \times 10^{-1}$ | $-9.46 \times 10^{-3}$ | $-4.54 \times 10^{-4}$ |

where $(q_1, q_2, q_3, q_4) = (1.01 \times 10^3, 1.01, -1.56 \times 10^3, -4.87 \times 10^2)$. The cation transference number and thermodynamic factor are represented by the common polynomial

$$P(c, T; \mathbf{a}) = a_0 + a_1 c + a_2 T + a_3 c^2 + a_4 cT + a_5 T^2 + a_6 c^3 + a_7 c^2 T + a_8 cT^2,$$

with $t^+(c, T) = P(c, T; \mathbf{a}^t)$ and $\Gamma(c, T) = P(c, T; \mathbf{a}^\Gamma)$, where $\Gamma = 1 + \partial \ln f_\pm / \partial \ln c_e$, and the corresponding coefficients are given in Table S6.

*Solid transport, kinetics, and equilibrium potentials.* Let $x = c_s / c_{s,k}^{\max}$ denote particle stoichiometry. The solid diffusivities adopted for the negative and positive electrodes [1] can be written as

$$\begin{aligned}
D_{s,n}(x, T) &= 3.0321 \times 10^{A_n(x)} \exp\left[2092 \left(\frac{1}{T_{\mathrm{ref}}} - \frac{1}{T}\right)\right], \\
D_{s,p}(x, T) &= 2.7 \times 10^{A_p(x)} \exp\left[1449 \left(\frac{1}{T_{\mathrm{ref}}} - \frac{1}{T}\right)\right],
\end{aligned}$$

where the auxiliary functions are given by

$$\begin{aligned}
A_n(x) = {} & 11.17x - 15.11 - 1.553 \exp\left[-\frac{(x - 0.2031)^2}{0.0006091}\right] - 6.136 \exp\left[-\frac{(x - 0.5375)^2}{0.06438}\right] \\
& - 9.725 \exp\left[-\frac{(x - 0.9144)^2}{0.0578}\right] + 1.85 \exp\left[-\frac{(x - 0.5953)^2}{0.001356}\right], \\
A_p(x) = {} & -13.96 - 0.9231 \exp\left[-\frac{(x - 0.3216)^2}{0.002534}\right] - 0.4066 \exp\left[-\frac{(x - 0.4532)^2}{0.003926}\right] \\
& - 0.993 \exp\left[-\frac{(x - 0.8098)^2}{0.09924}\right].
\end{aligned}$$

The exchange-current density in electrode $k \in \{n, p\}$ is given by

$$i_{0,k}(c_e, x, T) = i_{0,k}^{\text{ref}} \exp\left[\frac{E_k}{R}\left(\frac{1}{T_{\text{ref}}} - \frac{1}{T}\right)\right]\left(\frac{c_e}{c_{e,\text{ref}}}\right)^{1-\alpha_k} x^{\alpha_k}(1-x)^{1-\alpha_k},$$

where $c_{e,\text{ref}} = 1000\ \text{mol}\,\text{m}^{-3}$, and the fitted negative- and positive-electrode values of [1] are

$$\begin{aligned}
&(i_{0,n}^{\text{ref}}, \alpha_n, E_n) = (2.668\ \text{A}\,\text{m}^{-2},\ 0.792,\ 4.0 \times 10^4\ \text{J}\,\text{mol}^{-1}), \\
&(i_{0,p}^{\text{ref}}, \alpha_p, E_p) = (5.028\ \text{A}\,\text{m}^{-2},\ 0.43,\ 2.401 \times 10^4\ \text{J}\,\text{mol}^{-1}),
\end{aligned}$$

respectively.

The ORegan2022 parameter set uses the Chen LG M50 reference equilibrium-potential functions [3], which at $T_{\text{ref}}$ can be written as

$$\begin{aligned}
U_n^{\text{ref}}(x) = {} & 1.9793e^{-39.3631x} + 0.2482 - 0.0909\tanh[29.8538(x - 0.1234)] \\
& - 0.04478\tanh[14.9159(x - 0.2769)] - 0.0205\tanh[30.4444(x - 0.6103)], \\
U_p^{\text{ref}}(x) = {} & - 0.8090x + 4.4875 - 0.0428\tanh[18.5138(x - 0.5542)] \\
& - 17.7326\tanh[15.7890(x - 0.3117)] + 17.5842\tanh[15.9308(x - 0.3120)].
\end{aligned}$$

Their temperature dependence follows $U_k(x, T) = U_k^{\text{ref}}(x) + (T - T_{\text{ref}})\partial U_k/\partial T$, where the measured entropic coefficients of [1] are given by

$$\begin{aligned}
\frac{\partial U_n}{\partial T}(x) &= 10^{-3}\left[-0.1112x + 0.02914 + 0.3561\exp\left(-\frac{(x - 0.08309)^2}{0.004616}\right)\right], \\
\frac{\partial U_p}{\partial T}(x) &= 10^{-3}\left[0.04006\exp\left(-\frac{(x - 0.2828)^2}{0.0009855}\right) - 0.06656\exp\left(-\frac{(x - 0.8032)^2}{0.02179}\right)\right].
\end{aligned}$$

*Thermal properties.* As stated in Eq. (21) of the main article, BEST-P2D evaluates the areal heat capacity at the accepted endpoint temperature $T_*^n$ and holds that coefficient fixed during the corresponding thermal update. The five-layer construction of this coefficient, with the layer properties from [1] and the cell geometry from [3], can be written as

$$C_A(T) = \frac{V_{\text{cell}}}{A_{\text{cell}}L_{\text{stack}}}\left[\rho_{\text{Cu}}c_{p,\text{Cu}}L_{\text{Cu}} + \rho_{\text{Al}}c_{p,\text{Al}}L_{\text{Al}} + \sum_{k \in \{n,s,p\}} \Theta_k(T)L_k\right],$$

where $V_{\text{cell}} = 2.42 \times 10^{-5}\ \text{m}^3$, $A_{\text{cell}} = 0.065 \times 1.58\ \text{m}^2$, $L_{\text{Cu}} = 1.2 \times 10^{-5}\ \text{m}$, $L_{\text{Al}} = 1.6 \times 10^{-5}\ \text{m}$, $\rho_{\text{Cu}} = 8933\ \text{kg}\,\text{m}^{-3}$, $\rho_{\text{Al}} = 2702\ \text{kg}\,\text{m}^{-3}$, and $L_{\text{stack}} = L_{\text{Cu}} + L_n + L_s + L_p + L_{\text{Al}}$ is the stack thickness. The wet porous-layer volumetric heat capacities are given by

$$\Theta_k(T) = \rho_{k,\text{dry}}c_{p,k}^{\text{dry}}(T) + \varepsilon_{e,k}\rho_e c_{p,e}, \qquad k \in \{n, s, p\},$$

where $\rho_e = 1280$ $\mathrm{kg\,m^{-3}}$ and $c_{p,e} = 229$ $\mathrm{J\,kg^{-1}K^{-1}}$, and the dry-layer and collector heat capacities are

$$
\begin{aligned}
c_{p,n}^{\mathrm{dry}}(T) &= 4.932 \times 10^{-4}T^3 - 0.491T^2 + 169.4T - 1.897 \times 10^4, \\
c_{p,s}^{\mathrm{dry}}(T) &= 1.494 \times 10^{-3}T^3 - 1.444T^2 + 475.5T - 5.13 \times 10^4, \\
c_{p,p}^{\mathrm{dry}}(T) &= -8.414 \times 10^{-4}T^3 + 0.7892T^2 - 241.3T + 2.508 \times 10^4, \\
c_{p,\mathrm{Cu}}(T) &= 1.445 \times 10^{-6}T^3 - 1.946 \times 10^{-3}T^2 + 0.9633T + 236.0, \\
c_{p,\mathrm{Al}}(T) &= 4.503 \times 10^{-6}T^3 - 6.256 \times 10^{-3}T^2 + 3.281T + 355.7.
\end{aligned}
$$

The dry-layer densities are 1740, 946, and 3270 $\mathrm{kg\,m^{-3}}$ for the negative electrode, separator, and positive electrode, respectively.

### *S4.3. Calibration domains and numerical continuation*

BEST-P2D does not impose a lower bound on the accepted electrolyte concentration, and the present implementation applies property-specific restrictions only to the concentration arguments used in constitutive evaluation. For $w = \ln c$, we define the upper and two-sided smooth restrictions as

$$
\mathcal{S}_u(w; w_u) = w - \epsilon_w \ln\left(1 + \exp\left(\frac{w - w_u}{\epsilon_w}\right)\right), \tag{S14}
$$

$$
\mathcal{S}_{\ell u}(w; w_\ell, w_u) = w_\ell + \epsilon_w \ln\left(1 + \exp\left(\frac{w - w_\ell}{\epsilon_w}\right)\right) - \epsilon_w \ln\left(1 + \exp\left(\frac{w - w_u}{\epsilon_w}\right)\right), \tag{S15}
$$

where the implementation uses $\epsilon_w = 0.10$, while the temperature uses linear continuation at the fitted temperature boundaries. With $T_b = \mathrm{clip}(T, T_{\min}, T_{\max})$ and a smoothly restricted concentration argument $c^{\#}$, this continuation can be written as

$$
\widehat{P}(c^{\#}, T) = P(c^{\#}, T_b) + \frac{\partial P}{\partial T}(c^{\#}, T_b)(T - T_b). \tag{S16}
$$

The reported calibration domains [1, 2] are 0.1–3.0 M (1 M = 1 $\mathrm{mol\,dm^{-3}}$) and 263.15–323.15 K for $\kappa$ and $D_e$, 0.055–2.5 M over the same temperature interval for $t^+$ and $\Gamma$, 278.15–318.15 K for $D_{s,k}$, and 288.15–318.15 K for $i_{0,k}$. The conductivity uses Eq. (S16) in log space, while the remaining diffusivity and kinetic functions retain their fitted exponential or Arrhenius temperature dependence.

With concentrations expressed numerically in $\mathrm{mol\,m^{-3}}$, define

$$
c_{e,u} = \exp[\mathcal{S}_u(\ln c_e; \ln 3000)], \qquad c_{e,\ell u} = \exp[\mathcal{S}_{\ell u}(\ln c_e; \ln 55, \ln 2500)].
$$

BEST-P2D evaluates $D_e$ and $\kappa$ at $c_{e,u}$, and $t^+$ and $\Gamma$ at $c_{e,\ell u}$. The upper restriction preserves the finite dilute limit of $D_e$ and the linear $\kappa \to 0$ limit. The lower restriction sets the dilute value of $\Gamma$ to its correlation value at 55 mol $m^{-3}$ rather than unity. Both restrictions are $C^\infty$. Finite-precision protection bounds are also confined to constitutive evaluation, with the stoichiometric argument of the exchange-current relation limited to $[10^{-15}, 1 - 10^{-15}]$ and the Butler–Volmer exponential argument limited to $[-100, 100]$, and these guards neither replace the latent state nor alter the admissibility test. The fitted $t^+$ surface becomes negative toward the cold part of its measured domain and is approximately $-0.51$ at $c = 1.9$ M and $T = 263.15$ K, and BEST-P2D retains this value without clipping. The thermodynamic factor remains positive over the state plane in Fig. S3, but this numerical observation does not extend its calibration domain. Figure S3 summarizes the resulting constitutive surfaces and the reported calibration regions, and evaluations outside these regions are numerical extensions of the selected model.

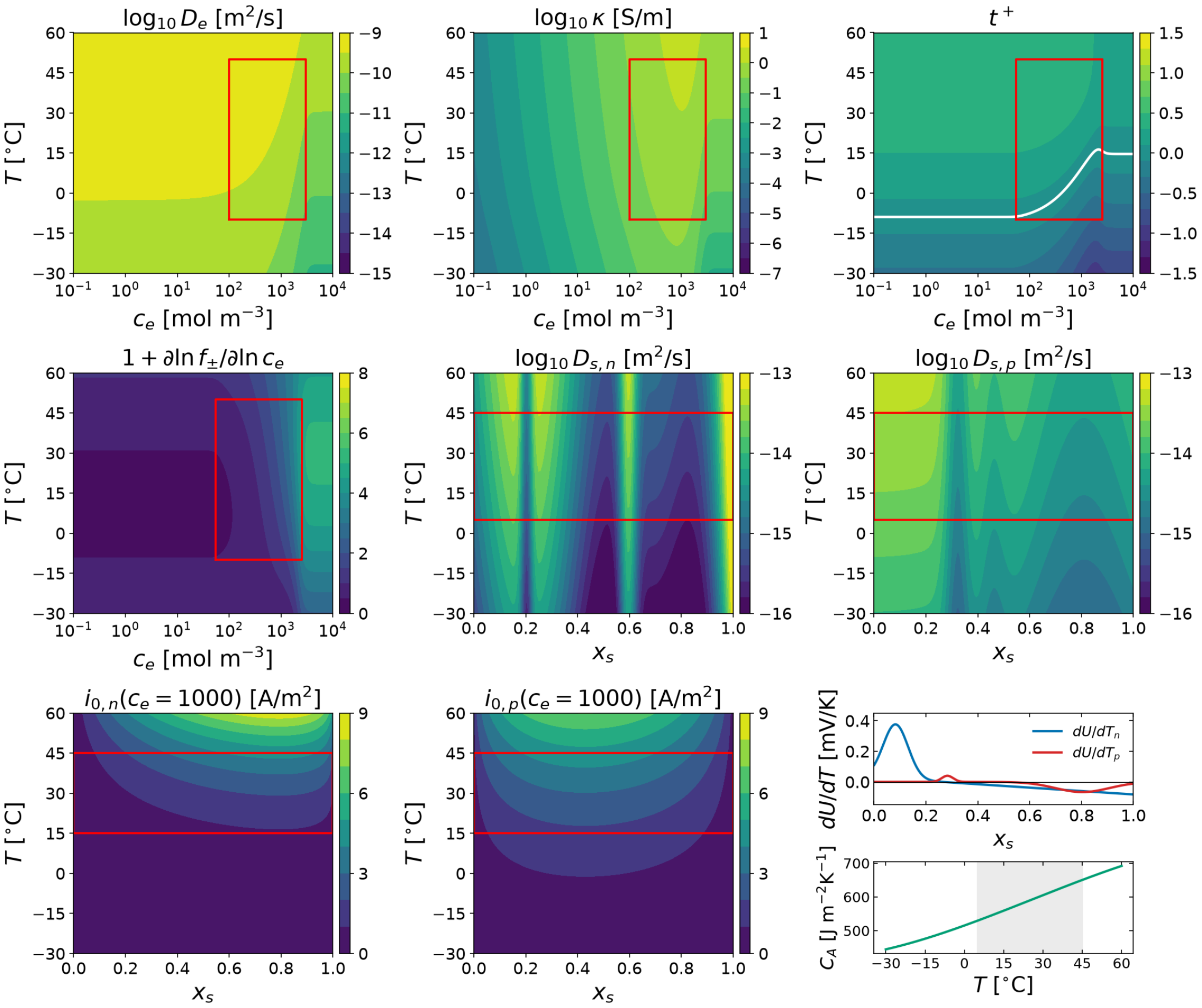

Figure S3: Atlas of the constitutive functions evaluated by BEST-P2D. From upper left, the contour plots give $D_e$, $\kappa$, $t^+$, $\Gamma$, $D_{s,n}$, $D_{s,p}$, $i_{0,n}$, and $i_{0,p}$, and the lower-right graphs give $\partial U_k/\partial T$ and $C_A$. Red outlines mark the reported calibration ranges [1, 2], the white curve is $t^+ = 0$, and blue and red curves denote the negative- and positive-electrode entropic coefficients. The gray band marks $5 \leq T \leq 45^\circ$C.

### *S4.4. Cross-code evaluation*

The comparison uses PyBaMM 26.7.1 with its distributed ORegan2022 functions [4], and the driver changes only the operating temperature, voltage cutoff, heat-transfer coefficient, current protocol, and spatial resolution. No BEST-P2D function or argument restriction is injected into PyBaMM. BEST-P2D applies the argument policy of Section S4.3, whereas PyBaMM retains its unmodified ORegan2022 electrochemical functions and temperature-dependent lumped-thermal implementation. The two calculations share the published parameter set, operating conditions, and mesh counts but retain independent constitutive implementations.

### *S4.5. Numerical protocols*

We use the chamber-adjusted $h = 15\ \mathrm{W\,m^{-2}K^{-1}}$ reported by O'Regan et al. [1], rather than the $10\ \mathrm{W\,m^{-2}K^{-1}}$ distributed with the parameter set, acting over the parameter-set cooling area $5.31 \times 10^{-3}\ \mathrm{m^2}$ and consistent with the full-can thermal mass of the heat-capacity construction above. The areal coefficient of Eq. (13) of the main article is therefore $h_A = hA_{\mathrm{cool}}/A_{\mathrm{cell}} = 15 \times 5.31 \times 10^{-3}/0.1027 \approx 0.776\ \mathrm{W\,m^{-2}K^{-1}}$. These thermal parameters are fixed before the comparisons, and no validation condition is used for fitting. The Bruggeman exponent of the adopted parameter set is $b = 1.5$. The per-activity refinement sequences, tolerances, and startup, event, stopping, and acceptance controls are stated in Sections 4.2–4.5 of the main article.

## References

[1] K. O'Regan, F. Brosa Planella, W. D. Widanage, E. Kendrick, Thermal-electrochemical parameters of a high energy lithium-ion cylindrical battery, Electrochimica Acta 425 (2022) 140700.

[2] J. Landesfeind, H. A. Gasteiger, Temperature and concentration dependence of the ionic transport properties of lithium-ion battery electrolytes, Journal of the Electrochemical Society 166 (14) (2019) A3079–A3097.

[3] C.-H. Chen, F. Brosa Planella, K. O'Regan, D. Gastol, W. D. Widanage, E. Kendrick, Development of experimental techniques for parameterization of multi-scale lithium-ion battery models, Journal of the Electrochemical Society 167 (8) (2020) 080534.

[4] V. Sulzer, S. G. Marquis, R. Timms, M. Robinson, S. J. Chapman, Python Battery Mathematical Modelling (PyBaMM), Journal of Open Research Software 9 (1) (2021) 14.